\documentclass[a4paper,11pt]{article}

\usepackage[T1]{fontenc}
\usepackage[utf8]{inputenc}
\usepackage[british]{babel}
\usepackage[left=2.5cm,right=2.5cm,top=2.5cm,bottom=2.5cm]{geometry}
\usepackage{graphicx}
\usepackage{xcolor}
\usepackage{booktabs}
\usepackage{amsmath,amssymb}
\usepackage{threeparttable}
\usepackage{subcaption}
\usepackage[nohyphen]{underscore}
\usepackage[noblocks]{authblk}
\usepackage{natbib}
\setcitestyle{authoryear,round,aysep={}}
\usepackage[hidelinks]{hyperref}
\usepackage[protrusion=true,expansion=false]{microtype}

\let\oldtabular\tabular
\renewcommand{\tabular}{\small\oldtabular}

\title{More Social Housing, More and Smaller Families: PolicySpace3, an Agent-Based Model of Brazilian Metropolitan Economies}

\author[1]{Bernardo Alves Furtado\thanks{Corresponding author: bernardo.furtado@ipea.gov.br}}
\author[1]{Gustavo L. Rocha Lima}
\author[2]{João Victor L. de Vasconcelos}
\affil[1]{Diretoria de Estudos Setoriais, de Inovação, Regulação e Infraestrutura, Instituto de Pesquisa Econômica Aplicada (Ipea), Brazil}
\affil[2]{Diretoria de Desenvolvimento Institucional, Instituto de Pesquisa Econômica Aplicada (Ipea), Brazil}
\date{}

\begin{document}
\maketitle

\begin{abstract}
Brazil's federal government sets the budget of Minha Casa Minha Vida (MCMV), its social housing programme, in each budget cycle. MCMV buys new dwellings for low-income families, and its purchases also pay builders and their workers, change prices and rents and attract migrants. We ask what happens to a metropolitan area when the federal government raises MCMV's budget for five years, and which effects remain after the budget returns to its earlier level. We answer with PolicySpace3, an agent-based model of a Brazilian metropolitan economy. Each run represents one metropolitan area. Its families, firms, builders, a bank and municipal governments trade goods, labour, dwellings, rentals and credit in markets that span the whole metropolitan area, and dwellings and firms are located in the Census weighting areas of its municipalities. Firms produce in the twelve sectors of the national input--output table at its most aggregated level. MCMV pays builders for the dwellings it commissions, so its money enters the same accounts as any other purchase of construction. The model starts from the 2010 Census and runs the metropolitan areas of Brazil's 27 capitals with one set of parameters, and we compare its levels in 2010--2022 with observed data. In the policy test MCMV's budget rises from 0.09\% to 0.25\% of the metropolitan area's GDP a year in 2026--2030 and returns to 0.09\% from 2031. Under the higher budget each metropolitan area gains dwellings, more and smaller families and owners among its poorest families, and it keeps these gains after 2030. After 2030 the dwellings outside the programme cost slightly less. Construction jobs return to the reference level by 2034, and most of the extra money leaves the metropolitan area through imports and profits paid to owners outside it. With PolicySpace3 a policymaker can compare housing budgets by their effects on families, places and jobs.
\end{abstract}


\section{Introduction}\label{sec:intro}

Minha Casa Minha Vida (MCMV) is Brazil's largest housing programme. Launched in 2009, it contracted more than six million dwellings by 2020 \citep[p.~8]{cmap2020}. Its first income band, Faixa 1, serves the families with the lowest incomes and is paid for only from the federal budget, mainly through the Fundo de Arrendamento Residencial \citep[p.~10]{cmap2020}. The federal government decides in each budget cycle how much to invest in it. The programme's public subsidies rose from 0.05\% of GDP in 2010 to 0.35\% in 2015 and fell to 0.06--0.07\% in 2017--2019 \citep[p.~29]{cmap2020}.

MCMV affects more families than those who receive a dwelling. The programme pays builders, who hire workers and buy inputs from other firms. Each new dwelling adds to the stock that other families buy and rent. It can house a family that leaves a shared home or a family that moves into the metropolitan area. These purchases and moves change prices, rents, wages and vacancy in the rest of the metropolitan area.

Studies of MCMV measure these changes one at a time. \citet{campos_guilhoto2017} estimate output, employment and GDP multipliers of the programme's first phase from the Leontief inverse of an interregional input--output table of São Paulo and the rest of Brazil, at constant prices of 2000. \citet{hiromoto2018} finds that municipalities with more MCMV dwellings over their stock gained 7.32 jobs per thousand inhabitants in 2006--2014, of which 0.48 in construction. The federal evaluation of the programme finds an effect on construction employment whose wage bill would not make up for the subsidy \citep{cmap2020}.

The location of the new developments, far from urban centres, is possibly the problem that evaluations of the programme cite most often, and the cause they cite most often is the lower price of land farther away \citep{cmap2020}. \citet{cardoso_aragao2013} report a consensus among these evaluations that the new developments would repeat the pattern of large estates in distant peripheries and that credit and subsidy would reinforce the rise in land prices, which the programme's implementation confirmed. On the prices of dwellings, \citet{bicego2021} concludes that the hypothesis that the programme raised them cannot be fully verified.

MCMV selects its beneficiaries without requiring them to be in the quantitative housing deficit. Fundação João Pinheiro counts in the deficit the families in precarious dwellings, families who share a home with another family, urban families with incomes up to three minimum wages who spend more than 30\% of their income on rent, and rented dwellings with more than three persons per bedroom \citep{cmap2020}. In 2019 more than 60\% of the families below the Faixa~1 income threshold were outside the deficit, and in the 20 largest cities one quarter to one third of the beneficiary families had been in it before they received their dwelling \citep{cmap2020}. Section~\ref{sec:results} compares the programme's queue with full targeting of the poorest families.

We ask how a metropolitan area changes when the federal government invests more in MCMV for five years and then returns the programme to its earlier budget. We follow its dwellings, families, prices and jobs in the state capital and in the municipalities integrated with it, in poorer and richer neighbourhoods and in each income quintile, while the higher budget lasts and after it ends.

We answer the question with PolicySpace3, an agent-based model of a Brazilian metropolitan economy that extends PolicySpace2 \citep{alves_furtado2022}, whose code is open source and public on GitHub. Each run represents one metropolitan area. Its families, firms, builders, a bank and municipal governments trade goods, labour, dwellings, rentals and credit in markets that span the whole metropolitan area, and dwellings and firms are located in the Census weighting areas of its municipalities. Firms produce in the twelve sectors of the most aggregated level of the national input--output table. MCMV pays builders for the dwellings it commissions, so its money enters the same accounts as any other purchase of construction. Births, deaths, unions and migration change the population. The model starts from the 2010 Census and runs the metropolitan areas of Brazil's 27 capitals with one set of parameters. The Supplementary Information describes it with the ODD protocol \citep{grimm_odd_2020}.

In the policy test the federal government raises MCMV's budget from 0.09\% to 0.25\% of the metropolitan area's GDP a year in 2026--2030 and returns it to 0.09\% from 2031. Under the higher budget each metropolitan area gains dwellings and more and smaller families, and more of its poorest families own their dwelling. It keeps these gains after 2030. After 2030 the dwellings outside the programme cost slightly less. Construction jobs return to the reference level by 2034, while jobs in other sectors stay above it. A policymaker can thus compare housing interventions by their effects on families, places and jobs.

Section~\ref{sec:related} sets out agent-based models of housing markets, of cities and of regional economies, and how such models are calibrated and validated. Section~\ref{sec:model} describes PolicySpace3 and Section~\ref{sec:scenarios} the two MCMV budgets we compare. Section~\ref{sec:validation} reports calibration and validation, Section~\ref{sec:results} the effects of the higher budget, Section~\ref{sec:discussion} discusses them and Section~\ref{sec:conclusion} concludes.

\section{Related models}\label{sec:related}

Agent-based models of the housing market represent households of different ages, incomes and wealth, dwellings of different quality, and each household's tenure as renter, first-time buyer, home mover or buy-to-let investor \citep{borsos2026}. The first data-driven model of this kind covered the Washington, DC area \citep{geanakoplos2012, pangallo_delriochanona2026}. \citet{geanakoplos2026} argues that a modeller can estimate the behavioural rules of a housing model from data. Ten years of a city's records of bids and offers through brokers might show that a homeowner lists a dwelling somewhat above the mean price of comparable sales in the past six months and lowers the asking price every few months while the dwelling remains unsold. The modeller can then check the whole model against vacancy rates, time on the market and the numbers of renters and owners, and check whether the same or similar rules work across dozens of cities.

A line of such models built at central banks covers the housing markets of the United Kingdom, Denmark, Italy, Spain, Hungary and France \citep{borsos2026}. These models study limits on loan-to-value, loan-to-income and debt-service-to-income ratios.

In the housing market of PolicySpace3 a household either rents or buys, landlords let their vacant dwellings to tenants, the price of a listed vacant dwelling falls with each month on the list, and the bank caps a household's instalment at a share of its permanent income, a debt-service-to-income limit. The model runs all 27 metropolitan areas with one set of parameters, and Section~\ref{sec:validation} checks each metropolitan area's vacancy and its house price over household income.

For \citet{baptista2016}, housing models gain from a spatial component, but it makes them much more complex, so most spatial agent-based models of housing represent the environment in a simplified way, often as small grids. \citet{evans2021} represent the 38 local government areas of Greater Sydney as the nodes of a graph. They note that models that measure attractiveness by distance to a centre fit poorly in polycentric cities and with agents who do not want to live near the centre.

Buyers in \citet{evans2021} choose the most expensive dwelling they can afford, as in the Washington, DC model \citep{axtell2014, goldstein2017}. In U-TRANS, a buyer weighs a dwelling's asking price, the distance to work and the mean income of its neighbourhood, which stands for the neighbourhood's quality and amenities \citep{ge_furtado2023}. In PolicySpace2 the asking price depends on the dwelling's size, its quality and the quality-of-life index of its neighbourhood, which changes monthly with the taxes the municipality invests \citep{alves_furtado2022}.

PolicySpace3 places dwellings and firms at points within the weighting areas of the 2010 Census, each with the establishments that RAIS, the Ministry of Labour's annual registry of formal employers, records there \citep{rais2010}, and measures distance between those points. Employment centres form wherever establishments cluster, so a metropolitan area can have several. A buyer buys the most expensive dwelling it can afford among those it sees. A dwelling's price is its size times its quality times the quality-of-life index of its weighting area, and it rises with the income of the weighting area's residents. Distance affects households' purchases of goods and employers' hiring, since employers rank job seekers by commuting cost and wage (Section~\ref{sec:model:space}).

In agent-based macroeconomic models prices form through transactions \citep{lengnick2013}. In the baseline model of \citet{lengnick2013}, a firm opens a new position when its inventory falls below a lower bound, fires a worker when it rises above an upper bound, and considers a change of price only when its inventory is unsatisfying. \citet{dawid_agent-based_2018} take the life-cycle and permanent-income consumption function as the benchmark for households. 

\citet[p.~613]{borsos2026} describe the central-bank housing models as partial, ``in the sense that they all focus exclusively on the housing and mortgage markets, thereby neglecting the multiple feedback effects between these sectors and the rest of the economy''. The model of \citet[p.~1]{mero2023} represents all four million Hungarian households and the whole housing stock, with a construction sector, buy-to-let investors and credit, in an ``exogenous macroeconomic environment''. \citet{bardoscia2025} place a housing agent-based model inside a macroeconomic one, so that a corporate sector sets household income and consumption. Their model leaves out an active construction sector, because ``incorporating a construction sector without accounting for population growth or a mechanism for housing depreciation would destabilise the model, leading to a collapse in prices'' \citep[p.~4]{bardoscia2025}.

Most agent-based macroeconomic models do not consider multi-regional settings, and Eurace@Unibi and LAGOM are among the exceptions \citep{dawid_agent-based_2018}. Lagom regiO places each agent in one of a user-chosen number of regions and reads its economic data in a format close to national statistics, such as input--output tables \citep{wolf2013}. \citet{poledna2023} build a model of a small open economy from national and sector accounts, input--output tables, government statistics, census and business demography data. In it, households use part of their income to invest in dwellings.

PolicySpace3 joins a housing market with tenure, credit lines and household formation to a regional economy of input--output sectors. In the model, firms revise their prices from their stock against demand, and they hire and fire to close the gap between capacity and their sales plan. Households spend their permanent income. Builders are construction firms that build dwellings, and births, deaths, unions and migration change the population of the metropolitan area (Section~\ref{sec:model}). Firms buy intermediate inputs in the proportions of the regionalised input--output table, and each metropolitan area is a small open economy of municipalities. Every payment moves money between accounts, and a run that creates or loses money outside them breaks a hard constraint of calibration (Section~\ref{sec:validation}).

PolicySpace3 is stock-flow consistent. Stock-flow consistency (SFC) comes from the post-Keynesian accounting of \citet{godley_lavoie2007}. In this framework, every flow is a payment by one sector and a receipt by another, and every stock, such as money, loans or wealth, is the sum of past flows. A model is stock-flow consistent when ``for any transaction the (real and financial) flows of all involved agents sum up to zero, such that there are no (hidden) inflows or outflows'' \citep[p.~46]{dawid_agent-based_2018}. Agent-based macroeconomic models adopted this accounting so that each agent's money can be traced to the transactions that moved it, and for \citet[p.~378]{caiani2016} ``Stock Flow Consistency should be a property of every macroeconomic model''. Without it, money can appear or vanish through a modelling error, and a policy effect cannot be told apart from that error. In a regional model the accounts close only if the rest of the country is one of the agents, since money crosses the border through trade, taxes, transfers and credit.

Empirical validation of economic agent-based models mostly follows the indirect calibration approach \citep{Fagiolo2019}. The modeller bases the description of micro behaviour and interactions on empirical and experimental evidence, and then uses empirical data to narrow the range of parameter values \citep{windrum2007}. With rich enough data, the modeller can also set the initial conditions directly from them \citep{Fagiolo2019}. PolicySpace3 starts from the 2010 Census and RAIS, and most of its parameters come from data or are set in the code. We restrict four parameters by history matching against observed levels in four capitals, screen the 43 parameters set in the code, and evaluate all 27 metropolitan areas, 23 of which took no part in calibration (Section~\ref{sec:validation}).

\section{The model}\label{sec:model}

\begin{figure}[!htbp]
\centering
\includegraphics[width=\textwidth]{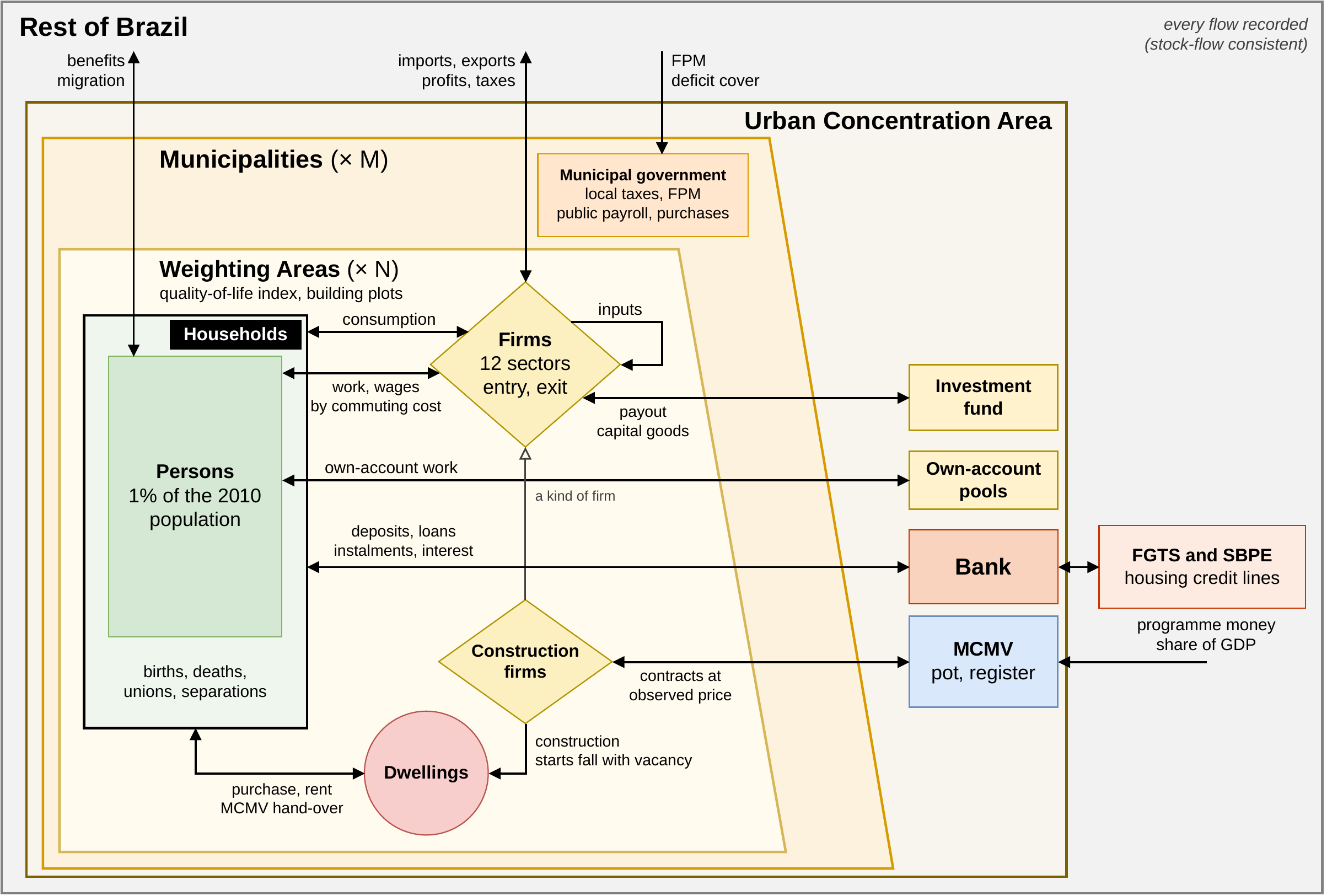}
\caption{Entities and flows of PolicySpace3. A run represents one urban concentration area, its $M$ municipalities and their $N$ Census weighting areas. Persons live in households and work for firms, for government firms or in the own-account pool of their sector. Construction firms are firms that also build dwellings (hollow arrowhead). Arrows show flows of goods, work, money and dwellings, in both directions where they have two heads. Arrows that cross the edge of the urban concentration area are flows with the rest of Brazil. Persons are 1\% of the 2010 Census population and firms 1\% of the formal establishments in the 2010 RAIS.}
\label{fig:model}
\end{figure}

\subsection{Regional economy}\label{sec:model:economy}

Each run represents the economy of one urban concentration area (Figure~\ref{fig:model}). Its firms belong to the twelve sectors of the Brazilian input--output table \citep{ibge_matriz_2018}: agriculture, mining, manufacturing, utilities, construction, trade, transport, business services, financial services, real estate, other services and government. Each metropolitan area holds 1\% of its formal establishments in the 2010 RAIS registry \citep{rais2010}, and the sectors of these firms are in proportion to each sector's share of formal employment in the urban concentration area. Each firm produces a single product \citep{gaffeo2008} and sells it to five kinds of buyer: households, government firms, the investment fund, the rest of Brazil and other firms, which use it as an intermediate input. Construction firms also build dwellings. A dwelling is finished when the builder's stock of its own product covers the dwelling's cost of works, and the builder uses up that stock.

Firms produce with a Leontief technology. A firm of sector $j$ needs $a_{kj}$ units of each product $k$ per unit of output, in the fixed proportions of the national input--output table, so its inputs are perfect complements and its output is limited by the scarcest of them \citep{miller2022input}. Its planned output $Q^{*}$ is already limited by the capacity of its workers. The firm buys a share $s_k$ of each product from firms in the metropolitan area and the rest from the rest of Brazil, and a local and an imported unit are the same good. Households, government firms and the investment fund also buy the share $s_k$ of each product in the metropolitan area. The local share follows the interregional adjustment of \citet{haddad_matriz_2025}. A metropolitan area meets its own demand for a product up to its supply, times a factor $F_k$ that measures how tradable the product is between regions:
\begin{equation}
s_k = F_k \min\left( 1,\ \frac{X_k}{D_k} \right), \qquad E_k = X_k - s_k D_k, \qquad
Q = \min\left( Q^{*},\ \min_{k} \frac{M_k}{a_{kj}} \right),
\label{eq:trade}
\end{equation}
where $X_k$ is the metropolitan area's output of product $k$, $D_k$ its demand, $E_k$ its exports, $M_k$ the firm's stock of input $k$ and $a_{kj}$ the national input coefficient of product $k$ in sector $j$. The minimum runs over the products with $a_{kj} > 0$. The shares and exports are computed from the metropolitan area's simulated output and demand in the first month and again in the fourth and then remain fixed. Construction and government keep $s_k = F_k$ and export nothing.

A firm pays its workers the labour share of the value added it made in the month, $\Omega = \omega_j (R - N)$, where $R$ is its revenue net of taxes on products, $N$ its input cost and $\omega_j$ the sector's labour share in the national accounts \citep{ibge_tru2015}. A builder receives the price of each dwelling it sells, or hands over to MCMV, over the following twelve months and pays wages from it for a year. Each firm keeps a buffer of a few months of its costs and pays out the cash above it. A share of the payout goes to the metropolitan area's investment fund, which buys capital goods in the composition of national investment \citep{ibge_tru2015}, and the rest goes to owners outside the metropolitan area.

Each month every dwelling, occupied or vacant, receives a price from its floor area $\mathcal{S}_h$, its quality $\mathcal{Q}_h$ and the quality-of-life index $\mathcal{I}_r$ of its weighting area \citep{rosen1974, malpezzi2002, rosenthal_ross2015}:
\begin{equation}
p_h = \Lambda\, \mathcal{S}_h\, \mathcal{Q}_h\, \mathcal{I}_r\, f(T_h) \left( 1 + \nu_H \tilde{Y}_r \right) \mathcal{V}(V), \qquad
\mathcal{V}(V) = \min\left( \max\left( 1 + \gamma_V (V^{*} - V),\ \underline{\vartheta} \right),\ \bar{\vartheta} \right),
\label{eq:price}
\end{equation}
where $\Lambda$ is the metropolitan area's price scale, $f(T_h)$ lowers the price with the months $T_h$ the dwelling has stood vacant on the market \citep{geanakoplos2026, ge_furtado2023}, $\tilde{Y}_r$ is the median income of the neighbourhood, scaled from 0 in the poorest to 1 in the richest \citep{ge2017, denadai_lepri2018, ge_furtado2023}, and $V$ is the vacancy rate of the urban concentration area, with reference rate $V^{*}$. A tenancy starts at the rent $p_h r_H / 12$, with $r_H$ the gross rental yield \citep{fipezap2010}, and the rent stays fixed while it lasts. Builders value a planned dwelling by its floor area, quality, quality-of-life index and vacancy term, and build where that value exceeds the cost of works and land.

The vacancy term follows the rent adjustment of \citet{rosen_smith_1983}, in which rents rise when vacancy is below its normal level and fall when it is above. PolicySpace3 applies it to the level of every price in the metropolitan area at once. A programme that adds dwellings to the stock raises vacancy and lowers all prices together.

Each municipality keeps its share of the taxes on products collected in its weighting areas and all its transaction and property taxes \citep{alves_furtado2022, stn_finbra2010}. It also receives from the federal government its observed transfer per resident from the Municipal Participation Fund (Fundo de Participação dos Municípios, FPM) \citep{stn_fpm}. The other taxes on products and the labour, firm, bank and import taxes leave the metropolitan area. The municipality pays a public payroll for the observed shares of federal, state and municipal staff \citep{ipea_atlas_estado}, with the purchases and public investment that go with it. The rest of Brazil pays the part of these costs that the municipal revenue $B_m$ does not cover,
\begin{equation}
E_m = \max\left( 0,\ (1 + g + n_G + \iota_G)\, T_m - B_m \right),
\label{eq:public}
\end{equation}
where $T_m$ is the payroll, $g$ and $n_G$ the purchases of goods and of inputs per unit of payroll in the input--output table and $\iota_G$ public investment per unit of payroll. The municipality invests the revenue above these costs.

The rest of Brazil buys the metropolitan area's exports, sells its imports, receives taxes and profits, and pays federal benefits, FPM, the public spending above municipal revenue, FGTS and SBPE loans and the money of the housing programme. FGTS is the workers' severance fund (Fundo de Garantia do Tempo de Serviço) and SBPE the savings and loan system (Sistema Brasileiro de Poupança e Empréstimo), and both lend for housing. The model records each of these flows every month, and the money held by households, firms, the bank and the government changes only through them \citep{caiani2016, dawid_agent-based_2018}. The model therefore measures how much programme money leaves the metropolitan area through imports, taxes and profits and how much stays.

\subsection{Space and commuting}\label{sec:model:space}

A run's space consists of the municipalities of one urban concentration area of the Brazilian Institute of Geography and Statistics (IBGE), divided into the weighting areas (\textit{áreas de ponderação}) of the 2010 Census sample \citep{ibge_censo_2010, alves_furtado2022}. Dwellings and firms are located at points inside their weighting area, and distances are straight lines between points. Each weighting area has a quality-of-life index that grows with the value added per resident of its municipality \citep{alves_furtado2022, ibge_pib_municipios2010}. The index enters the price of its dwellings (Equation~\ref{eq:price}).

Households and employers weigh distance in two choices. A household buys each product from a sample of local firms, from the cheapest or from the nearest to its dwelling with equal probability \citep{alves_furtado2022}. An employer ranks the job seekers it samples by commuting cost and offered wage \citep{neugart_agent-based_2018}:
\begin{equation}
S_{vi} = \beta_H \ln \tilde{t}_{vi} + (1 - \beta_H) \ln \tilde{w}_v,
\label{eq:hiring}
\end{equation}
where $\tilde{t}_{vi}$ is one minus the commuting cost of seeker $i$ to the firm of vacancy $v$, normalised over the sample, and $\tilde{w}_v$ the firm's offered wage, normalised over the month's vacancies. The commuting cost is the distance times the cost per kilometre by car or by public transport, and car ownership rises with wage. A worker who commutes by public transport pays the fare up to a share of its wage, and the employer pays the rest, as under the Brazilian \textit{vale-transporte} benefit. Fares are household purchases from transport firms.

\subsection{Housing policy}\label{sec:model:policy}

MCMV Faixa 1 is the part of Minha Casa Minha Vida which provides new dwellings to low-income families, funded by the federal budget \citep{cmap2020}. In PolicySpace3, the programme's funding comes from outside the urban concentration area. Each month every municipality adds a share of its GDP to one programme account for the whole metropolitan area, and the account pays for dwellings that builders build under contract. The balance $P$ of the account in month $t$ is
\begin{equation}
P_t = P_{t-1} + \frac{s_t}{100} \sum_{m} Y_{m,t} - \bar{c}_y\, H_t,
\label{eq:mcmv-pot}
\end{equation}
where $s_t$ is the programme's share of GDP in the period, $Y_{m,t}$ the monthly GDP of municipality $m$, $\bar{c}_y$ the contract price per dwelling in year $y$ and $H_t$ the dwellings handed over in the month.

The contract price is the median price per dwelling of the metropolitan area's MCMV contracts in the year \citep{mcid_mcmv2026}. Each month, the programme offers contracts to builders in random order, at most one to each, while the account's balance minus the price of the contracts not yet handed over covers one more contract. A builder takes a contract in a weighting area chosen at random among those where the contract price exceeds the cost of works and land, and builds it as it builds the dwellings it sells. When the dwelling is complete, the programme gives it to a household that owns no dwelling and whose permanent income fell below the programme's limit in the last twelve months. It pays the builder over the following twelve months. The new owners leave their rented dwellings, which return to the rental market.

Households that buy in the market borrow from one of three credit lines, assigned by the rank of their permanent income among the households entering the market. Households with the lowest incomes borrow from FGTS and those in the middle bracket borrow from SBPE, at the observed rates of each line \citep{bcb_sgs} and with higher loan-to-value caps. The remaining households borrow from the bank at the market rate. FGTS and SBPE lend money from outside the metropolitan area, up to a share of each municipality's GDP per month.

\subsection{Credit}\label{sec:model:credit}

A single bank takes the deposits of the metropolitan area's households and makes market mortgages. The FGTS and SBPE lines lend from outside the metropolitan area (Section~\ref{sec:model:policy}). Each month the bank sets the real rates of deposits and of the three credit lines from their observed series. A household's instalment may not exceed a share $\delta_I$ of its permanent income $Y$ \citep{borsos2026}, so at the rate $r$ of its line and with a term of $n_L$ months the largest loan under constant amortisation is
\begin{equation}
\bar{P} = \frac{\delta_I Y}{1/n_L + r}.
\label{eq:loan}
\end{equation}
The term ends when the household's oldest member reaches 70 and lasts at most 30 years. A household holds at most one loan. Credit supply is constrained differently across lines. Market loans face capital and balance-sheet constraints: a reserve requirement on deposits and a cap on the bank's loan book. FGTS and SBPE loans face directed-credit constraints: each line's monthly fund availability in the dwelling's municipality.

Borrowers pay their instalments each month from savings and deposits. Market instalments return to the bank, and FGTS and SBPE instalments leave the metropolitan area. The bank's equity above its initial target leaves the metropolitan area each month, and money from outside covers a shortfall.

\subsection{Demography}\label{sec:model:demography}

Each month persons age by one month, die at the mortality rate of their state, sex, age and year in the IBGE population projection \citep{ibge_projecao2018}, and women give birth at the fertility rate of their state, age and year. Single adults form unions and couples separate at the 2010 rates by sex and age group \citep{ibge_censo_2010, ibge_registro_civil2010}. When partners from two households form a union, they set up a new household if each of them lives with another adult. Otherwise, the partner who lives alone is joined by the other. A new household, whether formed by a union or a separation, comes into existence only if it buys or rents a vacant dwelling. If it finds none, its members remain in their original households. 

Each municipality $m$ follows a population path from its population at the start of the run, $N_{m,0}$, grown at its Census rate of 2010--2022 \citep{ibge_censo_2010, ibge_censo_2022}:
\begin{equation}
N^{*}_{m,t} = N_{m,0} \left( \frac{P_{m,2022}}{P_{m,2010}} \right)^{\tau/12},
\label{eq:population}
\end{equation}
where $\tau$ counts the years since the start and $P_{m,2010}$ and $P_{m,2022}$ are the Census populations. A municipality below its population path receives immigrant households for a twelfth of the gap each month. They arrive in households of the municipality's 2010 mean size, copy residents of the urban concentration area drawn at random, and stay only if they manage to rent a vacant dwelling in the municipality. A municipality above its population path loses residents drawn at random.

\subsection{Schedule and implementation}\label{sec:model:schedule}

A run advances in monthly steps from January 2010 and, in this paper, ends in December 2034. A month has fifteen stages in fixed order: interest rates, building plots, firm exit and entry, production, demography, consumption, rent and instalments, wages, taxes and prices, construction, the labour market, the housing market, savings, public finance, the housing programme and output. Firms produce before households buy, and they pay wages after selling, so a household spends the previous month's wages. At each stage, agents act sequentially, and each sees the stocks, prices and vacancies left by those before it. The Supplementary Information sets out each stage.

A run's seed fixes every random draw, from the initial population to the last housing market. Runs that differ only by a policy share the seed, so their difference is the effect of the policy in that run. PolicySpace3 is written in Python.

\section{Policy scenarios}\label{sec:scenarios}

\begin{figure}[!htbp]
\centering
\includegraphics[width=\textwidth]{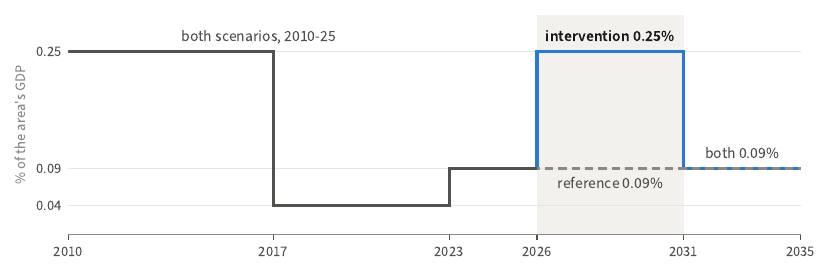}
\caption{MCMV budget as a share of the metropolitan area's GDP in the two scenarios. Both scenarios follow the same budget until 2025. From 2026 the federal government invests 0.09\% in the reference and 0.25\% in the intervention in 2026--2030 (shaded), and 0.09\% in both from 2031.}
\label{fig:budget}
\end{figure}

We compare two MCMV budgets in the urban concentration areas of the 26 state capitals and Brasília. Both scenarios follow the observed budget until 2025: 0.25\% of the metropolitan area's GDP a year in 2010--2016, 0.04\% in 2017--2022 and 0.09\% in 2023--2025 (Figure~\ref{fig:budget}). These shares are the federal subsidies to MCMV as a share of Brazil's GDP \citep{cmap2020, osu2022, osu2023, osu2025}. In the reference scenario, MCMV receives 0.09\% from 2026 to 2034. In the intervention scenario, it receives 0.25\% in 2026--2030 and 0.09\% again from 2031 on. We run both scenarios in each metropolitan area with the same ten seeds, from 2010 to 2034.

An effect is the intervention run minus the reference run for the same metropolitan area and seed. The two runs are identical until December 2025. We pool the effects over the 27 metropolitan areas and ten seeds. An effect in per cent is the sum of the effects over the sum of the reference values, so each metropolitan area is weighted by its size. São Paulo holds 27\% of the residents of the 27 metropolitan areas and receives 35\% of the extra money, so it has the most weight in these effects. An effect on a rate, such as unemployment, is the mean over metropolitan areas in percentage points. The 90\% intervals come from a bootstrap that resamples the metropolitan areas. We report two windows, 2026--2030, during which the higher budget lasts, and 2031--2034, after it returns to 0.09\%.

\section{Calibration and validation}\label{sec:validation}

Most parameters of PolicySpace3 come from data or are set in the code, and Tables~A.3--A.13 of the Supplementary Information give the value and source of each. Four parameters are calibrated: the exponent of productivity on years of study, the monthly probability that a firm revises its price, the monthly probability that a firm adjusts its staff, and the response of builders' planning to vacancy. The model uses the same values in every urban concentration area, so the metropolitan areas differ only in their data.

\begin{figure}[!htbp]
\centering
\includegraphics[width=\textwidth]{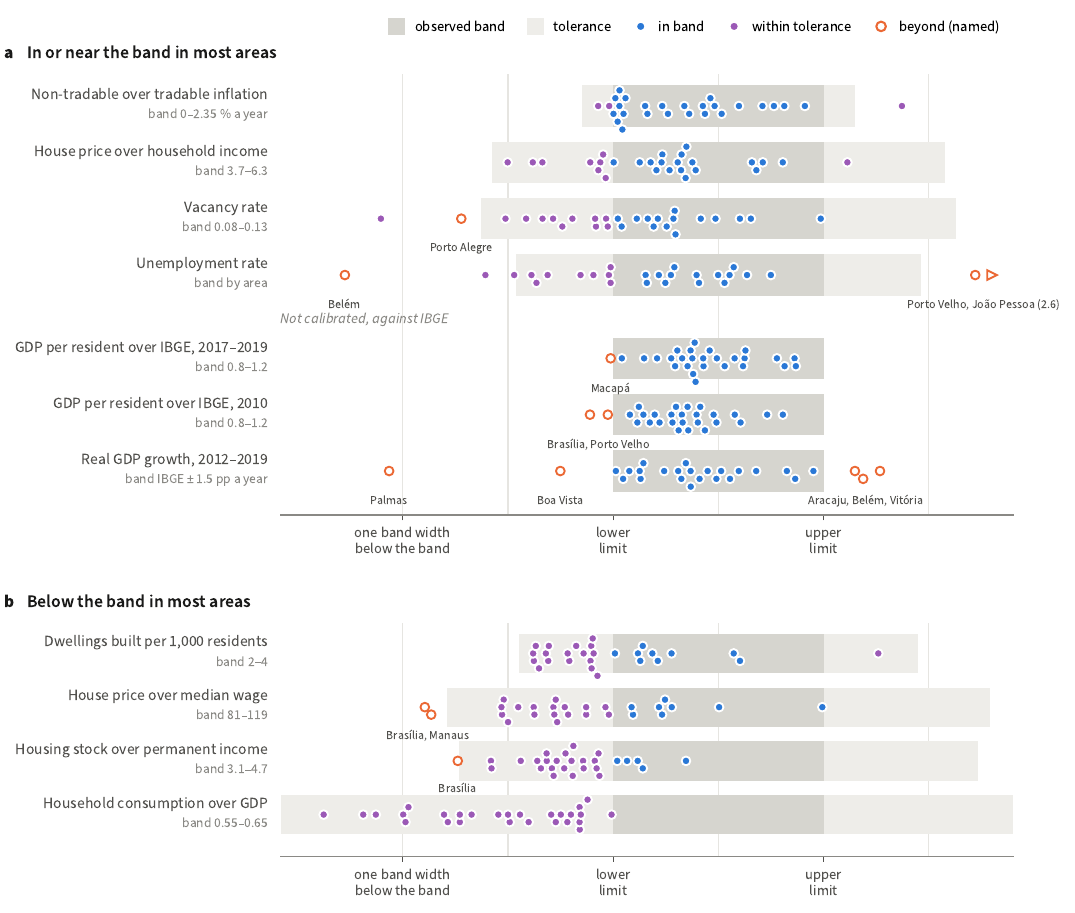}
\caption{Calibration and validation, reference scenario. Each dot is the mean over ten seeds of one level in one of the 27 urban concentration areas. We calibrated four parameters in Belo Horizonte, Fortaleza, Goiânia and Palmas, and the other 23 areas took no part in calibration. The horizontal axis places the level within the metropolitan area's band, with 0 at the lower limit and 1 at the upper limit. Dark grey marks the band and light grey the calibration's tolerance, $I \leq 3$ in Equation~\ref{eq:implausibility} with the seed term set to zero. Blue dots lie in the band, purple dots outside it with $I \leq 3$, and hollow orange dots, named, have $I > 3$. Triangles mark metropolitan areas beyond the right edge, with their position in brackets. The three IBGE rows validate the model on series not used in calibration and have no tolerance. Panel a holds the levels for which most metropolitan areas lie in or near the band, panel b those for which most lie below it. Sources of the bands are in Table~B.1 of the Supplementary Information.}
\label{fig:validation}
\end{figure}

We set the four parameters by history matching against observed levels \citep{andrianakis2015}. We ran a Latin hypercube sample of 32 parameter sets in four capitals, Belo Horizonte, Fortaleza, Goiânia and Palmas, with two seeds each, from 2010 to 2019. We scored each run on the mean of its last 36 months, 2017--2019, against the observed bands of the eight levels of Figure~\ref{fig:validation} and of household income per resident. The implausibility of a level $x$ with band $[b_L, b_H]$ is
\begin{equation}
I = \frac{\max\left( b_L - x,\ x - b_H,\ 0 \right)}{\sqrt{s^2 + \left( 0.1\, \tfrac{b_L + b_H}{2} \right)^2}},
\label{eq:implausibility}
\end{equation}
where $x$ is the mean over seeds and $s$ the standard deviation across seeds. A set survives when no run breaks a hard constraint and every level in every metropolitan area has $I \leq 3$, the cut-off that \citet{andrianakis2015} take from Pukelsheim's three-sigma rule. The hard constraints are unemployment of 30\% or more, prices growing 5\% a year or more, real GDP growth outside $-5$ to 15\% a year, and money created or lost outside the accounts (SFC violation). The calibrated values are those of the surviving set with the smallest largest implausibility.

We evaluate the model's reference scenario (Section~\ref{sec:scenarios}) in all 27 metropolitan areas, with ten seeds each. Twenty-three of them took no part in calibration. Figure~\ref{fig:validation} places each metropolitan area's 2017--2019 level within its observed band, and Table~B.1 of the Supplementary Information gives the median and range of each level. Twenty-one metropolitan areas, among them the four used in calibration, keep every level at $I \leq 3$.

Vacancy, house price over household income, non-tradable inflation and unemployment lie within their bands or within the calibration's tolerance in 24 to 27 metropolitan areas (Figure~\ref{fig:validation}a).

Four levels lie below their bands in most metropolitan areas (Figure~\ref{fig:validation}b): dwellings built per resident, house price over the median wage, the housing stock over permanent income, and household consumption over GDP. They lie within the tolerance in 25 to 27 metropolitan areas. Dwellings built per resident fall below their band in 2017--2019, when the MCMV budget falls from 0.25\% to 0.04\% of GDP.

Two series stay out of calibration. GDP per resident lies within 20\% of IBGE's in both 2010 and 2017--2019 in 24 metropolitan areas. Brasília (0.76 of IBGE's) and Porto Velho (0.79) fall below it in 2010, and Macapá (0.80) in 2017--2019. Real GDP growth in 2012--2019 lies within 1.5 percentage points a year of IBGE's in 22 metropolitan areas, and across metropolitan areas the simulated and observed rates correlate at 0.35.

No run breaks a hard constraint in its first ten years. Later, unemployment passes 30\% in some seeds of three metropolitan areas, Porto Velho from 2025 (4 of 10 seeds), Palmas from 2026 (3) and Rio Branco in 2032 (1).

Each municipality's population follows its 2010--2022 Census growth path as far as immigrants find vacant dwellings to rent (Supplementary Information, Section A). In 2022 the population lies below that path in all 27 metropolitan areas, by a median of 2.9\%, and by more than 5\% in nine. The largest gaps are in Florianópolis (17.8\%), Boa Vista (14.9\%) and Palmas (10.8\%).

Persons per family fall from 2010 to 2022 in 21 of the 27 metropolitan areas, and their ranking by persons per family in 2022 matches the Census ranking of residents per household (rank correlation 0.90). The fall comes close to the Census fall in the metropolitan areas where population grew least: Salvador ($-16.0\%$ against $-18.5\%$), Rio de Janeiro ($-11.6\%$ against $-14.5\%$) and Porto Alegre ($-11.7\%$ against $-14.3\%$). Over all metropolitan areas the median fall is 4.8\%, against 16.2\% in the Census, and the gap grows with the metropolitan area's population growth (rank correlation 0.82). Within the 15 metropolitan areas with five or more municipalities, municipal population growth matches the Census ranking (median rank correlation 0.86). Table~B.2 of the Supplementary Information sets out these comparisons.

As a sensitivity analysis, we screened the 43 behavioural parameters set in the code in Goiânia and Aracaju, most of them from half to one and a half times their value (Supplementary Information, Section B.1). Nineteen of them move at least one level of Figure~\ref{fig:validation}. Every parameter moves the housing levels by less than the 27 metropolitan areas differ from each other. The number of firms a consumer compares before buying moves unemployment and non-tradable inflation by more than that in Aracaju.

We then ran the reference scenario and the intervention with each of these 19 parameters at either end of its range. The intervention adds dwellings and families at every end. The price of dwellings outside the programme falls after 2030 in about two thirds of the cases, and in 15 of the 27 metropolitan areas at the code values.

\section{Results}\label{sec:results}

\begin{figure}[!htbp]
\centering
\includegraphics[width=\textwidth]{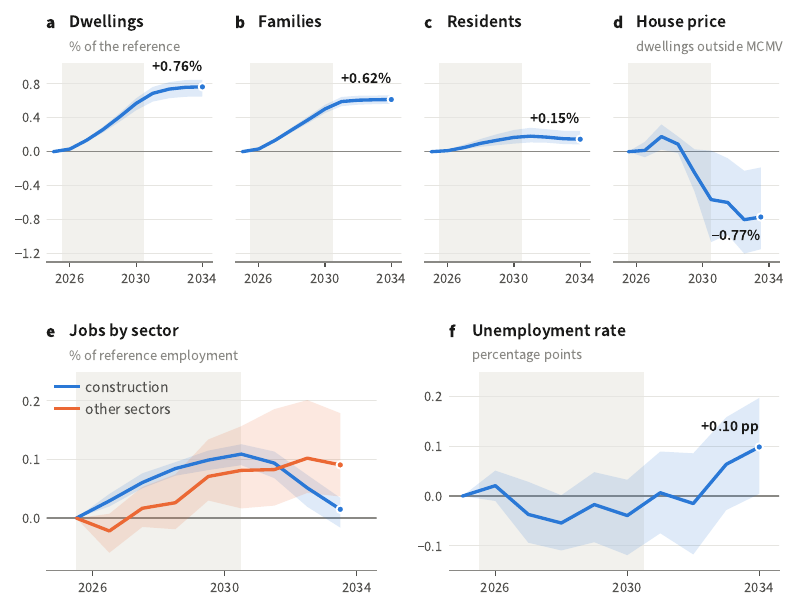}
\caption{Effects of the higher MCMV budget over time. Intervention minus reference, pooled over 27 metropolitan areas and 10 seeds, with 90\% intervals from a bootstrap over metropolitan areas. The higher budget of 2026--2030 is shaded. Panels a, b, c and f show annual means. House price (d) is the mean price of the dwellings held by families outside MCMV, which leaves the new MCMV units out. Jobs (e) are the change in construction and other-sector employment as a share of reference employment. Panels d and e use January counts.}
\label{fig:paths}
\end{figure}

Every metropolitan area gains dwellings and families under the higher budget and keeps both after 2030 (Figure~\ref{fig:paths}a--c). In 2034 the stock of dwellings is 0.76\% above the reference and the number of families 0.62\% above it. Residents rise by 0.15\%. In 2031--2034 the metropolitan areas hold 27\% more MCMV beneficiary families than the reference.

\begin{figure}[!htbp]
\centering
\includegraphics[width=\textwidth]{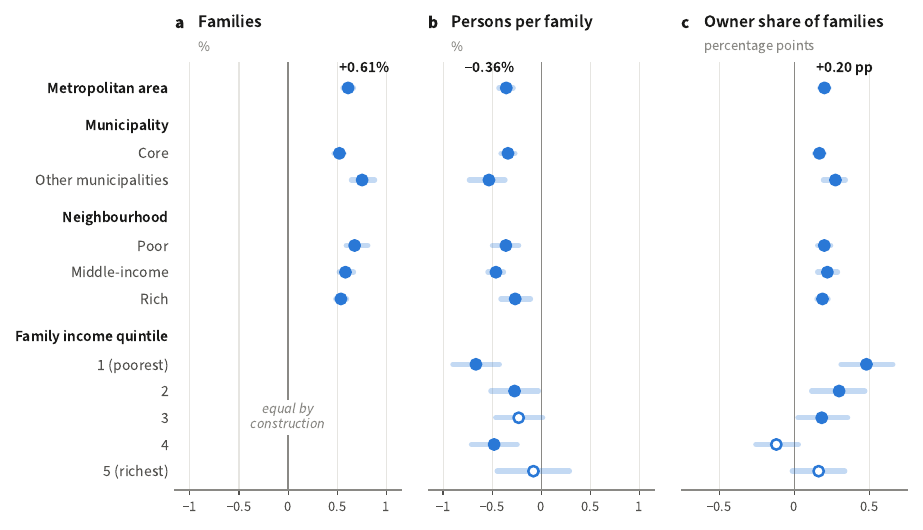}
\caption{Effects of the higher MCMV budget by place and income, 2031--2034. Intervention minus reference in January of 2032, 2033 and 2034, pooled over 27 metropolitan areas and 10 seeds, with 90\% intervals from a bootstrap over metropolitan areas. Hollow dots mark intervals that include zero. The core is the state capital, and the other municipalities form the rest of its metropolitan area. Neighbourhoods are Census weighting areas grouped in terciles of 2010 income per person. Income quintiles rank families by permanent income per person and hold equal numbers of families, so panel a has no quintile values. Owners include MCMV beneficiaries. Neighbourhood rows leave out São Paulo, whose runs do not record each family's weighting area.}
\label{fig:whom}
\end{figure}

Families grow four times as fast as residents, so most of the extra families form among people already in the metropolitan area. A couple or a separated partner sets up a new household only when they find a vacant dwelling (Section~\ref{sec:model:demography}), and with the extra dwellings more of them do so. In January 2032--2034 each run holds 64 more families of one or two members than the reference and 4.1 fewer of three or more, and persons per family fall by 0.36\% (Figure~\ref{fig:whom}b). In the model these are adults who would otherwise have stayed in a household with other adults.

Dwellings outside the programme become slightly cheaper after 2030. The mean price of the dwellings held by families outside MCMV changes by $-0.10\%$ (90\% interval $-0.27$ to 0.12) in 2026--2030 and by $-0.72\%$ ($-1.14$ to $-0.23$) in 2031--2034, after the budget returns to its reference level (Figure~\ref{fig:paths}d). The mean over all occupied dwellings falls by 1.18\% in 2031--2034, because the new MCMV units are of the lowest quality and cost less than the average dwelling.

Mean rent does not move ($+0.03\%$, 90\% interval $-0.07$ to 0.12). The families that rent on an income of up to three 2010 minimum wages and pay more than 30\% of it in rent, the excess-burden component of the housing deficit, rise by 0.70\% in 2031--2034 (90\% interval 0.46 to 1.05), as fast as families, so their share of families does not move. Families of one or two members account for the whole rise. About 8 of the 64 extra small families in each run are in excess burden, and the number of larger families in excess burden does not change.

Construction jobs rise while the higher budget lasts and fall back after it (Figure~\ref{fig:paths}e). They reach about 0.1\% of reference employment in 2030--2031 and return to the reference level by 2034. Jobs in the other sectors, mostly trade, other services, manufacturing and transport, rise from 2029 and stay 0.07\% to 0.10\% above the reference to 2034. In January, total employment is 0.19\% above the reference in 2031 and 0.11\% above it in 2034.

Unemployment is 0.10 percentage points higher in 2034 (Figure~\ref{fig:paths}f). Across metropolitan areas, the rise in unemployment follows the rise in residents (rank correlation 0.58).

Most of the extra money leaves the metropolitan area. For each real of extra MCMV money in 2026--2034, the metropolitan area's GDP over the period rises by 0.55 reais (90\% interval 0.30 to 0.74). Of each real, 0.56 pays for imports, 0.25 leaves as profits paid out of the metropolitan area and 0.18 as taxes to other levels of government. In São Paulo GDP rises by 0.66 reais per real of extra money, and in the other 26 metropolitan areas by 0.50. Annual real GDP lies up to 0.10\% above the reference, and its interval excludes zero from 2028 to 2034.

The other municipalities of each metropolitan area gain more families than the core (Figure~\ref{fig:whom}a). They receive 48\% of the extra MCMV dwellings of 2026--2030 and hold 40\% of the residents. In 2031--2034 families rise by 0.75\% outside the core and by 0.52\% in the core. Across neighbourhoods the gain ranges from 0.54\% in the richest tercile to 0.68\% in the poorest.

The share of families that own their dwelling rises by 0.20 percentage points (Figure~\ref{fig:whom}c). It rises by 0.48 points in the poorest income quintile and by 0.30 points in the second. In the two richest quintiles the change is indistinguishable from zero. Persons per family fall in every group, most in the poorest quintile ($-0.67\%$).

How much would it matter to aim the programme at the poorest families? In the runs above, the queue follows administrative order, taking weighting areas by their code and, within each, households by when they registered (Supplementary Information, Section~A). We compared this queue with full targeting, which serves the poorest eligible households first, running both budgets in Goiânia over ten seeds. Full targeting leaves the totals about the same. Beneficiary families rise by 24\% in 2031--2034 under full targeting and by 23\% under the queue, families by 0.38\% against 0.42\%, and residents by 0.43\% against 0.37\%. Full targeting changes who receives the dwellings. The higher budget raises the share of the poorest fifth of families that are beneficiaries by 0.67 percentage points under full targeting and by 0.35 under the queue. The share of families that rent falls by 0.20 points under the queue and does not move under full targeting.

\begin{figure}[!htbp]
\centering
\includegraphics[width=\textwidth]{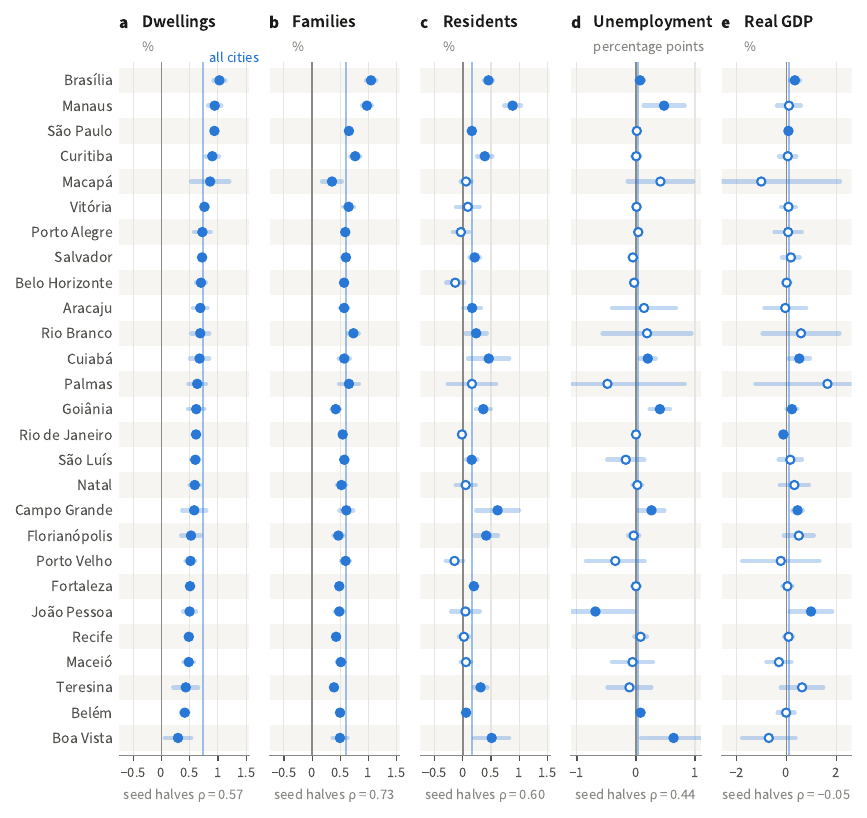}
\caption{Effects of the higher MCMV budget by metropolitan area, 2031--2034. Each dot is the mean of intervention minus reference over 10 seeds, with a 90\% interval from the standard error across seeds. Hollow dots mark intervals that include zero. Areas are ordered by the effect on dwellings, and the vertical line marks the effect pooled over the 27 metropolitan areas. The $\rho$ under each panel is the rank correlation between the effects by metropolitan area from the first five seeds and from the last five.}
\label{fig:cities}
\end{figure}

The gain in dwellings ranges from 0.29\% in Boa Vista to 1.03\% in Brasília (Figure~\ref{fig:cities}a). It is larger where reference GDP per dwelling is high (rank correlation 0.57), because MCMV's budget is a share of GDP and buys more dwellings relative to the stock there.

We split the ten seeds into two halves to separate the ordering of metropolitan areas from seed noise. The ranking by the effect on dwellings, families, residents and unemployment is similar in the two halves (rank correlations 0.44 to 0.73, Figure~\ref{fig:cities}). The ranking by the effect on real GDP is not ($-0.05$), and we report the GDP effect only pooled over the 27 metropolitan areas.

\section{Discussion}\label{sec:discussion}
Every metropolitan area has more dwellings and more families after five years of a higher MCMV budget, and keeps them after 2030. The extra families form mostly among residents and have one or two members, and more of the poorest families come to own their dwelling. Dwellings outside the programme cost slightly less after 2030, and rents do not move. Construction jobs return to the reference level by 2034. The metropolitan area's GDP rises by about half a real for each real of extra money, and about half of each real is spent on imports from the rest of Brazil. Even in São Paulo, the largest metropolitan economy, GDP rises by less than the extra money (0.66 reais per real).

In PolicySpace3 new households occupy most of the extra dwellings. Families grow by 0.62\% against 0.76\% more dwellings, and the price of dwellings outside the programme falls only slightly while mean rent does not move. \citet{borschsupan1986} finds that household formation responds strongly to housing prices and that small rental units are the closest substitute for living in another household. In eleven US cities, \citet{asquith2023} find that new buildings lower rents in nearby units by 5 to 7 per cent, and \citet{mast2023} shows that a chain of moves started by new construction ends when new households form.

In the model the new households also keep the excess rent burden of the housing deficit from falling. About one in eight of the extra small households rents on an income of up to three minimum wages and pays more than 30\% of it in rent, so the number of families in excess burden rises as fast as families and their share does not fall.

Studies of MCMV have measured some of these effects separately. From an input--output table of São Paulo and the rest of Brazil, \citet{campos_guilhoto2017} estimate that the federal money of the programme's first phase for its lowest income band in the state, US\$1.43 billion in 2009--2011, raised GDP by US\$2.93 billion, US\$0.66 billion of it outside the state. In our runs metropolitan GDP rises by 0.55 reais for each real, and 0.56 of each real buys imports from the rest of Brazil. In \citet{moretti2011}, a local multiplier is larger when a larger share of income is spent on locally produced non-tradable goods.

\citet{hiromoto2018} compares municipalities above and below the median share of MCMV dwellings in their housing stock, with RAIS data for 2006--2014, and finds that the first gained 7.32 formal jobs per thousand inhabitants, 0.48 of them in construction, and a higher average formal wage. In our runs construction jobs return to the reference level by 2034, jobs in the other sectors stay about 0.09\% above it, and wages change little. \citet{bicego2021} could not fully verify that the programme raised dwelling prices, which agrees with the small fall in our runs.

Evaluations of MCMV report that its developments lie far from urban centres and cite the lower price of land farther away as the most common cause \citep{cmap2020}. The model places the extra dwellings in a similar way through the same mechanism. A builder takes a contract in a weighting area drawn among those where the contract price covers the works and the land, and land costs less where the quality-of-life index is lower. Outside the state capitals the model places 48\% of the extra MCMV dwellings of 2026--2030, against 40\% of residents.

The gain in dwellings differs across metropolitan areas (Figure~\ref{fig:cities}). In the scenarios each metropolitan area receives the same share of its GDP, so the money per existing dwelling is largest where GDP per dwelling is high, whatever the size of the economy. Under a federal budget divided in proportion to GDP, these metropolitan areas gain the most housing relative to their stock.

Agent-based models of the economy are often described as a promising approach \citep{dawid_agent-based_2018, poledna2023}, and their validation is moving from reproducing stylised facts to quantitative estimation against data \citep{Fagiolo2019}. Such a model also gives an account of how a policy works. \citet{gilbert2018} argue that the main benefit of a policy model is the understanding of the policy domain it provides, and that it can show the mechanisms at work and how they interact. \citet{edmonds_different_2019} note that writing a model in code makes an informal set of ideas precise, so that others can share and critique it without ambiguity, and \citet{grimm_odd_2020} observe that social-science modellers build their models from a narrative and communicate them through it. \citet{furtado2022simulation} describes simulation as a common language for modellers and policymakers and a safe space in which to test alternatives. PolicySpace3 makes its account of the programme testable. Each rule has its own inputs and switch, so a modeller can change one rule, run the policy again and see whether the account holds. The screen of behavioural parameters (Section~\ref{sec:validation}) and the full-targeting scenario (Section~\ref{sec:results}) are two such tests of the account of household formation above.

PolicySpace3 and the runs reported here have limitations. Immigrant households enter at their 2010 size, so the model lowers persons per family less than the Census does over 2010--2022, and the gap grows with population growth (Section~\ref{sec:validation}). Across the municipalities of a metropolitan area, the model ranks population growth as the Census does and household growth in the opposite order (Table~B.2 of the Supplementary Information). Household consumption over GDP lies below its observed band in most metropolitan areas. After 2022 each municipality's population follows its own 2010--2022 Census rate, so the paths after that year extend that rate. In the reference queue the programme serves eligible families in the order of their weighting-area codes, and full targeting was run only in Goiânia. The São Paulo runs do not record each family's weighting area, so the neighbourhood results leave São Paulo out. The excess rent burden uses the minimum wage of 2010, while the housing deficit uses the minimum wage of each year.

PolicySpace3 runs on any of the 185 Brazilian urban concentration areas with one set of parameters and data from the same public sources. To run in another country it needs that country's census by small area, a register of firms by sector, a national input--output table, municipal accounts and public finances, construction costs and rental yields. Four rules of the model are specific to Brazil: the employer's share of the commuting fare (\textit{vale-transporte}), the directed credit of FGTS and SBPE, the federal transfer to municipalities (FPM), and the contracts and eligibility of MCMV Faixa~1. Each has its own inputs in the Supplementary Information, so a modeller can replace each with the corresponding rule of another country or leave it out.

\section{Conclusion}\label{sec:conclusion}
Every metropolitan area ends five years of a higher MCMV budget with more dwellings and more families, and keeps them after 2030. New households, most of them small, occupy most of the extra dwellings, so the price of the dwellings outside the programme falls slightly, rents do not move and the share of families in excess rent burden does not fall. More of the poorest families come to own their dwelling. Most of each real of extra money leaves the metropolitan area as purchases from the rest of Brazil, profits paid to owners outside it and taxes to other levels of government.

PolicySpace3 follows one budget through the dwellings, families, firms, bank and municipal governments of a metropolitan economy, with its inputs drawn from public data and each rule open to replacement. A modeller can use it to compare housing budgets, allocation rules and queues by their effects on families, places and jobs in any of the 185 Brazilian urban concentration areas.

\section*{Model Documentation}
The code of PolicySpace3, written in Python 3.12 under the MIT licence, is available on GitHub as release v3.0.5, \url{https://github.com/bafurtado/ps3/tree/v3.0.5}. The release contains the model, its input data, the scripts that run the scenarios reported here and the scripts that produce the figures and tables.

\bibliographystyle{jasss}
\bibliography{references}

@article{alves_furtado2022,
   title = {{PolicySpace2}: Modeling Markets and Endogenous Public Policies},
   author = {Alves Furtado, Bernardo},
   journal = {Journal of Artificial Societies and Social Simulation},
   ISSN = {1460-7425},
   volume = {25},
   number = {1},
   pages = {8},
   year = {2022},
   URL = {http://jasss.soc.surrey.ac.uk/25/1/8.html},
   DOI = {10.18564/jasss.4742},
}

@Article{rochalima2026,
journal={Energy Policy},
author={Rocha Lima, Gustavo L. and Furtado, Bernardo A. and Lopes, Olandia F.},
title={Innovation or contraction? Unpacking the effects of carbon taxes and subsidies on emissions in {Brazil}},
year={2026},
volume={211},
pages={115095},
doi={10.1016/j.enpol.2026.115095},
url={https://ideas.repec.org/a/eee/enepol/v211y2026ics0301421526000297.html},
}

@article{windrum2007,
   title = {Empirical Validation of Agent-Based Models: Alternatives and Prospects},
   author = {Windrum, Paul and Fagiolo, Giorgio and Moneta, Alessio},
   journal = {Journal of Artificial Societies and Social Simulation},
   ISSN = {1460-7425},
   volume = {10},
   number = {2},
   pages = {8},
   year = {2007},
   URL = {https://www.jasss.org/10/2/8.html},
}

@incollection{Fagiolo2019,
author="Fagiolo, Giorgio
and Guerini, Mattia
and Lamperti, Francesco
and Moneta, Alessio
and Roventini, Andrea",
editor="Beisbart, Claus
and Saam, Nicole J.",
title="Validation of Agent-Based Models in Economics and Finance",
booktitle="Computer Simulation Validation: Fundamental Concepts, Methodological Frameworks, and Philosophical Perspectives",
year="2019",
publisher="Springer International Publishing",
address="Cham",
pages="763--787",
isbn="978-3-319-70766-2",
doi="10.1007/978-3-319-70766-2_31",
url="https://doi.org/10.1007/978-3-319-70766-2_31"
}

@book{ibge_matriz_2018,
  address   = {Rio de Janeiro},
  title     = {Matriz de {Insumo}-{Produto} 2015},
  volume    = {62},
  publisher = {IBGE},
  author    = {{IBGE}},
  year      = {2018},
  note      = {Accessed 18 November 2026},
  howpublished = {\url{https://ftp.ibge.gov.br/Contas_Nacionais/Matriz_de_Insumo_Produto/}},
}

@book{godley_lavoie2007,
  author    = {Godley, Wynne and Lavoie, Marc},
  title     = {Monetary Economics: An Integrated Approach to Credit, Money, Income, Production and Wealth},
  publisher = {Palgrave Macmillan},
  address   = {Basingstoke},
  year      = {2007},
  doi       = {10.1057/9780230626546}
}

@article{grimm_odd_2020,
	title = {The {ODD} protocol for describing agent-based and other simulation models: {A} second update to improve clarity, replication, and structural realism},
	volume = {23},
	number = {2},
	journal = {Journal of Artificial Societies and Social Simulation},
	author = {Grimm, Volker and Railsback, Steven F. and Vincenot, Christian E. and Berger, Uta and Gallagher, Cara and DeAngelis, Donald L. and Edmonds, Bruce and Ge, Jiaqi and Giske, Jarl and Groeneveld, J{\"u}rgen and Johnston, Alice S. A. and Milles, Alexander and Nabe-Nielsen, Jacob and Polhill, J. Gareth and Radchuk, Viktoriia and Rohw{\"a}der, Marie-Sophie and Stillman, Richard A. and Thiele, Jan C. and Ayll{\'o}n, Daniel},
	pages = {7},
	doi = {10.18564/jasss.4259},
	year = {2020},
}

@book{ibge_arranjos_2016,
	title = {Arranjos populacionais e concentra{\c{c}}{\~o}es urbanas do {Brasil}},
	edition = {2},
	author = {{IBGE}},
	publisher = {IBGE},
	address = {Rio de Janeiro},
	year = {2016},
}

@book{furtado_ps2_book_2022,
	title = {{PolicySpace2}: modelando mercado imobili{\'a}rio e pol{\'i}ticas p{\'u}blicas},
	author = {Furtado, Bernardo Alves},
	publisher = {Ipea},
	address = {Rio de Janeiro},
	year = {2022},
}

@article{nadalin_2018,
	title = {Concentra{\c{c}}{\~a}o intraurbana de popula{\c{c}}{\~a}o e empregos: os centros antigos das cidades brasileiras perderam primazia?},
	author = {Nadalin, Vanessa Gapriotti and Furtado, Bernardo Alves and Rabetti, Matheus},
	journal = {Revista Brasileira de Estudos de Popula{\c{c}}{\~a}o},
	volume = {35},
	number = {3},
	pages = {1--24},
	year = {2018},
	doi = {10.20947/S0102-3098a0043},
}

@incollection{dawid_agent-based_2018,
	title = {Agent-based macroeconomics},
	author = {Dawid, Herbert and Delli Gatti, Domenico},
	booktitle = {Handbook of Computational Economics},
	volume = {4},
	editor = {Hommes, Cars and LeBaron, Blake},
	publisher = {Elsevier},
	address = {Amsterdam},
	pages = {63--156},
	year = {2018},
}

@article{rosen_smith_1983,
	title = {The price-adjustment process for rental housing and the natural vacancy rate},
	author = {Rosen, Kenneth T. and Smith, Lawrence B.},
	journal = {American Economic Review},
	volume = {73},
	number = {4},
	pages = {779--786},
	year = {1983},
}

@article{haddad_matriz_2025,
	title = {Matriz interestadual de insumo-produto para o {Brasil}, 2019},
	author = {Haddad, Eduardo Amaral and Ara{\'u}jo, In{\'a}cio Fernandes de and Rocha, Ademir and Vale, Vinicius de Almeida},
	journal = {Revista Brasileira de Estudos Regionais e Urbanos},
	volume = {19},
	number = {4},
	pages = {607--638},
	year = {2025},
	doi = {10.54766/rberu.v19i4.1225},
}

@incollection{borsos2026,
  author    = {Borsos, Andr{\'a}s and Carro, Adrian and Glielmo, Aldo and Hinterschweiger, Marc and Kaszowska-Mojsa, Jagoda and Uluc, Arzu},
  title     = {Agent-Based Modeling at Central Banks},
  booktitle = {The Economy as an Evolving Complex System {IV}},
  editor    = {del Rio-Chanona, R. Maria and Pangallo, Marco and Bednar, Jenna and Beinhocker, Eric D. and Kaszowska-Mojsa, Jagoda and Lafond, Fran{\c{c}}ois and Mealy, Penny and Pichler, Anton and Farmer, J. Doyne},
  publisher = {SFI Press},
  address   = {Santa Fe},
  pages     = {598--644},
  year      = {2026},
}

@article{mero2023,
  author  = {M{\'e}r{\H{o}}, Bence and Borsos, Andr{\'a}s and Hossz{\'u}, Zsuzsanna and Ol{\'a}h, Zsolt and V{\'a}g{\'o}, Nikolett},
  title   = {A high-resolution, data-driven agent-based model of the housing market},
  journal = {Journal of Economic Dynamics and Control},
  volume  = {155},
  pages   = {104738},
  year    = {2023},
  doi     = {10.1016/j.jedc.2023.104738},
}

@article{bardoscia2025,
  author  = {Bardoscia, Marco and Carro, Adrian and Hinterschweiger, Marc and Napoletano, Mauro and Popoyan, Lilit and Roventini, Andrea and Uluc, Arzu},
  title   = {The impact of prudential regulation on the {UK} housing market and economy: Insights from an agent-based model},
  journal = {Journal of Economic Behavior and Organization},
  volume  = {229},
  pages   = {106839},
  year    = {2025},
  doi     = {10.1016/j.jebo.2024.106839},
}

@article{poledna2023,
  author  = {Poledna, Sebastian and Miess, Michael Gregor and Hommes, Cars and Rabitsch, Katrin},
  title   = {Economic forecasting with an agent-based model},
  journal = {European Economic Review},
  volume  = {151},
  pages   = {104306},
  year    = {2023},
  doi     = {10.1016/j.euroecorev.2022.104306},
}

@article{evans2021,
  author  = {Evans, Benjamin Patrick and Glavatskiy, Kirill and Harr{\'e}, Michael S. and Prokopenko, Mikhail},
  title   = {The impact of social influence in {Australian} real estate: market forecasting with a spatial agent-based model},
  journal = {Journal of Economic Interaction and Coordination},
  volume  = {18},
  number  = {1},
  pages   = {5--57},
  year    = {2023},
  doi     = {10.1007/s11403-021-00324-7},
}

@article{ge_furtado2023,
  author  = {Ge, Jiaqi and Alves Furtado, Bernardo},
  title   = {Modelling urban transition with coupled housing and labour markets},
  journal = {Environment and Planning B: Urban Analytics and City Science},
  volume  = {51},
  number  = {3},
  pages   = {590--609},
  year    = {2024},
  doi     = {10.1177/23998083231186623},
}

@article{campos_guilhoto2017,
  author  = {Campos, Rodger Barros Antunes and Guilhoto, Joaquim J. M.},
  title   = {The socioeconomic impact of low-income housing programs: An interregional input-output model for the state of {Sao Paulo} and the rest of {Brazil}},
  journal = {Habitat International},
  volume  = {65},
  pages   = {59--69},
  year    = {2017},
  doi     = {10.1016/j.habitatint.2017.04.001},
}

@phdthesis{hiromoto2018,
  author = {Hiromoto, Martha Hanae},
  title  = {An{\'a}lise de tr{\^e}s dimens{\~o}es do {Programa Minha Casa Minha Vida}: expans{\~a}o urbana, infraestrutura de saneamento e emprego},
  school = {Escola de Administra{\c{c}}{\~a}o de Empresas de S{\~a}o Paulo, Funda{\c{c}}{\~a}o Getulio Vargas},
  address = {S{\~a}o Paulo},
  year   = {2018},
}

@mastersthesis{bicego2021,
  author = {Bicego, Samuel Pedro},
  title  = {O impacto do {Programa Minha Casa Minha Vida} sobre os pre{\c{c}}os dos empreendimentos imobili{\'a}rios},
  school = {Faculdade de Economia, Administra{\c{c}}{\~a}o e Contabilidade, Universidade de S{\~a}o Paulo},
  address = {S{\~a}o Paulo},
  type   = {Monografia},
  year   = {2021},
}

@techreport{cmap2020,
  author      = {{CMAP}},
  title       = {Relat{\'o}rio de Avalia{\c{c}}{\~a}o: {Programa Minha Casa, Minha Vida}},
  institution = {Conselho de Monitoramento e Avalia{\c{c}}{\~a}o de Pol{\'i}ticas P{\'u}blicas, Minist{\'e}rio da Economia},
  address     = {Bras{\'i}lia},
  year        = {2020},
}

@techreport{osu2022,
  author      = {{Minist{\'e}rio da Economia}},
  title       = {{Or{\c{c}}amento de Subs{\'i}dios da Uni{\~a}o}, 6{\textordfeminine} edi{\c{c}}{\~a}o: Relat{\'o}rio de Subs{\'i}dios Tribut{\'a}rios, Financeiros e Credit{\'i}cios do Per{\'i}odo de 2003 a 2021},
  institution = {Secretaria Especial do Tesouro e Or{\c{c}}amento, Minist{\'e}rio da Economia},
  address     = {Bras{\'i}lia},
  year        = {2022},
}

@techreport{osu2023,
  author      = {{Minist{\'e}rio do Planejamento e Or{\c{c}}amento}},
  title       = {{Or{\c{c}}amento de Subs{\'i}dios da Uni{\~a}o}, 7{\textordfeminine} edi{\c{c}}{\~a}o: Relat{\'o}rio de Subs{\'i}dios Tribut{\'a}rios, Financeiros e Credit{\'i}cios do Per{\'i}odo de 2003 a 2022},
  institution = {Secretaria de Monitoramento e Avalia{\c{c}}{\~a}o de Pol{\'i}ticas P{\'u}blicas e Assuntos Econ{\^o}micos, Minist{\'e}rio do Planejamento e Or{\c{c}}amento},
  address     = {Bras{\'i}lia},
  year        = {2023},
}

@techreport{osu2025,
  author      = {{Minist{\'e}rio do Planejamento e Or{\c{c}}amento}},
  title       = {{Or{\c{c}}amento de Subs{\'i}dios da Uni{\~a}o} 2024, 9{\textordfeminine} edi{\c{c}}{\~a}o},
  institution = {Secretaria de Monitoramento e Avalia{\c{c}}{\~a}o de Pol{\'i}ticas P{\'u}blicas e Assuntos Econ{\^o}micos, Minist{\'e}rio do Planejamento e Or{\c{c}}amento},
  address     = {Bras{\'i}lia},
  year        = {2025},
}

@article{andrianakis2015,
  author  = {Andrianakis, Ioannis and Vernon, Ian R. and McCreesh, Nicky and McKinley, Trevelyan J. and Oakley, Jeremy E. and Nsubuga, Rebecca N. and Goldstein, Michael and White, Richard G.},
  title   = {Bayesian History Matching of Complex Infectious Disease Models Using Emulation: A Tutorial and a Case Study on {HIV} in {Uganda}},
  journal = {PLoS Computational Biology},
  year    = {2015},
  volume  = {11},
  number  = {1},
  pages   = {e1003968},
  doi     = {10.1371/journal.pcbi.1003968}
}

@incollection{geanakoplos2026,
  author    = {Geanakoplos, John},
  title     = {Complexity Economics and General Equilibrium},
  booktitle = {The Economy as an Evolving Complex System {IV}},
  editor    = {del Rio-Chanona, R. Maria and Pangallo, Marco and Bednar, Jenna and Beinhocker, Eric D. and Kaszowska-Mojsa, Jagoda and Lafond, Fran{\c{c}}ois and Mealy, Penny and Pichler, Anton and Farmer, J. Doyne},
  publisher = {SFI Press},
  address   = {Santa Fe},
  pages     = {79--137},
  year      = {2026},
}

@incollection{pangallo_delriochanona2026,
  author    = {Pangallo, Marco and del Rio-Chanona, R. Maria},
  title     = {Data-Driven Economic Agent-Based Models},
  booktitle = {The Economy as an Evolving Complex System {IV}},
  editor    = {del Rio-Chanona, R. Maria and Pangallo, Marco and Bednar, Jenna and Beinhocker, Eric D. and Kaszowska-Mojsa, Jagoda and Lafond, Fran{\c{c}}ois and Mealy, Penny and Pichler, Anton and Farmer, J. Doyne},
  publisher = {SFI Press},
  address   = {Santa Fe},
  pages     = {308--341},
  year      = {2026},
}

@techreport{baptista2016,
  author      = {Baptista, Rafa and Farmer, J. Doyne and Hinterschweiger, Marc and Low, Katie and Tang, Daniel and Uluc, Arzu},
  title       = {Macroprudential Policy in an Agent-Based Model of the {UK} Housing Market},
  institution = {Bank of England},
  type        = {Staff Working Paper},
  number      = {619},
  year        = {2016},
}

@article{lengnick2013,
  author  = {Lengnick, Matthias},
  title   = {Agent-based macroeconomics: A baseline model},
  journal = {Journal of Economic Behavior \& Organization},
  volume  = {86},
  pages   = {102--120},
  year    = {2013},
  doi     = {10.1016/j.jebo.2012.12.021},
}

@article{wolf2013,
  author  = {Wolf, Sarah and F{\"u}rst, Steffen and Mandel, Antoine and Lass, Wiebke and Lincke, Daniel and Pablo-Mart{\'i}, Federico and Jaeger, Carlo},
  title   = {A multi-agent model of several economic regions},
  journal = {Environmental Modelling \& Software},
  volume  = {44},
  pages   = {25--43},
  year    = {2013},
  doi     = {10.1016/j.envsoft.2012.12.012},
}

@incollection{cardoso_aragao2013,
  author    = {Cardoso, Adauto L{\'u}cio and Arag{\~a}o, Th{\^e}mis Amorim},
  title     = {Do fim do {BNH} ao {Programa Minha Casa Minha Vida}: 25 anos da pol{\'i}tica habitacional no {Brasil}},
  booktitle = {O {Programa Minha Casa Minha Vida} e seus efeitos territoriais},
  editor    = {Cardoso, Adauto L{\'u}cio},
  publisher = {Letra Capital},
  address   = {Rio de Janeiro},
  pages     = {17--66},
  year      = {2013},
}

@misc{rais2010,
  author    = {{Ministério do Trabalho e Emprego}},
  title     = {{Relação Anual de Informações Sociais ({RAIS}) 2010}},
  year      = {2010},
  note      = {Accessed 18 November 2026},
  howpublished = {\url{ftp://ftp.mtps.gov.br/pdet/microdados/RAIS/2010/}},
}

@misc{ibge_censo_2010,
  author    = {{IBGE}},
  title     = {{Censo Demográfico 2010}},
  year      = {2010},
  publisher = {Instituto Brasileiro de Geografia e Estatística},
  note      = {Accessed 18 November 2026},
  howpublished = {\url{https://ftp.ibge.gov.br/Censos/Censo_Demografico_2010/}},
}

@misc{ibge_censo_2022,
  author    = {{IBGE}},
  title     = {{Censo Demográfico 2022}},
  year      = {2023},
  publisher = {Instituto Brasileiro de Geografia e Estatística},
  address   = {Rio de Janeiro},
  note      = {Sidra table 4709. Accessed 18 November 2026},
  howpublished = {\url{https://sidra.ibge.gov.br/tabela/4709}},
}

@misc{ibge_tru2015,
  author    = {{IBGE}},
  title     = {{Sistema de Contas Nacionais: Tabelas de Recursos e Usos 2015, nível 12}},
  year      = {2015},
  publisher = {Instituto Brasileiro de Geografia e Estatística},
  note      = {Accessed 18 November 2026},
  howpublished = {\url{https://ftp.ibge.gov.br/Contas_Nacionais/Sistema_de_Contas_Nacionais/}},
}

@misc{ibge_pib_municipios2010,
  author    = {{IBGE}},
  title     = {{Produto Interno Bruto dos Municípios 2010}},
  year      = {2010},
  publisher = {Instituto Brasileiro de Geografia e Estatística},
  address   = {Rio de Janeiro},
  note      = {Sidra table 5938. Accessed 18 November 2026},
  howpublished = {\url{https://sidra.ibge.gov.br/tabela/5938}},
}

@misc{ibge_projecao2018,
  author    = {{IBGE}},
  title     = {{Projeção da População do Brasil e das Unidades da Federação}},
  year      = {2018},
  publisher = {Instituto Brasileiro de Geografia e Estatística},
  note      = {Accessed 18 November 2026},
  howpublished = {\url{https://ftp.ibge.gov.br/Projecao_da_Populacao/Projecao_da_Populacao_2018/}},
}

@misc{ibge_registro_civil2010,
  author    = {{IBGE}},
  title     = {{Estatísticas do Registro Civil 2010}},
  year      = {2010},
  publisher = {Instituto Brasileiro de Geografia e Estatística},
  address   = {Rio de Janeiro},
  note      = {Sidra tables 2759 (marriages) and 1695 (divorces). Accessed 18 November 2026},
  howpublished = {\url{https://sidra.ibge.gov.br/tabela/2759}},
}

@misc{fipezap2010,
  author    = {{FIPE}},
  title     = {Índice {FipeZAP}: séries históricas, rentabilidade do aluguel residencial},
  year      = {2010},
  note      = {Accessed 18 November 2026},
  howpublished = {\url{https://downloads.fipe.org.br/indices/fipezap/fipezap-serieshistoricas.xlsx}},
}

@misc{stn_finbra2010,
  author    = {{Secretaria do Tesouro Nacional}},
  title     = {{Finanças do Brasil ({Finbra}), dados contábeis dos municípios 2010}},
  year      = {2010},
  note      = {Accessed 18 November 2026},
  howpublished = {\url{https://siconfi.tesouro.gov.br}},
}

@misc{stn_fpm,
  author    = {{Secretaria do Tesouro Nacional}},
  title     = {{Tesouro Transparente: Transferências obrigatórias da União por município, {FPM} por município}},
  year      = {2025},
  note      = {Accessed 18 November 2026},
  howpublished = {\url{https://www.tesourotransparente.gov.br/temas/estados-e-municipios/transferencias-a-estados-e-municipios}},
}

@misc{ipea_atlas_estado,
  author    = {{Ipea}},
  title     = {{Atlas do Estado Brasileiro}},
  year      = {2021},
  publisher = {Instituto de Pesquisa Econômica Aplicada},
  note      = {Accessed 18 November 2026},
  howpublished = {\url{https://www.ipea.gov.br/atlasestado/}},
}

@misc{mcid_mcmv2026,
  author    = {{Ministério das Cidades}},
  title     = {{Programa Minha Casa, Minha Vida, {MCMV} Subsidiado: dados abertos}},
  year      = {2026},
  note      = {Extracted on 30 June 2026},
}

@misc{bcb_sgs,
  author    = {{Banco Central do Brasil}},
  title     = {{Sistema Gerenciador de Séries Temporais ({SGS})}},
  year      = {2025},
  note      = {Accessed 18 November 2026},
  howpublished = {\url{https://www3.bcb.gov.br/sgspub/}},
}

@misc{ibge_cei,
  author    = {{IBGE}},
  title     = {{Sistema de Contas Nacionais: Contas Econ{\^o}micas Integradas 2010 e 2015}},
  year      = {2015},
  publisher = {Instituto Brasileiro de Geografia e Estatística},
  note      = {Accessed 18 November 2026},
  howpublished = {\url{https://ftp.ibge.gov.br/Contas_Nacionais/Sistema_de_Contas_Nacionais/}},
}

@misc{ibge_cempre2010,
  author    = {{IBGE}},
  title     = {{Cadastro Central de Empresas ({Cempre}) 2010}},
  year      = {2010},
  publisher = {Instituto Brasileiro de Geografia e Estatística},
  address   = {Rio de Janeiro},
  note      = {Sidra table 6450. Accessed 18 November 2026},
  howpublished = {\url{https://sidra.ibge.gov.br/tabela/6450}},
}

@misc{ibge_pme2010,
  author    = {{IBGE}},
  title     = {{Pesquisa Mensal de Emprego ({PME}), microdados 2010}},
  year      = {2010},
  publisher = {Instituto Brasileiro de Geografia e Estatística},
  note      = {Accessed 18 November 2026},
  howpublished = {\url{https://ftp.ibge.gov.br/Trabalho_e_Rendimento/Pesquisa_Mensal_de_Emprego/Microdados/}},
}

@misc{ibge_pnadc,
  author    = {{IBGE}},
  title     = {{Pesquisa Nacional por Amostra de Domic{\'i}lios Cont{\'i}nua ({PNAD} Cont{\'i}nua)}},
  year      = {2021},
  publisher = {Instituto Brasileiro de Geografia e Estatística},
  note      = {Accessed 18 November 2026},
  howpublished = {\url{https://ftp.ibge.gov.br/Trabalho_e_Rendimento/Pesquisa_Nacional_por_Amostra_de_Domicilios_continua/}},
}

@misc{ibge_ipca,
  author    = {{IBGE}},
  title     = {{\'I}ndice Nacional de Pre{\c{c}}os ao Consumidor Amplo ({IPCA})},
  year      = {2025},
  publisher = {Instituto Brasileiro de Geografia e Estatística},
  address   = {Rio de Janeiro},
  note      = {Sidra table 1737. Accessed 18 November 2026},
  howpublished = {\url{https://sidra.ibge.gov.br/tabela/1737}},
}

@misc{sinapi,
  author    = {{IBGE and Caixa Econ{\^o}mica Federal}},
  title     = {{Sistema Nacional de Pesquisa de Custos e {\'I}ndices da Constru{\c{c}}{\~a}o Civil ({Sinapi})}},
  year      = {2010},
  note      = {Sidra table 2296. Accessed 18 November 2026},
  howpublished = {\url{https://sidra.ibge.gov.br/tabela/2296}},
}

@misc{cbic_cub2010,
  author    = {{CBIC}},
  title     = {{Custo Unit{\'a}rio B{\'a}sico ({CUB/m$^2$}) estadual, {NBR} 12.721:2006, julho de 2010}},
  year      = {2010},
  publisher = {C{\^a}mara Brasileira da Ind{\'u}stria da Constru{\c{c}}{\~a}o},
  howpublished = {\url{http://memoria.cub.org.br}},
}

@misc{atlas_dh2013,
  author    = {{PNUD, Ipea and FJP}},
  title     = {{Atlas do Desenvolvimento Humano no {Brasil}}},
  year      = {2013},
  howpublished = {\url{http://atlasbrasil.org.br/2013}},
}

@misc{abecip,
  author    = {{Abecip}},
  title     = {Dados hist{\'o}ricos do cr{\'e}dito imobili{\'a}rio},
  year      = {2025},
  publisher = {Associa{\c{c}}{\~a}o Brasileira das Entidades de Cr{\'e}dito Imobili{\'a}rio e Poupan{\c{c}}a},
}

@misc{mds_misocial2010,
  author    = {{MDS}},
  title     = {{MI Social}: Bolsa Fam{\'i}lia e Benef{\'i}cio de Presta{\c{c}}{\~a}o Continuada por munic{\'i}pio, 2010},
  year      = {2010},
  publisher = {Minist{\'e}rio do Desenvolvimento Social},
}

@misc{inss2019,
  author    = {{INSS}},
  title     = {Benef{\'i}cios emitidos por munic{\'i}pio, 2019},
  year      = {2019},
  publisher = {Instituto Nacional do Seguro Social},
  note      = {Accessed 18 November 2026},
  howpublished = {\url{https://www.gov.br/inss/pt-br/acesso-a-informacao/dados-abertos}},
}

@misc{lei7418,
  author    = {{Brasil}},
  title     = {Lei n{\textordmasculine} 7.418, de 16 de dezembro de 1985: institui o {Vale-Transporte}},
  year      = {1985},
}

@article{rosen1974,
  author    = {Rosen, Sherwin},
  title     = {Hedonic Prices and Implicit Markets: Product Differentiation in Pure Competition},
  journal   = {Journal of Political Economy},
  volume    = {82},
  number    = {1},
  pages     = {34--55},
  year      = {1974},
  doi       = {10.1086/260169},
}

@incollection{malpezzi2002,
  author    = {Malpezzi, Stephen},
  title     = {Hedonic Pricing Models: A Selective and Applied Review},
  booktitle = {Housing Economics and Public Policy},
  editor    = {O'Sullivan, Tony and Gibb, Kenneth},
  publisher = {Blackwell Science},
  address   = {Oxford},
  pages     = {67--89},
  year      = {2002},
  doi       = {10.1002/9780470690680.ch5},
}

@incollection{rosenthal_ross2015,
  author    = {Rosenthal, Stuart S. and Ross, Stephen L.},
  title     = {Change and Persistence in the Economic Status of Neighborhoods and Cities},
  booktitle = {Handbook of Regional and Urban Economics},
  volume    = {5},
  editor    = {Duranton, Gilles and Henderson, J. Vernon and Strange, William C.},
  publisher = {Elsevier},
  address   = {Amsterdam},
  pages     = {1047--1120},
  year      = {2015},
  doi       = {10.1016/B978-0-444-59531-7.00016-8},
}

@article{ge2017,
  author    = {Ge, Jiaqi},
  title     = {Endogenous Rise and Collapse of Housing Price: An Agent-Based Model of the Housing Market},
  journal   = {Computers, Environment and Urban Systems},
  volume    = {62},
  pages     = {182--198},
  year      = {2017},
  doi       = {10.1016/j.compenvurbsys.2016.11.005},
}

@misc{denadai_lepri2018,
  author    = {De Nadai, Marco and Lepri, Bruno},
  title     = {The Economic Value of Neighborhoods: Predicting Real Estate Prices from the Urban Environment},
  howpublished = {arXiv:1808.02547. Published in 2018 IEEE 5th International Conference on Data Science and Advanced Analytics (DSAA), pp.~323--330},
  year      = {2018},
}

@article{gaffeo2008,
  author    = {Gaffeo, Edoardo and Delli Gatti, Domenico and Desiderio, Saul and Gallegati, Mauro},
  title     = {Adaptive Microfoundations for Emergent Macroeconomics},
  journal   = {Eastern Economic Journal},
  volume    = {34},
  number    = {4},
  pages     = {441--463},
  year      = {2008},
  doi       = {10.1057/eej.2008.27},
}

@article{caiani2016,
  author    = {Caiani, Alessandro and Godin, Antoine and Caverzasi, Eugenio and Gallegati, Mauro and Kinsella, Stephen and Stiglitz, Joseph E.},
  title     = {Agent Based-Stock Flow Consistent Macroeconomics: Towards a Benchmark Model},
  journal   = {Journal of Economic Dynamics and Control},
  volume    = {69},
  pages     = {375--408},
  year      = {2016},
  doi       = {10.1016/j.jedc.2016.06.001},
}

@article{geanakoplos2012,
  author    = {Geanakoplos, John and Axtell, Robert and Farmer, J. Doyne and Howitt, Peter and Conlee, Benjamin and Goldstein, Jonathan and Hendrey, Matthew and Palmer, Nathan M. and Yang, Chun-Yi},
  title     = {Getting at Systemic Risk via an Agent-Based Model of the Housing Market},
  journal   = {American Economic Review},
  volume    = {102},
  number    = {3},
  pages     = {53--58},
  year      = {2012},
  doi       = {10.1257/aer.102.3.53},
}

@unpublished{axtell2014,
  author    = {Axtell, Robert and Farmer, J. Doyne and Geanakoplos, John and Howitt, Peter and Carrella, Ernesto and Conlee, Ben and Goldstein, Jon and Hendrey, Matthew and Kalikman, Philip and Masad, David and Palmer, Nathan and Yang, Chun-Yi},
  title     = {An Agent-Based Model of the Housing Market Bubble in Metropolitan {Washington, D.C.}},
  note      = {Working paper, 25 May 2014},
  year      = {2014},
}

@phdthesis{goldstein2017,
  author    = {Goldstein, Jonathan},
  title     = {Rethinking Housing with Agent-Based Models: Models of the Housing Bubble and Crash in the {Washington DC} Area 1997--2009},
  school    = {George Mason University},
  year      = {2017},
}

@incollection{blinder1994,
  author    = {Blinder, Alan S.},
  title     = {On Sticky Prices: Academic Theories Meet the Real World},
  booktitle = {Monetary Policy},
  editor    = {Mankiw, N. Gregory},
  publisher = {University of Chicago Press},
  address   = {Chicago},
  pages     = {117--154},
  year      = {1994},
}

@book{miller2022input,
  author    = {Miller, Ronald E. and Blair, Peter D.},
  title     = {Input--Output Analysis: Foundations and Extensions},
  edition   = {Third},
  publisher = {Cambridge University Press},
  address   = {Cambridge},
  year      = {2022},
  isbn      = {9781108676212},
}

@incollection{neugart_agent-based_2018,
  author    = {Neugart, Michael and Richiardi, Matteo},
  title     = {Agent-Based Models of the Labor Market},
  booktitle = {The {Oxford} Handbook of Computational Economics and Finance},
  editor    = {Chen, Shu-Heng and Kaboudan, Mak and Du, Ye-Rong},
  publisher = {Oxford University Press},
  address   = {Oxford},
  pages     = {667--687},
  year      = {2018},
  doi       = {10.1093/oxfordhb/9780199844371.013.24},
}

@article{borschsupan1986,
  author    = {B{\"o}rsch-Supan, Axel},
  title     = {Household Formation, Housing Prices, and Public Policy Impacts},
  journal   = {Journal of Public Economics},
  volume    = {30},
  number    = {2},
  pages     = {145--164},
  year      = {1986},
  doi       = {10.1016/0047-2727(86)90042-3},
}

@article{asquith2023,
  author    = {Asquith, Brian J. and Mast, Evan and Reed, Davin},
  title     = {Local Effects of Large New Apartment Buildings in Low-Income Areas},
  journal   = {Review of Economics and Statistics},
  volume    = {105},
  number    = {2},
  pages     = {359--375},
  year      = {2023},
  doi       = {10.1162/rest_a_01055},
}

@article{mast2023,
  author    = {Mast, Evan},
  title     = {{JUE} Insight: The Effect of New Market-Rate Housing Construction on the Low-Income Housing Market},
  journal   = {Journal of Urban Economics},
  volume    = {133},
  pages     = {103383},
  year      = {2023},
  doi       = {10.1016/j.jue.2021.103383},
}

@article{furtado2011,
  author  = {Furtado, Bernardo Alves},
  title   = {Neighbourhoods in Urban Economics: Incorporating Cognitively Perceived Urban Space in Economic Models},
  journal = {Urban Studies},
  volume  = {48},
  number  = {13},
  pages   = {2827--2847},
  year    = {2011},
  doi     = {10.1177/0042098010391288},
}

@article{edmonds_different_2019,
  author  = {Edmonds, Bruce and Le Page, Christophe and Bithell, Mike and Chattoe-Brown, Edmund and Grimm, Volker and Meyer, Ruth and Monta{\~n}ola-Sales, Cristina and Ormerod, Paul and Root, Hilton and Squazzoni, Flaminio},
  title   = {Different Modelling Purposes},
  journal = {Journal of Artificial Societies and Social Simulation},
  volume  = {22},
  number  = {3},
  pages   = {6},
  year    = {2019},
  doi     = {10.18564/jasss.3993},
}

@article{morris1991,
  author  = {Morris, Max D.},
  title   = {Factorial sampling plans for preliminary computational experiments},
  journal = {Technometrics},
  volume  = {33},
  number  = {2},
  pages   = {161--174},
  year    = {1991},
  doi     = {10.1080/00401706.1991.10484804},
}

@incollection{moretti2011,
  author    = {Moretti, Enrico},
  title     = {Local Labor Markets},
  booktitle = {Handbook of Labor Economics},
  volume    = {4},
  pages     = {1237--1313},
  publisher = {Elsevier},
  year      = {2011},
  doi       = {10.1016/S0169-7218(11)02412-9},
}

@article{gilbert2018,
  author  = {Gilbert, Nigel and Ahrweiler, Petra and Barbrook-Johnson, Pete and Narasimhan, Kavin Preethi and Wilkinson, Helen},
  title   = {Computational Modelling of Public Policy: Reflections on Practice},
  journal = {Journal of Artificial Societies and Social Simulation},
  volume  = {21},
  number  = {1},
  pages   = {14},
  year    = {2018},
  doi     = {10.18564/jasss.3669},
}

@incollection{furtado2022simulation,
  author    = {Furtado, Bernardo Alves},
  title     = {Simulation Modeling as a Policy Tool},
  booktitle = {The Routledge Handbook of Policy Tools},
  editor    = {Howlett, Michael},
  pages     = {271--281},
  publisher = {Routledge},
  year      = {2022},
  doi       = {10.4324/9781003163954-27},
}

\end{document}


\maketitle
\tableofcontents

\section{Model description (ODD protocol)}\label{sec:odd}

This appendix describes PolicySpace3 following the ODD protocol \citep{grimm_odd_2020}. It describes release v3.0.5 of the code on GitHub, with the settings of the runs in the main text.

\subsection{Purpose and patterns}\label{sec:odd-purpose}

PolicySpace3 represents a Brazilian metropolitan economy in which a housing programme, the regional economy and the population respond to one another. Its purpose is to compare federal housing investments by their effects on dwellings, households, prices and jobs, in each metropolitan area, its municipalities, its neighbourhoods and its income groups. Minha Casa Minha Vida (MCMV, `My House, My Life') is Brazil's largest housing programme. Launched in 2009, it contracted more than six million dwellings by 2020 \citep{cmap2020}. Its first income band, Faixa 1, gives new dwellings to the families with the lowest incomes and is paid from the federal budget \citep{cmap2020}. The main text uses the model to ask how a metropolitan area changes when the federal government invests more in MCMV for five years and then returns the programme to its earlier budget.

We calibrate four parameters in four capitals against the 2017--2019 levels of the vacancy rate, housing production per thousand residents, house prices over household income and over wages, the housing stock over permanent income, household consumption over GDP, inflation of non-tradable products, unemployment and household income per resident, each against an observed band. With one set of parameters, we then validate the model against the first eight of these levels in the urban concentration areas of Brazil's 27 capitals, the 26 state capitals and Brasília. Two further patterns took no part in calibration and serve only for validation: GDP per resident against IBGE in 2010 and 2017--2019, and real GDP growth in 2012--2019. The section on calibration and validation of the main text reports both sets.

\subsection{Entities, state variables and scales}\label{sec:odd-entities}

PolicySpace3 represents the economy of a single Brazilian urban concentration area, our translation of IBGE's \emph{concentração urbana}. IBGE groups two or more municipalities into a population arrangement where commuting to work or study, or contiguous urban areas, integrate them \citep{ibge_arranjos_2016}. An urban concentration is a population arrangement or a single municipality of more than 100,000 inhabitants, and IBGE identifies 26 large and 159 medium ones \citep{ibge_arranjos_2016}. The model runs any of these 185, among them those of the 26 state capitals and Brasília. Inside each municipality, the spatial unit is the weighting area (\emph{área de ponderação}) of the 2010 Census. A weighting area is a group of census tracts for which IBGE weights the answers to the Census sample questionnaire \citep{furtado_ps2_book_2022}, and the model's census inputs are tabulated at this level.

Persons, households, firms and a bank are the agents. Firms are of three kinds. Ordinary firms produce in one of the twelve sectors of the input--output table, construction firms also build dwellings, and government firms spend public budgets. Dwellings and loans are objects that agents and markets change. Areas are the spatial units. Three collectives group other entities. A municipality is the set of weighting areas that share its IBGE code, and the fiscal module holds its public accounts. A sector's own-account pool is the set of its own-account workers, who share the sector's own-account part of every purchase from it. The MCMV programme holds one programme account for the whole urban concentration area and a register of the households it can serve. The rest of Brazil is the environment. It sells any quantity of any product at the national price and buys the metropolitan area's exports. Table~\ref{tab:odd-entities} lists the state each entity carries.

{\small
\begin{longtable}{p{2.3cm}p{5.0cm}p{6.2cm}}
\caption{Entities and their state variables. Money is in model units (see Scales).}\label{tab:odd-entities}\\
\toprule
\textbf{Entity} & \textbf{State variable} & \textbf{Domain} \\
\midrule
\endfirsthead
\toprule
\textbf{Entity} & \textbf{State variable} & \textbf{Domain} \\
\midrule
\endhead
\multicolumn{3}{l}{\emph{Agents}} \\
\midrule
Person
 & \texttt{gender} & Female or male \\
 & \texttt{age}, \texttt{month} & Years, and the month of birth (1 to 12), which serves as the reference for ageing \\
 & \texttt{qualification} & Years of study held, 1 to 15 \\
 & \texttt{target} & Years of study the person will hold on finishing school \\
 & \texttt{earnings} & Multiplier on the person's wage for the earnings that education and age do not explain, such as individual ability. Lognormal with the residual dispersion of log labour income in the 2010 Census, drawn once \\
 & \texttt{participation_draw} & Uniform on $[0,1]$ and drawn once. A person aged 17 to 69 is in the labour force while the draw lies below the 2010 Census participation rate of its sex, age group and municipality \\
 & \texttt{firm\_id} & employer: a firm, the own-account pool of a sector, or none \\
 & \texttt{last\_wage} & Last monthly wage \\
 & \texttt{wage\_paid}, \texttt{last\_transfer} & Wage and federal benefits received this month \\
 & \texttt{money} & Cash held this month \\
 & \texttt{has\_car} & Car ownership, drawn at hiring from the car ownership of the person's wage decile \\
 & \texttt{distance} & Distance from home to employer, in degrees \\
 & \texttt{family}, \texttt{partner} & References \\
\midrule
Household
 & \texttt{members} & One or more persons \\
 & \texttt{house} & The dwelling it occupies, owned or rented \\
 & \texttt{owned\_houses} & The dwellings it owns \\
 & \texttt{savings} & Cash held outside the bank \\
 & \texttt{permanent\_income} & Mean over the last 24 months of wages, benefits and the return on wealth \\
 & \texttt{average\_utility} & Last month's consumption spending \\
 & \texttt{rent\_default} & 1 if last month's rent went unpaid \\
 & \texttt{rent\_voucher} & Months of rent a housing programme still pays, 0 to 24 \\
 & \texttt{loan\_rate} & Credit line of its mortgage: market, SBPE (\emph{Sistema Brasileiro de Poupança e Empréstimo}, housing credit from savings deposits) or FGTS (\emph{Fundo de Garantia do Tempo de Serviço}, housing credit from the workers' severance fund) \\
 & \texttt{relatives} & The households where its adult members came from, which inherit at death \\
 & \texttt{probability\_employed} & Share of members aged 17 to 69 in employment \\
\midrule
Firm
 & \texttt{sector} & One of the twelve productive sectors \\
 & \texttt{address}, \texttt{region\_id} & A point and the weighting area holding it \\
 & \texttt{employees} & The persons it employs \\
 & \texttt{inventory} & Stock of its single product, as a quantity and a price \\
 & \texttt{input\_inventory} & Stocks of intermediate inputs, by supplying sector \\
 & \texttt{total\_balance} & Cash \\
 & \texttt{revenue}, \texttt{input\_cost}, \texttt{wages\_paid}, \texttt{taxes\_paid} & This month's flows \\
 & \texttt{profit} & This month's revenue less wages, input cost and taxes \\
 & \texttt{amount\_sold}, \texttt{unmet\_quantity} & Quantity sold this month, and quantity refused for lack of stock \\
 & \texttt{last\_demand} & Last month's quantity sold plus quantity refused \\
 & \texttt{workers\_needed}, \texttt{pending\_replacements} & Vacancies to meet demand, and separations since the last labour adjustment \\
 & \texttt{sector\_productivity} & Output per worker relative to the sector's national mean \\
 & \texttt{months\_unpaid}, \texttt{months\_insolvent}, \texttt{months\_idle} & Consecutive months without paying wages, with no cash, and with neither workers nor sales \\
\midrule
Construction firm (adds)
 & \texttt{building} & Dwellings under construction: weighting area, size, quality and cost in construction output \\
 & \texttt{houses\_for\_sale}, \texttt{houses\_built} & Completed dwellings it owns, and all it has built \\
 & \texttt{cash\_flow} & Sale revenue, spread over the months in which it is paid \\
 & \texttt{land\_schedule} & Cost of land still to be recovered, by month \\
 & \texttt{house\_sales} & Money from dwelling sales and upgrades this month \\
 & \texttt{last\_plan\_found\_demand} & True if last month's plan found a profitable weighting area \\
 & \texttt{commissioned} & Completed dwellings built under an MCMV contract, with their contract price, held until the programme hands them over \\
\midrule
Government firm (adds)
 & \texttt{budget\_proportion} & Its share of the municipality's public budget \\
 & \texttt{public\_wage} & Wage paid per public worker this month \\
 & \texttt{input\_fund}, \texttt{purchase\_fund}, \texttt{investment\_fund} & This month's budget for inputs, final purchases and investment \\
\midrule
Bank
 & \texttt{balance} & cash \\
 & \texttt{interest}, \texttt{mortgage\_rate}, \texttt{i\_sbpe}, \texttt{i\_fgts} & This month's real rates on deposits, market mortgages, SBPE and FGTS loans \\
 & \texttt{wallet} & each household's deposits \\
 & \texttt{loans} & each household's loans \\
 & \texttt{equity\_target} & Equity at the start of the run \\
 & \texttt{monthly\_funding\_available}, \texttt{monthly\_funding\_used} & FGTS and SBPE money by municipality and month \\
\midrule
\multicolumn{3}{l}{\emph{Objects}} \\
\midrule
Dwelling
 & \texttt{address}, \texttt{region\_id} & A point and the weighting area holding it \\
 & \texttt{size} & Floor area, m$^2$ \\
 & \texttt{quality} & 0.5 or 1 to 5 for the initial stock, 1 to 4 for new dwellings \\
 & \texttt{price} & Price in model money \\
 & \texttt{rural} & True if placed outside the municipality's urban footprint \\
 & \texttt{family\_id} & The occupying household, or none \\
 & \texttt{owner\_id}, \texttt{owner\_type} & The owner, a household or a firm \\
 & \texttt{rent\_data} & Monthly rent and signing date, while rented \\
 & \texttt{on\_market} & Months listed for sale \\
\midrule
Loan
 & \texttt{principal}, \texttt{my\_mortgage\_rate}, \texttt{months} & Amount, monthly rate and term \\
 & \texttt{table\_type} & SAC (constant amortisation) or Price (constant instalment) \\
 & \texttt{payment} & Instalments still due, by month \\
 & \texttt{age} & Months since signing \\
 & \texttt{collateral} & The financed dwelling \\
 & \texttt{loan\_type} & Market, SBPE or FGTS \\
 & \texttt{delinquent}, \texttt{paid\_off} & True if an instalment is more than six months overdue, and true once the balance is zero \\
\midrule
\multicolumn{3}{l}{\emph{Spatial units}} \\
\midrule
Area
 & \texttt{addresses} & A polygon from the 2010 Census weighting areas \\
 & \texttt{index} & Quality-of-life index, starting at the municipality's 2010 IDHM (\emph{Índice de Desenvolvimento Humano Municipal}, the municipal human development index) \\
 & \texttt{pop} & Residents \\
 & \texttt{gdp} & Value added this month by the firms located in it \\
 & \texttt{licenses} & Building plots available \\
 & \texttt{treasure} & Taxes collected this month, by tax \\
 & \texttt{applied\_flow} & Public money spent in it this month \\
\midrule
\multicolumn{3}{l}{\emph{Collectives}} \\
\midrule
Municipality
 & \texttt{government_firms} & References \\
 & \texttt{FPM} & federal transfer per resident (\emph{Fundo de Participação dos Municípios}), by year \\
 & local product-tax share & Share of the taxes on products it keeps \\
 & federal and state pay & Public pay as a multiple of private pay \\
 & melhorias account & Programme money not yet spent \\
\midrule
MCMV
 & programme account & programme money of the urban concentration area not yet spent \\
 & committed money & contract prices of the dwellings signed and not yet handed over \\
 & register & the households below the income limit in each of the last twelve months, by weighting area \\
\midrule
Own-account pool
 & \texttt{sector} & one pool per sector \\
 & \texttt{employees} & its members \\
 & \texttt{output} & the members' output this month \\
 & \texttt{room} & revenue still unsold this month \\
\midrule
\multicolumn{3}{l}{\emph{Environment}} \\
\midrule
Rest of Brazil
 & \texttt{trade\_exports} & export quantity per sector at the start \\
 & \texttt{net\_position} & Cumulative exports minus imports \\
\bottomrule
\end{longtable}}

Four markets hold state between steps. The housing market holds the dwellings listed for sale. The rental market holds the vacant dwellings offered for rent. The labour market holds the month's vacancies and job seekers. The market for goods and services holds the regionalised input--output coefficients, split into local and imported parts, and the shares of household, government and investment demand that go to each sector.

\paragraph{Scales.} The timescale of the model is one month per step. A run starts in January 2010. The runs of the main text end in December 2034, after 300 steps. The clock counts days, and every rule runs on the first day of a month.

The run covers the municipalities of one urban concentration area with available weighting areas (\textit{área de ponderação}, AP) in the 2010 Census. Dwellings and firms are allocated to geographic coordinates (SIRGAS 2000) inside their APs, and distances are straight lines between points in degrees.

The run simulates 1\% of the 2010 Census population of each weighting area, by sex and single year of age, and 1\% of the weighting area's formal establishments in the 2010 RAIS (\emph{Relação Anual de Informações Sociais}), the annual register of formal employers and employees of the Ministry of Labour. Dwellings outnumber households by 10\% at the start, so around 9\% of dwellings are vacant. In the central areas of twelve Brazilian capitals, vacant dwellings were 8\% to 24\% of the stock in 2000 and 2010, more than in their municipalities and metropolitan areas except in Goiânia \citep{nadalin_2018}.

One unit of model money is R\$1,000 of 2010, and interest rates are real. Prices are measured against the national price level, which is 1 in every month. As usual in input--output tables \citep{ibge_matriz_2018}, a unit of a product is the quantity that costs one unit of model money at that level.

\subsection{Process overview and scheduling}\label{sec:odd-schedule}

Each month the model runs the fifteen stages below in fixed order. Within a stage, agents act one after another, and each sees the stocks, prices and vacancies left by those before it. Firms and households act in the order they were created, buyers enter the housing market in order of their score, and job seekers are shuffled before matching. Firms produce before households buy, and they pay wages after selling, so a household spends the previous month's wages. Section~\ref{sec:odd-submodels} sets out the rules of each stage.

\begin{enumerate}
\item \textbf{Interest rates.} The bank sets this month's real rates on deposits, market mortgages, SBPE loans and FGTS loans from the observed series of each rate.

\item \textbf{Building plots.} Each weighting area receives a Poisson-distributed number of new building plots.

\item \textbf{Firm exit and entry.} A firm leaves after six months in a row without cash, or with neither workers nor sales. Government firms and own-account pools never leave, and a construction firm leaves only when it has no dwelling for sale or under construction. New firms enter each municipality at its mean monthly change in the number of RAIS establishments between 2010 and 2021, scaled to the run's 1\%. A municipality whose number of establishments fell over the period receives no new firms.

\item \textbf{Production.} Each firm produces with its workers and with intermediate inputs in the proportions of the regionalised input--output table, bought locally or from the rest of Brazil. Private firms other than builders produce up to last month's demand plus a stock target of 20\%, capped by their labour capacity. Builders and government firms produce at capacity. Each own-account pool sets its members' output.

\item \textbf{Demography.} In their month of birth, persons age by one year. Persons die at the mortality rate of their state, sex, age and year, and women aged 15 to 49 give birth at the fertility rate of their state, age and year. Immigration and emigration then move each municipality's population towards its 2010 population grown at its 2010--2022 Census rate. Each month a municipality below that path receives immigrant families for one twelfth of the gap, and they stay only if they rent a vacant dwelling in the municipality. A municipality above the path loses residents drawn at random. Couples separate and unions form at the 2010 Census rates. A new household forms only if it buys or rents a dwelling. Otherwise its members stay in the households they live in.

\item \textbf{Consumption.} Each household updates its permanent income \citep{dawid_agent-based_2018} and spends it on goods and services in the household shares of the input--output table. It buys the imported part from the rest of Brazil, the own-account part from the sector's pool, and the rest from local firms with stock. Government firms then make public purchases, the investment fund buys capital goods, and the rest of Brazil buys the metropolitan area's exports.

\item \textbf{Rent and instalments.} Tenants pay rent to their landlords, and borrowers pay their instalments. Market instalments go to the bank, and SBPE and FGTS instalments leave the metropolitan area.

\item \textbf{Wages, taxes and prices.} Each firm pays wages out of the month's revenue, pays the firm tax and revises its price for the next month. Each private firm keeps a buffer of three months of its costs, and a builder of twelve months and at least one median project. It pays out the cash above the buffer. A share of the payout, the firms' investment rate in the national accounts, goes to the metropolitan area's investment fund, and the rest goes to owners outside the metropolitan area. The metropolitan area's firms spend the fund in the next month on capital goods in the composition of national investment, bought from local firms and from the rest of Brazil. The capital goods add to demand and not to any firm's capacity. Residents receive federal benefits paid from outside the metropolitan area.

\item \textbf{Construction.} Each builder decides whether to plan this month, with a probability that falls as vacancy rises. If it plans, it buys a plot and starts a dwelling in a weighting area where the expected price of the dwelling exceeds the cost of works and land. It then completes the oldest dwelling whose cost its stock of output covers. A completed dwelling joins the stock as a dwelling for sale. A dwelling built under an MCMV contract waits for the programme.

\item \textbf{Labour market.} Workers who leave the labour force quit their jobs. Persons in the labour force without a job seek one, and each meets the month's vacancies at the observed job-finding rate. The own-account pools take or release members to hold the 2010 Census share of own-account work in each education level. Government firms hire or fire to reach the public headcount, and private firms post vacancies or fire. Vacancies and seekers are then matched. Last, employees leave their jobs at the observed separation rate and seek work from the next month.

\item \textbf{Housing market.} The households with the highest positive scores enter the market, at most 0.5\% of all households a month. Every dwelling's price is updated, and vacant dwellings are listed. Some 40\% of the entering households rent, as do those who cannot afford the cheapest dwelling of their quality. The others negotiate a purchase, with a mortgage if they need one. Every dwelling then pays its property tax, from its occupant, or from its owner when it is vacant.

\item \textbf{Savings and the bank.} Households deposit their savings above a liquid buffer, and deposits earn the month's rate. The bank's equity above its target leaves the metropolitan area, and a shortfall is covered from outside.

\item \textbf{Public finance.} Each municipality keeps its share of the taxes on products and its property and transaction taxes, and it receives its FPM per resident from outside the metropolitan area. Labour, firm and bank taxes and the state's share of the taxes on products leave the metropolitan area. Each weighting area updates its quality-of-life index. Each municipality then spends its budget on its public payroll, on purchases and inputs, and on public investment.

\item \textbf{Housing programme.} MCMV adds the month's allocation of every municipality to the programme account of the urban concentration area. It hands each dwelling completed under contract to the next household in its queue, a household that owns no dwelling and whose permanent income fell below the programme's limit in the last twelve months. It then offers builders contracts for new dwellings at the year's observed price per dwelling, while its uncommitted money covers one.

\item \textbf{Output.} The model records the month's statistics.
\end{enumerate}

\subsection{Design concepts}\label{sec:odd-design}

\paragraph{Basic principles.} Each urban concentration area is a small open economy. The rest of Brazil sets the price level, buys exports, sells imports and pays federal benefits, FPM transfers and programme money into the metropolitan area. Every payment moves money from one account to another, and money enters or leaves the metropolitan area only through the recorded flows with the rest of Brazil. Each month the run checks that the metropolitan area's money stock equals its initial stock plus these flows. The money accounts are thus stock-flow consistent in the sense of \citet{dawid_agent-based_2018}. Firms produce with labour and with intermediate inputs in the fixed proportions of the regionalised input--output table. They revise prices from their stock against demand, and they hire and fire to close the gap between their capacity and their sales plan. Households spend their permanent income, the mean of their last 24 months of wages, benefits and return on wealth, which is the life-cycle and permanent-income benchmark of agent-based macroeconomics \citep{dawid_agent-based_2018}. After the first 24 months, spending also moves towards a liquid wealth of 4.5 months of permanent income, closing one twelfth of the gap each month. A dwelling's price is its size times its quality times its weighting area's quality-of-life index. Time on the market lowers it, the income of the neighbourhood raises it, and the vacancy rate of the whole metropolitan area moves it up or down around a reference rate of 8\%. The vacancy term follows the price adjustment of \citet{rosen_smith_1983}, in which rents rise when vacancy is below its normal level and fall when it is above. The model applies it to the level of the price. Couples form a new household only when they find a dwelling to buy or rent. Each municipality spends its revenue in the month it arrives. Money from outside pays what its revenue cannot of its public payroll, the purchases that go with it and a public investment proportional to the payroll.

\paragraph{Emergence.} Prices of products, house prices, rents, vacancy, employment, wages, the number of firms, the value added of each weighting area, its quality-of-life index, the number of households and their tenure, and the stock of mortgages all result from the agents' decisions. Data set the mortality, fertility, union and separation rates, each municipality's population target, interest rates, the export base, federal benefits, FPM, public headcount, the rate of firm entry, and the money of the housing programme and its price per dwelling.

\paragraph{Adaptation.} Households decide how much to consume and from which firm to buy, whether to enter the housing market, whether to rent or buy, which dwelling to buy and at what price, and how much to deposit. Firms decide their output, price, vacancies and dismissals. Builders decide whether and where to start a dwelling. The bank decides each loan's size. Government firms spend the municipal budget in a fixed order of priority.

\paragraph{Objectives.} A builder starts a dwelling only in weighting areas where its expected price exceeds the cost of works and land, and it picks one such weighting area at random. A buyer takes the most expensive dwelling it can afford among those it sees. Price is highly correlated with quality, so the most expensive dwelling is taken as the best \citetext{\citealp{goldstein2017}; \citealp{furtado_ps2_book_2022}}. Households enter the housing market in order of a score that adds the need of renters and crowded households and subtracts the return the bank pays over the rental yield and the liquidity a purchase would use. In the labour market, offers are ranked by a score that combines the candidate's commuting cost and the wage the firm pays.

\paragraph{Learning.} Decision rules stay the same throughout a run.

\paragraph{Prediction.} Agents form their expectations from the past. Permanent income averages the last 24 months. Firms plan output on last month's demand. Builders value a future dwelling at the price today's rule gives it, adjusted for today's vacancy.

\paragraph{Sensing.} Agents know their own state. A household sees the prices and distances of a sample of five firms per sector, the bank's rate, the rental yield and the price quantiles that divide all dwellings into four submarkets. A buyer sees the prices of a sample of 15 dwellings of its quality. A firm sees its sales, the quantity it refused for lack of stock, its stock and the national price. A builder sees each weighting area's plots, quality-of-life index and price level, and the vacancy rate of the whole metropolitan area. An employer sees a sample of 20 job seekers and their commuting cost.

\paragraph{Interaction.} Agents meet directly in five markets. Households and government firms buy from firms, and firms buy inputs from one another. Firms also buy capital goods from one another with the share of their payouts pooled in the metropolitan area's investment fund. Employers hire persons. Landlords rent to tenants. A buyer and a seller agree on the mean of the buyer's means and the asking price, at most 15\% above the ask. The bank lends to buyers, and the housing programme buys from builders. Agents also interact through prices, vacancy and the quality-of-life index, which each agent's actions change for all the others. Households and firms weigh the distance from home to firm, a household when it buys and a firm when it hires.

\paragraph{Stochasticity.} At initialisation the model draws each person's education and partner from the 2010 Census distributions of its weighting area (Section~\ref{sec:odd-init}), its earnings factor and cash from lognormal distributions and its participation draw from a uniform one. It draws each dwelling's size from a lognormal distribution and its quality from the weighting area's Census distribution, and it places each dwelling and firm at a uniformly random point of its weighting area. During a run, random draws decide deaths, births, unions and separations, immigrants, whether a household buys by price or by distance, the samples of firms, dwellings and job seekers each agent sees, which households rent, car ownership, job finding and job separation, price revisions and their size, the building plots, the quality and size of a planned dwelling, whether a builder plans in a month, and the location and sector of new firms. One seed fixes every draw of a run. \textbf{Runs that differ only by a policy share the seed, so their difference is the policy's effect in that run.} The application in the main text runs ten seeds for each urban concentration area and scenario.

\paragraph{Collectives.} Four collectives hold resources. A household's members share their money equally. A municipality pools its taxes and transfers into one budget. A sector's own-account pool shares the sector's own-account revenue among its members by a weight that rises with their qualification. MCMV pools the programme money of every municipality of the urban concentration area into one programme account.

\paragraph{Observation.} Each month the model writes aggregate statistics for the urban concentration area and statistics for each weighting area and municipality. The main text defines the measures used in the analysis.

\subsection{Initialisation}\label{sec:odd-init}

A run builds its state for January 2010 from data, in the order below. Every draw comes from the run's seed, and the runs reported in the main text draw a new initial population for each seed. Section~\ref{sec:odd-input} lists the sources.

\begin{enumerate}
\item \textbf{Areas.} The model reads the polygons of the 2010 Census weighting areas of the urban concentration area's municipalities. Each weighting area's quality-of-life index starts at its municipality's 2010 IDHM.

\item \textbf{Persons.} Each weighting area receives 1\% of its 2010 Census population, by sex and single year of age. The total is rounded once for the weighting area, and the cells are filled by largest remainder. Each person draws a month of birth and the years of study it will finish with, from the 2010 Census education of its weighting area and age group. A person still at school holds the highest level it can have completed at its age. Fundamental school (\emph{ensino fundamental}) ends at 15, secondary school (\emph{ensino médio}) at 18 and higher education at 22.

\item \textbf{Households.} A weighting area's number of households is its persons over its 2010 Census mean household size. Persons aged 22 or over are dealt to the households in turn, so that each household has one, its head. A head takes a partner with a probability proportional to the 2010 Census share in a union of its sex and age, scaled so that the share of couple households equals the Census share in the urban concentration area. The partner is of the other sex, of the education level 2010 Census couples pair with the head's, and the nearest in age. A head without a partner receives another adult of either sex. The other persons are dealt among the households.

\item \textbf{Dwellings.} Each weighting area has 1.1 dwellings per household. A dwelling's floor area is drawn from a lognormal distribution around the weighting area's mean floor area, with a minimum of 10\,m$^2$. Its quality is drawn from the weighting area's 2010 Census distribution of dwellings over six classes, scored 0.5 and 1 to 5, so dwellings of different quality stand side by side in each weighting area. In a municipality with a single weighting area, the municipality's urban share of population sets the share of dwellings placed inside its urban footprint, and the rest lie anywhere in the weighting area. In other municipalities a dwelling lies anywhere in its weighting area.

\item \textbf{Tenure.} In each weighting area, 60\% of the dwellings go to as many households, which own and occupy them. Every other dwelling is owned by a household of the weighting area drawn at random. The households still without a dwelling rent a vacant one in a first rental market. At this step a household's income is its weighting area's 2010 Census income per person aged 10 or over, times its members of that age.

\item \textbf{Firms.} Each weighting area receives 1\% of its 2010 RAIS establishments. Their sectors are dealt from the urban concentration area's 2010 shares of formal employment by sector, with at least one firm in every sector present there. A firm is a random point in its weighting area, and its productivity is its sector's output per worker relative to the national mean.

\item \textbf{Prices and rents.} A dwelling's price is its size times its quality times its weighting area's quality-of-life index times a scale. Through the index, the perceived quality of the city and its neighbourhoods enters the price of a dwelling \citep{furtado2011}. The scale makes a month's rent equal to the price times one twelfth of the 6.6\% gross rental yield of 2010. A second factor, one per urban concentration area, sets the mean rent of the rented dwellings equal to the 2010 Census mean rent of renting households.

\item \textbf{Income and cash.} A weighting area's income is its 2010 Census income per person aged 10 or over, the age from which the Census reports income, times its persons of that age. The model shares this income among the weighting area's households in proportion to the wage weights of their members aged 10 or over. These are the weights by which firms divide their wage bill (Equation~\ref{eq:wage-weight}), so a member's weight rises with its years of study, follows the Census age profile of labour income and scales with its earnings factor. Each member aged 10 or over then receives cash equal to 4.5 months of the household's income per member of that age, times its own lognormal draw of mean one. The household's permanent income starts at its initial income in all 24 months.

\item \textbf{Employment.} Each person keeps a participation draw for the run. The own-account pools take the 2010 Census own-account share of the employed, by education level, from the persons in the labour force. Rounds of hiring then follow. In each round government firms post vacancies up to the public headcount, private firms post one vacancy each, and vacancies and seekers are matched. The rounds stop when the share of the labour force without a job falls to the 2010 Census share in the metropolitan area's municipalities, or when a round posts fewer than two vacancies and the number of job seekers does not change.

\item \textbf{Productivity and capital.} After hiring, one productivity scale is set for the run. It makes the value added of private firms at full use of their staff equal the 2010 market value added per resident of the municipalities times the run's residents, less the own-account part. Each private firm then holds the cash of three months of its costs, and a builder the cash of twelve months and at least one median project. Government firms hold none and spend their budgets.

\item \textbf{Bank.} The bank's equity target is its equity at the start.
\end{enumerate}

\subsection{Input data}\label{sec:odd-input}

Table~\ref{tab:odd-input} lists the data a run reads at the default settings. The first block sets the initial state described in Section~\ref{sec:odd-init}. The second block drives the run month by month. Money in the data is converted at R\$1,000 of 2010 per unit of model money.

{\small
\begin{longtable}{p{5.2cm}p{3.6cm}p{5.0cm}}
\caption{Input data at the default settings.}\label{tab:odd-input}\\
\toprule
\textbf{Input} & \textbf{Sets} & \textbf{Source} \\
\midrule
\endfirsthead
\toprule
\textbf{Input} & \textbf{Sets} & \textbf{Source} \\
\midrule
\endhead
\multicolumn{3}{l}{\emph{Initial state}} \\
\midrule
Urban concentration areas and their municipalities & the run's territory & \citet{ibge_arranjos_2016} \\
Weighting-area polygons, urban footprints & weighting areas, positions & \citet{ibge_censo_2010}, digital maps \\
Mean floor area by weighting area & dwelling size & attribute of the weighting-area map \\
Population by sex and single year of age, by weighting area & persons & \citet{ibge_censo_2010} \\
Mean household size, by weighting area & households & \citet{ibge_censo_2010} \\
Education by age group and municipality, and of persons aged 10 or over by weighting area & years of study & \citet{ibge_censo_2010}, sample (Sidra 3572, 1554) \\
Share of couple households, spouse education, share in a union by sex and age & partners & \citet{ibge_censo_2010}, sample microdata \\
Income per person aged 10 or over, by weighting area & household income & \citet{ibge_censo_2010}, universe, variable V009 \\
Age profile and residual dispersion of labour income & wage weights & \citet{ibge_censo_2010}, sample microdata \\
Dwellings by quality class, by weighting area & dwelling quality & \citet{ibge_censo_2010} \\
Urban share of population, by municipality & dwelling positions & \citet{ibge_censo_2010}, Sidra 202 \\
Mean rent of renting households, by weighting area & rent level & \citet{ibge_censo_2010}, sample microdata \\
Gross rental yield, 6.6\% a year & price level & \citet{fipezap2010} \\
Building cost per m$^2$ by state, and the ratios of low and high standards & building cost & \citet{sinapi}, 2010, and \citet{cbic_cub2010} \\
IDHM, by municipality & quality-of-life index & \citet{atlas_dh2013}, 2010 \\
Establishments, by weighting area, 2010 and 2021 & firms, firm entry & \citet{rais2010} \\
Formal employment by sector & firm sectors & \citet{rais2010} and \citet{ibge_cempre2010} \\
Output per worker by sector, relative to the national mean & firm productivity & \citet{ibge_tru2015} \\
Market value added per resident, by municipality & productivity scale & \citet{ibge_pib_municipios2010} \\
Labour share of value added, firms' investment rate & wages, investment fund & \citet{ibge_tru2015} \\
Input--output coefficients, regionalised, and final demand shares & production, demand & \citet{ibge_matriz_2018}, regionalised by urban concentration area \\
Transport margins by product & import price ceiling & \citet{ibge_tru2015} \\
Taxes on products, effective rates on labour, firms and rent & taxes & \citet{ibge_matriz_2018} and \citet{ibge_cei}, 2010 \\
Municipal share of product taxes, property tax rate & local taxes & \citet{stn_finbra2010} \\
Participation and employment by sex, age group and municipality & labour force, start-up hiring & \citet{ibge_censo_2010}, sample (Sidra 3573) \\
Own-account workers, their income and relative productivity, by education and sector & own-account pools & \citet{ibge_censo_2010}, sample microdata, and national accounts 2010 \\
Public employment by level of government, and federal and state pay relative to private pay & public payroll & \citet{ipea_atlas_estado} and \citet{ibge_cempre2010} \\
Public investment per unit of public payroll & public investment & \citet{ibge_cei}, 2010 \\
Federal benefits by municipality (RGPS, BPC and Bolsa Família) and pensions & benefits & \citet{mds_misocial2010}, \citet{inss2019} and \citet{ibge_censo_2010} \\
\midrule
\multicolumn{3}{l}{\emph{Drivers of the run}} \\
\midrule
Mortality by state, sex, age and year, and fertility by state, age and year & deaths, births & \citet{ibge_projecao2018}, 2000--2070 \\
Population of each municipality in 2010 and 2022 & population target & \citet{ibge_censo_2010} and \citet{ibge_censo_2022} \\
Union formation and separation rates by sex and age & unions, separations & \citet{ibge_censo_2010} and \citet{ibge_registro_civil2010} \\
Monthly job-finding and separation rates & labour flows & \citet{ibge_pme2010} \\
Real deposit and mortgage rates, monthly & interest rates & \citet{bcb_sgs}, deflated by the IPCA \citep{ibge_ipca} \\
Real SBPE and FGTS loan rates, monthly & housing credit rates & \citet{bcb_sgs} \\
FGTS and SBPE funds as shares of municipal GDP, by year & credit available & \citet{abecip} and scenarios of the PlanHab team \\
FPM per resident by municipality and year, in R\$ of 2010 & municipal revenue & \citet{stn_fpm}, deflated by the IPCA \citep{ibge_ipca} \\
Public headcount by municipality and year & public employment & \citet{ibge_censo_2010}, \citet{ibge_pnadc} and \citet{rais2010} \\
National real GDP index & exports, programme funds & IBGE, via \citet{bcb_sgs}, series 7326 \\
OGU share of municipal GDP by period & MCMV money & \citet{cmap2020}, \citet{osu2022}, \citet{osu2023} and \citet{osu2025} \\
MCMV price per dwelling, FAR contracts, by urban concentration area and year & contract price & \citet{mcid_mcmv2026}, deflated by the IPCA \citep{ibge_ipca} \\
State construction cost over consumer prices, by year & works cost of contracted dwellings & \citet{sinapi} and the IPCA \citep{ibge_ipca} \\
\bottomrule
\end{longtable}}

The MCMV money of a month is the period's share of GDP in the federal budget (Orçamento Geral da União, OGU) times the municipality's GDP of the month (Section~\ref{sec:odd-mcmv}). The shares are 0.25\% in 2010--2016, 0.04\% in 2017--2022 and 0.09\% in 2023--2025. They are MCMV's federal subsidies as a share of GDP, the mean over 2011--2016 \citep{cmap2020}, the mean over 2017--2022 (\citealp{cmap2020}, \citealp{osu2022}, \citealp{osu2023}) and the value of 2023 \citep{osu2025}. In 2026--2030 the share is that of the scenario, 0.09\% or 0.25\%, and from 2031 it is 0.09\%.

\subsection{Submodels}\label{sec:odd-submodels}

\subsubsection{Household consumption and saving}\label{sec:odd-consumption}

A household spends on goods and services out of its permanent income, after its rent and its mortgage instalment. Its income in month $t$ adds the wages and federal benefits its members received in the previous month and a return on its wealth at the bank's deposit rate $r_t$. Its permanent income $Y_t$ is the mean of that income over the last 24 months \citep{dawid_agent-based_2018}:
\begin{equation}
y_t = \sum_{i} \left( w_{i,t-1} + b_{i,t-1} \right) + \max(r_t, \underline{r})\, A_t, \qquad
A_t = S_t + D_t + \sum_{h} p_{h,t} - B_t, \qquad
Y_t = \frac{1}{24} \sum_{k=0}^{23} y_{t-k},
\end{equation}
where $w_i$ and $b_i$ are member $i$'s wage and benefits, $S_t$ the savings the household keeps at home, $D_t$ its bank deposits, $p_h$ the price of each dwelling it owns and $B_t$ the balance of its loan.

The household plans to spend its permanent income less its rent $R_t$ and its instalment $L_t$. The rent is zero while a housing programme pays it. The instalment is the one due this month, or the smallest of the loan once its term has passed. From month $T_0$ on, the plan also closes a share $\lambda$ of the gap between the household's liquid wealth $M_t$, its cash, savings and deposits, and $\kappa$ months of its permanent income:
\begin{equation}
C^{*}_t =
\begin{cases}
\max\left(0,\ Y_t - R_t - L_t\right) & t < T_0, \\[2pt]
\max\left(0,\ \max(0,\ Y_t - R_t - L_t) + \lambda \left[ M_t - \kappa \max(0, Y_t) \right] \right) & t \geq T_0.
\end{cases}
\end{equation}

The household then pools its members' cash and the savings it keeps at home. Each employed member first pays the fare of the commute, its distance to the employer times $c_{\text{car}}$ if the member owns a car and $c_{\text{pub}}$ otherwise. The fares are spent as household purchases from transport firms. The employer of a member who commutes by public transport pays the part of the fare above $v$ of the gross wage, with the wage. If the pooled cash $X_t$ falls short of $C^{*}_t + R_t + L_t$, the household withdraws all its deposits. The household spends
\begin{equation}
C_t = \min\left( C^{*}_t,\ \max(0,\ X_t - R_t - L_t) \right),
\end{equation}
and keeps the rest at home, where the landlord and the lender collect the rent and the instalment in stage~7.

Spending is divided among the sectors in the household shares $\theta_j$ of final demand in the input--output table. The real-estate share, which holds actual and imputed rent, is set to zero and the other shares are rescaled to sum to one, since households pay rent only in the rental market. The money $\theta_j C_t$ for sector $j$ goes in four steps.
\begin{enumerate}
\item The share $1 - s_j$ is bought from the rest of Brazil at price 1, where $s_j$ is the local share of product $j$ set with firm production below.
\item The sector's own-account pool receives the share $\pi_j$ of the rest, up to the revenue it can still take this month. $\pi_j$ is the sector's own-account income over its work income, times its labour share of value added, in the municipalities of the run.
\item The rest goes to one firm. The household draws a sample of $n$ firms of the sector among those with stock, or takes them all if there are fewer. With probability one half it buys from the cheapest, otherwise from the nearest to its dwelling \citep{alves_furtado2022}. The firm sells the quantity the money buys at its price, up to its stock, and records the quantity it refused. It keeps the sale less the tax on products of its sector, and the tax goes to the firm's weighting area.
\item The money the firm could not serve buys from the rest of Brazil at price 1 in agriculture, mining and manufacturing. In the other sectors it returns to the household's savings. So does the whole of the money of a non-tradable sector in which no firm has stock.
\end{enumerate}

In stage~12 a household with wage income keeps $m$ months of its members' wages at home and deposits the rest of its savings at the bank. A household without wages deposits nothing. Section~\ref{sec:odd-init} sets the initial cash and the initial window of permanent income.

{\small
\begin{longtable}{p{1.6cm}p{7.8cm}p{1.6cm}p{3.0cm}}
\caption{Parameters of household consumption and saving.}\label{tab:odd-consumption}\\
\toprule
\textbf{Symbol} & \textbf{Meaning} & \textbf{Value} & \textbf{Source} \\
\midrule
\endfirsthead
\toprule
\textbf{Symbol} & \textbf{Meaning} & \textbf{Value} & \textbf{Source} \\
\midrule
\endhead
& months in the permanent-income window & 24 & set in the code \\
$\underline{r}$ & floor on the monthly rate of return on wealth & $10^{-4}$ & set in the code \\
$T_0$ & month from which the wealth norm applies & 24 & set in the code \\
$\kappa$ & target liquid wealth, months of permanent income & 4.5 & set in the code \\
$\lambda$ & share of the wealth gap closed each month & 1/12 & set in the code \\
$c_{\text{car}}$, $c_{\text{pub}}$ & monthly commuting cost per degree of distance, by car and by public transport & 0.25, 0.05 & set in the code \\
$v$ & share of the gross wage a public transport commuter pays towards the fare & 0.06 & \citet{lei7418} \\
$\theta_j$ & household shares of final demand & by sector & \citet{ibge_matriz_2018} \\
$\pi_j$ & own-account part of a purchase & by sector & \citet{ibge_censo_2010}, sample microdata, and national accounts 2010 \\
$n$ & firms in a household's sample & 5 & set in the code \\
$m$ & savings kept at home, months of wages & 2 & set in the code \\
\bottomrule
\end{longtable}}

\subsubsection{Firm production, trade and prices}\label{sec:odd-production}

A firm makes the single product of its sector with its workers and with intermediate inputs in fixed proportions \citetext{\citealp{gaffeo2008}; \citealp{miller2022input}}. Its capacity is the output its staff can make in a month \citep{gaffeo2008}:
\begin{equation}
K = \frac{\phi_j}{\Delta} \sum_{i} q_i^{\alpha},
\end{equation}
where $q_i$ is employee $i$'s years of study, $\alpha$ the productivity exponent, $\phi_j$ the output per worker of sector $j$ relative to the national mean, 1 in construction, whose dwellings cost the Sinapi works cost (Section~\ref{sec:odd-construction}), and $\Delta$ the productivity scale set at initialisation (Section~\ref{sec:odd-init}).

A private firm other than a builder plans to top its stock $I$ up to last month's demand $d$ times $1 + \rho$, and to at least $\rho$ times its capacity \citep{lengnick2013}:
\begin{equation}
Q^{*} = \min\left( K,\ \max\left[0,\ \max\left( (1+\rho)\, d,\ \rho K \right) - I \right] \right),
\end{equation}
where $d$ is the quantity it sold plus the quantity it refused for lack of stock. Builders, government firms and firms that have not yet produced plan $Q^{*} = K$.

The plan needs $a_{kj} Q^{*}$ of each input $k$, where $a_{kj}$ is the national input coefficient. The firm buys the need net of its input stock. It buys the share $s_k$ locally and the rest from the rest of Brazil. For the local part it samples $n_I$ firms of the input's sector among those with stock and budgets at the price of the cheapest. The sector's own-account pool takes its part of the purchase first, as in household consumption. The rest is divided equally among the sampled firms, each selling at its own price up to its stock. What the local sellers refuse is bought from the rest of Brazil. An imported input costs the price of the cheapest local seller, or the mean price of the metropolitan area's firms when no firm of the sector has stock. If its cash does not cover the whole bill, the firm scales every purchase down in proportion, and a firm with no cash buys nothing. The firm adds to its input stock the money it spent over the budgeting price.

Output is the plan scaled by the scarcest input \citep{miller2022input}:
\begin{equation}
Q = Q^{*} \min_{k} \min\left( 1,\ \frac{M_k}{a_{kj} Q^{*}} \right),
\end{equation}
where $M_k$ is the stock of input $k$. The inputs used leave the stock, and the output joins the firm's stock of product.

An own-account pool produces $\phi_j \psi_j \Delta^{-1} \sum_i q_i^{\alpha}$ with its members, where $\psi_j$ is the value added per own-account worker of the sector over that per other worker. It sells at most this output, at the mean price of the sector's firms with staff.

The local share $s_j$ of each product follows the interregional input--output adjustment system of \citet{haddad_matriz_2025}. A region meets its own demand for a product up to its supply, times a factor $F_j$ that measures how far the product trades between regions. Until the exports stage of the first month, $s_j = F_j$. In that stage the model measures each product's local output $X_j$, the capacity of its firms plus the output of its own-account pool, and its local demand $D_j$. Demand adds the firms' input need to the money of households, government, expected investment and, in transport, commuting fares, over the sector's price $p_j$. Then
\begin{equation}
s_j = F_j \min\left( 1,\ \frac{X_j}{D_j} \right), \qquad E_j = X_j - s_j D_j,
\end{equation}
where $E_j$ is the quantity exported. Construction and government keep $s_j = F_j$ and export nothing. In month 4 the shares and exports are computed again, with the household spending and fares of month 1 scaled by the household income paid in months 2 and 3 over the permanent income of month 1. They stay fixed for the rest of the run.

Each month the rest of Brazil spends
\begin{equation}
B_{j,t} = E_j\, \frac{G_t}{G_1}\, p_{j,t}^{\,1-\varepsilon}
\end{equation}
on product $j$, where $G$ is the national real GDP index and $\varepsilon$ the price elasticity of exports. The sector's own-account pool takes its part first. The rest goes to the firms of the sector with stock in proportion to the value of their stock, or in equal parts to all its firms when none has stock. The sector price $p_j$ is the stock-weighted mean price of its firms with stock, or the mean price of all its firms when none has stock.

After paying wages and taxes, a firm revises its price with probability $\sigma$ \citep{blinder1994}. It draws a step $\delta$ uniformly from $\{0, 0.01, \ldots, 2\mu\}$ and compares its stock plus capacity with $(1 + \rho)\, x$ \citetext{\citealp{lengnick2013}; \citealp{gaffeo2008}}, where $x$ is the quantity it sold this month. With $u$ the quantity it refused, the price becomes
\begin{equation}
p' =
\begin{cases}
\min\left( p\,(1 + \delta),\ \bar{p}_j \right) & I + K \leq (1+\rho)\, x \text{ and } p < \bar{p}_j, \\[2pt]
p\,(1 - \nu \delta) & I + K > (1+\rho)\, x,\ p > P \text{ and } u = 0, \\[2pt]
p & \text{otherwise},
\end{cases}
\end{equation}
with the ceiling
\begin{equation}
\bar{p}_j =
\begin{cases}
\min\left( P(1 + c),\ 1 + \tau_j \right) & j \text{ tradable}, \\
P(1 + c) & \text{otherwise},
\end{cases}
\end{equation}
where $P = 1$ is the national price level, $c$ the cap on the premium over it and $\tau_j$ the national transport margin of product $j$. Agriculture, mining and manufacturing are tradable. In the other sectors except construction, a firm that refused buyers then raises its price by $\eta\, u / (x + u)$, beyond the cap. An own-account pool does not set a price.

{\small
\begin{longtable}{p{1.6cm}p{7.8cm}p{1.6cm}p{3.0cm}}
\caption{Parameters of firm production, trade and prices.}\label{tab:odd-production}\\
\toprule
\textbf{Symbol} & \textbf{Meaning} & \textbf{Value} & \textbf{Source} \\
\midrule
\endfirsthead
\toprule
\textbf{Symbol} & \textbf{Meaning} & \textbf{Value} & \textbf{Source} \\
\midrule
\endhead
$\alpha$ & productivity exponent on years of study & 0.686 & calibrated \\
$\phi_j$ & output per worker relative to the national mean & by sector & \citet{ibge_tru2015} \\
$\Delta$ & productivity scale & by run & Section~\ref{sec:odd-init} \\
$\rho$ & stock target, share of demand & 0.2 & set in the code \\
$a_{kj}$ & national input coefficients & by sector & \citet{ibge_matriz_2018} \\
$n_I$ & firms in an input buyer's sample & 10 & set in the code \\
$\psi_j$ & own-account relative productivity & by sector & \citet{ibge_censo_2010}, sample microdata, and national accounts 2010 \\
$F_j$ & trade potential, agriculture, mining and manufacturing, and other sectors & 0.5, 0.9 & \citet{haddad_matriz_2025} \\
$G_t$ & national real GDP index & by year & IBGE, via \citet{bcb_sgs}, series 7326 \\
$\varepsilon$ & price elasticity of exports & 1 & set in the code \\
$\sigma$ & monthly probability of a price revision & 0.817 & calibrated \\
$\mu$ & half the largest price step & 0.1 & set in the code \\
$\nu$ & damping of price cuts & 0.1 & set in the code \\
$c$ & cap on the premium over the national price & 0.0875 & set in the code \\
$\tau_j$ & national transport margin & by sector & \citet{ibge_tru2015} \\
$\eta$ & price response to refused demand & 0.1 & set in the code \\
\bottomrule
\end{longtable}}

\subsubsection{Firm wages, profit and investment}\label{sec:odd-finance}

A private firm pays its staff the labour share of the value added it made this month. The wage bill is
\begin{equation}
\Omega = \omega_j \left( \tilde{R} - N \right), \qquad
\tilde{R} =
\begin{cases}
R & R > 0, \\
B / k_F & R = 0,
\end{cases}
\end{equation}
where $R$ is the month's revenue net of the taxes on products, $N$ its input cost and $B$ its cash. A firm that sold nothing advances a share $1/k_F$ of its cash as revenue. The labour share $\omega_j$ is the sector's compensation of employees and gross mixed income over its value added, net of the own-account pool's share $\pi_j$:
\begin{equation}
\omega_j = \max\left( 0,\ \frac{\omega^{0}_j - \pi_j}{1 - \pi_j} \right).
\end{equation}
A builder's revenue also holds the month's part of its dwelling sales, which it receives over $h$ months, or, before the first sale is paid, the revenue it planned for the month, up to the cash it does not yet owe. The month's recovery of its land cost counts as input cost in the wage bill. The construction submodel sets out both.

The bill is divided among the employees in proportion to their wage weights,
\begin{equation}
g_i = \Omega\, \frac{\xi_i}{\sum_{l} \xi_l}, \qquad \xi_i = q_i^{\alpha}\, \exp\left( b_1 a_i + b_2 a_i^2 \right) \epsilon_i,
\label{eq:wage-weight}
\end{equation}
where $a_i$ is the employee's age, $b_1$ and $b_2$ the 2010 Census age profile of labour income and $\epsilon_i$ the earnings factor drawn at birth. The employee receives $(1 - t_L)\, g_i$, and the labour tax $t_L g_i$ goes to the firm's weighting area. An employee without a car also receives the employer's part of the fare, $\max(0,\ d_i c_{\text{pub}} - v\, g_i)$, where $d_i$ is the commuting distance. The firm pays the bill and the fares from its cash, which can turn negative. A firm whose bill is not positive pays no wages and counts the month as unpaid, which the labour market uses.

The firm then pays the tax $t_F \max(0,\ R - \Omega - N)$ on its operating surplus to its weighting area. Its profit is
\begin{equation}
\Pi = R - \Omega - N - T_F,
\end{equation}
where $T_F$ is the firm tax.

After every firm has revised its price, each private firm keeps a capital buffer and pays out its cash above it. The buffer is $k_F$ months of its cost, measured as its capacity times its price, $k_F\, p K$. A builder keeps $k_C$ months, and at least the cost of one median project, and counts as cash only what it does not yet owe as wages from its dwelling sales. A share $\iota$ of the payout of all firms goes to the metropolitan area's investment fund, and the rest goes to owners outside the metropolitan area.

In the consumption stage of the next month, the investment fund buys capital goods in the national composition of gross fixed capital formation in the input--output table. In each sector it buys the share $1 - s_j$ from the rest of Brazil and pays the own-account pool its part. It spends the rest at the cheapest firm with stock in a sample of $n$ firms of the sector. In agriculture, mining and manufacturing, what that firm cannot serve is bought from the rest of Brazil. Money for which no firm has stock stays in the fund.

An own-account pool pays no firm tax and keeps no capital. Each month it buys the inputs its sales used, at the sector's mean price, and pays all its remaining cash to its members, in proportion to their wage weights.

{\small
\begin{longtable}{p{1.6cm}p{7.8cm}p{1.6cm}p{3.0cm}}
\caption{Parameters of firm wages, profit and investment.}\label{tab:odd-finance}\\
\toprule
\textbf{Symbol} & \textbf{Meaning} & \textbf{Value} & \textbf{Source} \\
\midrule
\endfirsthead
\toprule
\textbf{Symbol} & \textbf{Meaning} & \textbf{Value} & \textbf{Source} \\
\midrule
\endhead
$\omega^{0}_j$ & labour share of value added & by sector & \citet{ibge_tru2015} \\
$b_1$, $b_2$ & age profile of labour income & by urban concentration area & \citet{ibge_censo_2010}, sample microdata \\
$t_L$ & labour tax, on compensation & 0.332 & \citet{ibge_cei}, 2010 \\
$t_F$ & firm tax, on gross operating surplus & 0.185 & \citet{ibge_cei}, 2010 \\
$k_F$ & capital buffer, months of cost & 3 & set in the code \\
$k_C$ & builder's capital buffer, months of cost & 12 & set in the code \\
$h$ & months over which a builder receives a sale & 12 & set in the code \\
$\iota$ & investment rate, corporate gross fixed capital formation over gross operating surplus & 0.403 & \citet{ibge_cei}, 2015 \\
\bottomrule
\end{longtable}}

\subsubsection{Firm entry and exit}\label{sec:odd-entry}

Firms leave first and enter after, at the start of each month. A private firm leaves after $T_X$ months in a row with no cash, or with neither workers nor sales. Government firms and own-account pools never leave. A builder keeps counting the months, and it leaves only once it has no dwelling for sale or under construction. Its workers become job seekers and its stock of product is lost. Its remaining cash goes in equal parts to the other firms of its sector, or to all households when the sector has no other firm. A negative balance is written off.

New firms enter each municipality at its mean monthly change in the number of RAIS establishments from 2010 to 2021, scaled to the run's share $f$ of the population. With $g_m$ that expected number, the municipality receives
\begin{equation}
n_m = [g_m] + \mathbb{1}\left( u < g_m - [g_m] \right)
\end{equation}
new firms in a month, where $[\cdot]$ rounds to the nearest integer and $u$ is uniform on $[0,1]$. A municipality with $n_m \leq 0$ receives none, so a fall in the number of establishments does not remove firms.

Each new firm draws its weighting area with probability
\begin{equation}
P(a) \propto \frac{1}{2} \left( \frac{\bar{\Pi}_a}{\sum_{b} \bar{\Pi}_b} + \frac{\bar{e}_a}{\sum_{b} \bar{e}_b} \right),
\end{equation}
where $\bar{\Pi}_a$ is the mean profit of the weighting area's firms, floored at zero, and $\bar{e}_a$ their mean number of employees. When no weighting area has profit or employees, all weighting areas are equally likely. The firm's sector is drawn from the urban concentration area's 2010 shares of formal employment by sector, without government. The firm sits at a random point in its weighting area, with its sector's productivity. Owners outside the metropolitan area give it the capital buffer of the median firm of its sector with staff, $k_F$ months of that firm's cost, or for a builder $k_C$ months and at least one median project. When no firm of the drawn sector has staff, the entrant has no capital to copy and does not enter. The new firm starts with no workers and hires through the labour market.

{\small
\begin{longtable}{p{1.6cm}p{7.8cm}p{1.6cm}p{3.0cm}}
\caption{Parameters of firm entry and exit.}\label{tab:odd-entry}\\
\toprule
\textbf{Symbol} & \textbf{Meaning} & \textbf{Value} & \textbf{Source} \\
\midrule
\endfirsthead
\toprule
\textbf{Symbol} & \textbf{Meaning} & \textbf{Value} & \textbf{Source} \\
\midrule
\endhead
$T_X$ & months insolvent or idle before a firm leaves & 6 & set in the code \\
$g_m$ & establishments entering a month, before scaling & by municipality & \citet{rais2010}, 2010 and 2021 \\
$f$ & share of the population in the run & 0.01 & set in the code \\
& sector shares of new firms & by sector & \citet{rais2010} and \citet{ibge_cempre2010} \\
\bottomrule
\end{longtable}}

\subsubsection{Labour market}\label{sec:odd-labour}

A person aged 17 to 69 is in the labour force while the participation draw it received at initialisation lies below the 2010 Census participation rate of its sex, age group and municipality. The labour stage runs in six steps.

\begin{enumerate}
\item Employed persons who are no longer in the labour force leave their jobs.

\item Every person in the labour force without a job is a job seeker. Each seeker meets the month's vacancies with probability $\phi_U$, the monthly job-finding rate. The others wait for the next month.

\item The own-account pools take or release members. At each of four education levels $\ell$, the pools hold $\left[ o_\ell / (1 - o_\ell) \cdot E_\ell \right]$ members, where $o_\ell$ is the 2010 Census own-account share of the employed at that level, $E_\ell$ the level's employed outside the pools and $[\cdot]$ rounding to the nearest integer. Members above the target, drawn at random, leave without work. A shortfall is filled from the level's seekers who met the vacancies, drawn at random. Each joins the pool of a sector drawn from the level's own-account sector mix in the 2010 Census.

\item Government firms post vacancies or dismiss workers to reach the public headcount of the year, scaled by $f$. The vacancies or dismissals are spread over the government firms in random order.

\item Each private firm adjusts its staff with probability $\chi$. The first rule that applies sets what it does.
\begin{enumerate}
\item A firm with no cash dismisses one worker.
\item A firm that paid no wages for $T_U$ months in a row dismisses one worker.
\item A builder follows its dwelling pipeline (construction submodel).
\item A firm whose stock and capacity fell short of its stock target at its last price revision, and whose profit is not negative, posts vacancies \citep{lengnick2013}. It posts the workers it needs to close the gap at its current output per worker, at least one and at most its current staff.
\item A firm whose capacity exceeds $\max\left( (1+\rho)(x + u),\ \rho K \right)$, this month's sales $x$ plus refusals $u$ with the stock target, dismisses the excess workers, at most half its staff.
\item A firm with a negative profit and no shortfall dismisses one worker.
\end{enumerate}
A firm that dismissed no one and paid its wages also posts one vacancy for each worker it lost to separation or death since it last adjusted. Dismissed workers are drawn at random.

\item Vacancies and seekers are matched. With fewer than two vacancies no one is matched. Otherwise the vacancies are shuffled and split, a share $1 - \delta_D$ to a first round and $\delta_D$ to a second round, which takes the seekers the first round left. Before matching, each seeker with a past wage draws car ownership with the probability of its wage decile, and a seeker without one has no car. In each round every vacancy draws $n_H$ seekers, and each pair of vacancy $v$ and seeker $i$ receives the score \citep{neugart_agent-based_2018}
\begin{equation}
S_{vi} = \beta_H \ln \tilde{t}_{vi} + (1 - \beta_H) \ln \tilde{w}_v.
\end{equation}
Here $\tilde{t}_{vi}$ is one minus the commuting cost to the firm, distance times $c_{\text{car}}$ or $c_{\text{pub}}$, normalised over the vacancy's sample. $\tilde{w}_v$ is the firm's offered wage, normalised over the round's vacancies. Each term is bounded below by $10^{-3}$. A private firm offers its wage bill per worker, $\omega_j (R - N)$ over its staff (Section~\ref{sec:odd-finance}), and a government firm the public wage. All pairs are ranked by score, and a pair becomes a hire when neither its firm nor its seeker has been matched in the round. A firm therefore hires at most one worker in a round, however many vacancies it posted. Vacancies left open lapse at the end of the month.
\end{enumerate}

Last, each employee aged 17 to 69 outside the pools leaves the job with probability $\phi_S$, the monthly separation rate, and seeks work from the next month.

Employers rank seekers by commuting cost and offered wage alone, so a seeker's chance of being hired is the same at every level of education. Education enters the labour market through the worker's capacity and share of the wage bill (Sections~\ref{sec:odd-production} and~\ref{sec:odd-finance}) and through the own-account pools, which hold the Census share of own-account work at each education level.

{\small
\begin{longtable}{p{1.6cm}p{7.8cm}p{1.6cm}p{3.0cm}}
\caption{Parameters of the labour market.}\label{tab:odd-labour}\\
\toprule
\textbf{Symbol} & \textbf{Meaning} & \textbf{Value} & \textbf{Source} \\
\midrule
\endfirsthead
\toprule
\textbf{Symbol} & \textbf{Meaning} & \textbf{Value} & \textbf{Source} \\
\midrule
\endhead
$\phi_P$ & participation rates by sex, age group and municipality & by cell & \citet{ibge_censo_2010}, sample (Sidra 3573) \\
$\phi_U$ & monthly job-finding rate, unemployed to employed & 0.168 & \citet{ibge_pme2010} \\
$\phi_S$ & monthly separation rate, employee to unemployed & 0.0095 & \citet{ibge_pme2010} \\
$o_\ell$ & own-account share of the employed, by education level & by level & \citet{ibge_censo_2010}, sample microdata \\
& public headcount by municipality and year & by year & \citet{ibge_censo_2010}, \citet{ibge_pnadc} and \citet{rais2010} \\
$\chi$ & monthly probability that a firm adjusts its staff & 0.41 & calibrated \\
$T_U$ & months without paying wages before a dismissal & 3 & set in the code \\
$\delta_D$ & share of vacancies in the second round & 0.2 & set in the code \\
& car ownership by wage decile & 0.12 to 0.91 & set in the code \\
$n_H$ & seekers sampled per vacancy & 20 & set in the code \\
$\beta_H$ & weight of commuting in the score, the rest on the wage & 0.2 & set in the code \\
\bottomrule
\end{longtable}}

\subsubsection{Housing market}\label{sec:odd-housing}

In stage~11 the model chooses the households that enter the housing market, prices every dwelling, lists the vacant ones, splits the entering households into tenants and buyers, and runs a rental market and then a sales market. Each dwelling then pays its property tax. Rents are paid in stage~7.

\paragraph{Prices.} Each month every dwelling, occupied or vacant, receives a new price \citetext{\citealp{rosen1974}; \citealp{malpezzi2002}; \citealp{rosenthal_ross2015}}:
\begin{equation}
p_h = \Lambda\, \mathcal{S}_h\, \mathcal{Q}_h\, \mathcal{I}_r
\left[ (1 - \underline{\vartheta})\, e^{-\gamma_T T_h} + \underline{\vartheta} \right]
\left( 1 + \nu_H \tilde{Y}_r \right)
\min\left( \max\left( 1 + \gamma_V (V^{*} - V),\ \underline{\vartheta} \right),\ \bar{\vartheta} \right),
\end{equation}
where $\mathcal{S}_h$ is the dwelling's floor area, $\mathcal{Q}_h$ its quality and $\mathcal{I}_r$ the quality-of-life index of its weighting area $r$. The scale $\Lambda$, one per urban concentration area, is set at initialisation so that a month's rent is the price times $r_H/12$, with $r_H$ the gross rental yield of 2010, and so that the mean rent of the initially rented dwellings equals the 2010 Census mean rent of renting households (Section~\ref{sec:odd-init}). $T_h$ counts the months the dwelling has stood vacant on the list, and the second factor lowers its price towards the floor $\underline{\vartheta}$ as that time grows \citep{geanakoplos2026}. $\tilde{Y}_r$ is the median permanent income of the households living in weighting area $r$, scaled to run from 0 in the poorest weighting area to 1 in the richest \citetext{\citealp{ge2017}; \citealp{denadai_lepri2018}}. $V$ is the share of vacant dwellings in the urban concentration area at the end of the previous month, 0.1 in the first month, and $V^{*}$ the reference vacancy rate. The last factor raises the price when vacancy is below the reference and lowers it when vacancy is above, between $\underline{\vartheta}$ and $\bar{\vartheta}$. Builders and buyers see this price, which already holds the vacancy factor.

A dwelling joins the list the first month it is vacant, with $T_h = 0$, and $T_h$ grows by one each month it is listed and vacant. It leaves the list when it is sold, which sets $T_h$ to zero, or when a household lives in it at the monthly update. A dwelling that a household moves into keeps its $T_h$, and so its price, until it stands vacant again and rejoins the list at $T_h = 0$.

\paragraph{Entry.} The households enter in order of a score, using the dwelling prices of the previous month. A household is excluded unless it bought goods last month, paid last month's rent, holds savings at home and deposits at the bank, has no loan, and has at least 30\% of its members aged 17 to 69 employed. Its liquid funds $L_f$, savings plus deposits, place it in a submarket $k$, and it looks only at dwellings of quality $k$. The cut points are the quantiles $0.4$, $0.7$, $0.9$ and $1$ of all dwelling prices, and $k$ runs from 1, for funds below the first cut, to 5, for funds above the dearest dwelling. The household also needs $L_f \geq \delta_P \bar{p}_k$, where $\bar{p}_k$ is the price at the upper cut of its submarket, or at the dearest dwelling for $k = 5$. The score is
\begin{equation}
\begin{split}
E_f ={}& \mathbb{1}(\text{tenant}) + \min\left(1,\ \max\left(0,\ \frac{n_f / \mathcal{S}_h - 1}{2}\right)\right) \\
&- \beta_F \max\left( 0,\ r_t - \frac{r_H}{12} \right)
- \max\left( 0,\ 1 - \frac{L_f - \delta_P \bar{p}_k}{k_L\, Y_f} \right),
\end{split}
\end{equation}
where $n_f$ is the number of members, $\mathcal{S}_h$ the floor area of the current dwelling in square metres, $r_t$ the bank's monthly deposit rate and $Y_f$ the permanent income. The four terms are the need of a tenant, crowding, the return the bank pays over the rental yield, and the months of income left after the down payment. Floor area is at least 10\,m$^2$, so the crowding term is zero for any household of fewer than ten members. A household that owns its dwelling therefore scores at most zero, and only tenants enter. The households with a positive score enter, highest first, up to a share $s_M$ of all households.

\paragraph{Funds and submarkets.} Each entering household's purchasing funds are its liquid funds plus the largest loan the bank would grant it (credit submodel). Its credit line depends on its permanent income among the entering households: below the quantile $\kappa_F$ it borrows from FGTS, between $\kappa_F$ and $\kappa_S$ from SBPE, and above $\kappa_S$ at the market rate. A random share $s_R$ of the listed dwellings owned by households is offered for rent. Builders' dwellings are only sold. The other listed dwellings priced below the largest purchasing funds of any entering household are for sale. Submarket $k$ holds the dwellings of quality $k$ \citep{alves_furtado2022}, so dwellings of quality 0.5 belong to none.

In each submarket a random share $s_R$ of the entering households rents. So does every other household whose purchasing funds fall short of the cheapest dwelling of its quality for sale. The rest buy. When no dwelling is for sale, every entering household rents.

\paragraph{Rental market.} In each submarket, the renting households choose among the vacant dwellings of their quality offered for rent, the household with the highest permanent income first. Each draws a sample of $n_D$ such dwellings. Among those whose rent $p_h r_H / 12$ is below its permanent income it picks one at random, at that rent. If there is none, it takes the cheapest in the sample at the rent $p_h \frac{r_H}{12} (1 - \delta_R / n)$, where $n$ is the size of the sample. A household moves only if the new dwelling's price is at least that of its current one and the rent is at most $c_R$ of its permanent income, the rent burden above which the Fundação João Pinheiro counts a household in the housing deficit \citep{cmap2020}. A household without a dwelling, formed in the demography stage, always moves in. The rent stays fixed for the tenancy.

\paragraph{Sales market.} Each buying household draws a sample of $n_D$ dwellings for sale of its quality and tries them from the dearest down \citetext{\citealp{axtell2014}; \citealp{goldstein2017}; \citealp{evans2021}}. It passes over any dwelling a household has moved into since the list was drawn up that month. With liquid funds $L_f$ and purchasing funds $F_f$, it offers for a dwelling of price $p$ \citep{alves_furtado2022}
\begin{equation}
p^{\text{paid}} =
\begin{cases}
\min\left( \dfrac{L_f + p}{2},\ \dfrac{1 + c_H}{2}\, p \right) & L_f > p, \\[8pt]
\min\left( \dfrac{F_f + p}{2},\ \dfrac{1 + c_H}{2}\, p \right) & L_f \leq p < F_f, \\[8pt]
L_f \text{ with probability } V & F_f \leq p,\ L_f > c_L\, p.
\end{cases}
\end{equation}
In the second case the household borrows $p^{\text{paid}} - L_f$. It moves to the next dwelling if the loan exceeds the loan-to-value cap of its credit line, $\Theta_F$, $\Theta_S$ or $\Theta_M$, or if the bank refuses it. In the third case, when even its purchasing funds fall short of the price, it buys at its liquid funds with probability $V$, the vacancy rate, and otherwise moves on. The household buys the first dwelling that passes and leaves the market.

The buyer withdraws all its savings and deposits, adds the loan, pays the price and keeps the change in cash. The weighting area collects the transaction tax $t_T p^{\text{paid}}$. A selling household receives the rest at once. A builder receives it over $h$ months (Section~\ref{sec:odd-finance}). The dwelling leaves the list and the month's submarket, so it is sold at most once a month. A buyer that had no dwelling moves in. A tenant ends its tenancy and moves in. New households formed in the demography stage use the same negotiation at the market rate, over all vacant listed dwellings, and rent if they cannot buy.

\paragraph{Rent and property tax.} In stage~7 each tenant pays its rent from its savings at home and, if those fall short, from its deposits. A housing programme pays the rent of a tenant while it holds a voucher. A tenant that pays nothing is in default for the month, which excludes it from the next housing market. The landlord receives the payment less the tax $t_R$ on rent, which goes with the labour taxes (public finance submodel). In stage~11 each dwelling pays $t_P p_h / 12$ of property tax to its weighting area, from its occupant or, when vacant, from its owner. A payer whose cash does not exceed the tax pays nothing that month.

{\small
\begin{longtable}{p{1.6cm}p{7.8cm}p{1.6cm}p{3.0cm}}
\caption{Parameters of the housing market.}\label{tab:odd-housing}\\
\toprule
\textbf{Symbol} & \textbf{Meaning} & \textbf{Value} & \textbf{Source} \\
\midrule
\endfirsthead
\toprule
\textbf{Symbol} & \textbf{Meaning} & \textbf{Value} & \textbf{Source} \\
\midrule
\endhead
$r_H$ & gross rental yield, a year & 0.0664 & \citet{fipezap2010} \\
$\Lambda$ & price scale & by urban concentration area & \citet{ibge_censo_2010}, sample microdata \\
$\gamma_T$ & decay of the price with months vacant on the list & 0.02 & set in the code \\
$\underline{\vartheta}$ & floor of the time-on-list and vacancy factors & 0.65 & set in the code \\
$\bar{\vartheta}$ & ceiling of the vacancy factor & 1.3 & set in the code \\
$\nu_H$ & weight of the neighbourhood's income & 0.2 & set in the code \\
$V^{*}$ & reference vacancy rate & 0.08 & set in the code \\
$\gamma_V$ & response of the price to vacancy & 5 & set in the code \\
& cut points of the submarkets, quantiles of dwelling prices & 0.4, 0.7, 0.9, 1 & set in the code \\
& employed share of members aged 17 to 69 needed to enter & 0.3 & set in the code \\
$\delta_P$ & down payment needed to enter, share of the submarket's price & 0.2 & set in the code \\
$\beta_F$ & weight of the bank's return over the rental yield & 60 & set in the code \\
$k_L$ & months of income to keep liquid after the down payment & 6 & set in the code \\
$s_M$ & largest monthly share of households entering & 0.005 & set in the code \\
$\kappa_F$, $\kappa_S$ & income quantiles of the FGTS and SBPE lines among entering households & 0.70, 0.85 & set in the code \\
$s_R$ & share of listed dwellings and of entering households that rent & 0.4 & set in the code \\
$n_D$ & dwellings in a household's sample & 15 & set in the code \\
$\delta_R$ & rent reduction below budget, divided by the sample size & 0.1 & set in the code \\
$c_R$ & largest rent over permanent income for a housed household & 0.3 & set in the code \\
$c_H$ & cap on the buyer's means over the price & 1.3 & set in the code \\
$c_L$ & smallest liquid funds over the price for a purchase below the ask & 0.7 & set in the code \\
$\Theta_F$, $\Theta_S$, $\Theta_M$ & loan-to-value caps, FGTS, SBPE and market & 0.95, 0.90, 0.80 & set in the code \\
$t_T$ & transaction tax & 0.004 & set in the code \\
$t_R$ & tax on rent & 0.053 & \citet{ibge_cei}, 2010 \\
$t_P$ & property tax, a year, on the price & by urban concentration area & \citet{stn_finbra2010} \\
\bottomrule
\end{longtable}}

\subsubsection{Construction}\label{sec:odd-construction}

Builders are the firms of the construction sector outside the own-account pool. They produce construction output at capacity (Section~\ref{sec:odd-production}) and turn it into dwellings. Each month, in stage~2, every weighting area receives a number of new building plots drawn from a Poisson distribution with mean $\max(\lambda_P,\ \underline{P}/n_A)$, where $n_A$ is the number of weighting areas of the urban concentration area. Plots not used carry over.

\paragraph{Planning.} In stage~9 each builder, in the order of creation, first decides whether to plan \citep{alves_furtado2022}. It skips the month with probability $1 - e^{-\beta_V V}$, where $V$ is the vacancy rate of the urban concentration area at the end of the previous month. It also skips when it holds more than $H_{\max}$ dwellings for sale. A builder that plans draws the quality of the dwelling, 1 to 4 with probabilities 0.22, 0.38, 0.30 and 0.10, and its floor area from a lognormal distribution whose median is 45, 70, 110 or 160\,m$^2$ by quality, with dispersion $\sigma_S$. On its first plan it also draws its cost factor $\pi_b$ uniformly from $\{0.50, 0.51, \ldots, 1\}$.

For each weighting area $r$ with a plot left, the builder compares the dwelling's expected price with its cost:
\begin{equation}
\hat{p}_r = \Lambda\, \mathcal{S}\, \mathcal{Q}\, \mathcal{I}_r\, \mathcal{V}, \qquad
L_r = \lambda_L\, \Lambda\, \mathcal{S}\, \mathcal{Q}\, \mathcal{I}_r, \qquad
W = \mathcal{S}\, c_{s}\, b(\mathcal{Q})\, \frac{\pi_b}{\bar{\pi}},
\end{equation}
where $\mathcal{V}$ is the vacancy factor of the price rule (Section~\ref{sec:odd-housing}), $L_r$ the cost of land, $W$ the cost of works, $c_s$ the state's cost of works per square metre in July 2010 and $\bar{\pi}$ the mean of the cost-factor draw. The cost of works comes from Sinapi, the national survey of construction costs that IBGE and Caixa Econ\^omica Federal publish each month by state \citep{sinapi}. The CUB (Custo Unitário Básico) is the cost per square metre of standard projects, by finish, that the state builders' associations publish under the norm NBR 12.721 \citep{cbic_cub2010}. The ratio $b(\mathcal{Q})$ is the CUB of a finish standard over the CUB of the normal one: low for quality 1, normal for quality 2 and high for quality 4, with quality 3 halfway between the last two. Area $r$ is profitable when $\hat{p}_r - W - L_r > 0$ and the builder's free cash covers $L_r$. Free cash is its cash less the wages it still owes out of past sales and less $k_F$ months of the cost of its staff. The builder picks one such weighting area at random. It uses a plot, pays the land to the weighting area as transaction tax and recovers it from its revenue over the next $h$ months (Section~\ref{sec:odd-finance}). The project's cost in construction output is $W$ over the builder's price.

\paragraph{Completion.} After planning, the builder completes at most one dwelling, the oldest project whose cost is below its stock of output. The cost leaves the stock. The dwelling is placed at a random point of its weighting area, inside the municipality's urban footprint with the probability used at initialisation (Section~\ref{sec:odd-init}), and its price is $\Lambda\, \mathcal{S}\, \mathcal{Q}\, \mathcal{I}_r$. A market dwelling joins the builder's dwellings for sale and enters the housing market in stage~11. A dwelling built under an MCMV contract stays off the market until the programme hands it over (Section~\ref{sec:odd-mcmv}).

\paragraph{Staff.} In the labour stage a builder that adjusts its staff (Section~\ref{sec:odd-labour}) posts one vacancy when the cheapest of its pending projects costs more than its stock of output, or when this month's plan found a profitable weighting area and it holds no more than $H_{\max}$ dwellings for sale. Otherwise a builder with more than $H_{\max}$ dwellings for sale dismisses one worker.

Builders pay the works cost of 2010 for a market dwelling in every year, and that cost times the year's ratio of the state's Sinapi to the IPCA for a dwelling built under an MCMV contract (Section~\ref{sec:odd-mcmv}).

{\small
\begin{longtable}{p{1.6cm}p{7.8cm}p{1.6cm}p{3.0cm}}
\caption{Parameters of construction.}\label{tab:odd-construction}\\
\toprule
\textbf{Symbol} & \textbf{Meaning} & \textbf{Value} & \textbf{Source} \\
\midrule
\endfirsthead
\toprule
\textbf{Symbol} & \textbf{Meaning} & \textbf{Value} & \textbf{Source} \\
\midrule
\endhead
$\lambda_P$ & mean new plots per weighting area and month & 1.5 & set in the code \\
$\underline{P}$ & smallest mean of new plots per urban concentration area and month & 10 & set in the code \\
$\beta_V$ & response of planning to vacancy & 9.77 & calibrated \\
$H_{\max}$ & largest stock of dwellings for sale a builder keeps adding to & 36 & set in the code \\
& probabilities of quality 1 to 4 & 0.22, 0.38, 0.30, 0.10 & set in the code \\
& median floor area by quality, m$^2$ & 45, 70, 110, 160 & set in the code \\
$\sigma_S$ & dispersion of the log floor area & 0.4 & set in the code \\
$\bar{\pi}$ & mean of the builder's cost-factor draw & 0.75 & set in the code \\
$\lambda_L$ & cost of land, share of the dwelling's price & 0.15 & set in the code \\
$c_s$ & works cost per m$^2$, normal standard, by state & by state & \citet{sinapi}, July 2010 \\
$b(1)$, $b(4)$ & low and high finish standards over the normal one & 0.86, 1.26 & \citet{cbic_cub2010}, R-1, medians over states \\
$k_F$ & months of staff cost held back from free cash & 3 & set in the code \\
\bottomrule
\end{longtable}}

\subsubsection{Housing programme (MCMV)}\label{sec:odd-mcmv}

MCMV Faixa 1 \citep{cmap2020} runs in stage~14. It collects money from outside the urban concentration area, commissions dwellings from builders and gives them to low-income households that own no dwelling.

\paragraph{Money.} Each month every municipality $m$ adds to the programme account
\begin{equation}
M_{m,t} = \frac{s_t}{100}\, Y_{m,t}, \qquad
Y_{m,t} =
\begin{cases}
\text{GDP}_{m,t-1} & t \leq 24, \\[2pt]
\bar{Y}_m\, G_{y(t)} & t > 24,
\end{cases}
\end{equation}
where $s_t$ is the OGU share of GDP of the period (Section~\ref{sec:odd-input}), $\text{GDP}_{m,t-1}$ the value added of the municipality's firms last month, $\bar{Y}_m$ its mean over months 13 to 24 of that value added over the national real GDP index, and $G_{y(t)}$ the index of the current year. The programme account of the urban concentration area keeps what it does not spend.

\paragraph{Register and queue.} Each month the programme registers, in the weighting area where they live, the households whose permanent income lies below the quantile $q_M$ of the permanent incomes of all households \citep{alves_furtado2022}. A household registered in any of the last twelve months that still exists and owns no dwelling is eligible. The queue takes the weighting areas in the order of their codes, and within a weighting area the households in the order of their first registration in the twelve months.

\paragraph{Handover.} The programme first takes the dwellings completed under contract that builders hold, and gives each to the next household in the queue while the queue lasts. It pays the builder the contract price less the transaction tax $t_T$, which goes to the dwelling's weighting area, and the builder receives the payment over $h$ months as it does a sale (Section~\ref{sec:odd-finance}). The dwelling joins the stock, owned by the household, which leaves its rented dwelling and moves in. The balance of the account and the committed money fall by the contract price.

\paragraph{Contracts.} The programme then offers contracts at the contract price $\bar{c}_{y}$ of the year. Builders are drawn in random order, and each takes at most one contract a month while the balance of the account less the committed money covers $\bar{c}_y$. A builder takes the contract if a weighting area qualifies. It draws the floor area of a quality-1 dwelling and considers each weighting area with a plot left, at
\begin{equation}
L_r = \lambda_L\, \Lambda\, \mathcal{S}\, \mathcal{I}_r, \qquad
W_y = \mathcal{S}\, c_{s}\, b(1)\, \frac{\pi_b}{\bar{\pi}}\, f_{s,y},
\end{equation}
where $f_{s,y}$ is the state's Sinapi over the IPCA in year $y$, 2010 = 1. A weighting area qualifies when $\bar{c}_y - W_y - L_r > 0$ and the builder's free cash covers $L_r$. The builder picks one at random and starts the project as in construction, with the contract price attached. Each contract adds $\bar{c}_y$ to the committed money.

The contract price of a year is the median price per dwelling of the urban concentration area's FAR contracts signed in that year, weighted by the dwellings not cancelled and deflated by the IPCA. Years without contracts are interpolated within the metropolitan area. From 2027 the price holds the metropolitan area's mean of 2024--2026. The ratio $f_{s,y}$ holds its last observed value after the series ends.

{\small
\begin{longtable}{p{1.6cm}p{7.8cm}p{1.6cm}p{3.0cm}}
\caption{Parameters of the housing programme.}\label{tab:odd-mcmv}\\
\toprule
\textbf{Symbol} & \textbf{Meaning} & \textbf{Value} & \textbf{Source} \\
\midrule
\endfirsthead
\toprule
\textbf{Symbol} & \textbf{Meaning} & \textbf{Value} & \textbf{Source} \\
\midrule
\endhead
$s_t$ & OGU share of GDP, \%, in 2010--2016, 2017--2022 and 2023--2025, then the scenario & 0.25, 0.04, 0.09 & means of the federal subsidy over 2011--2016 and 2017--2022, value of 2023, \citet{cmap2020}, \citet{osu2022}, \citet{osu2023}, \citet{osu2025} \\
$G_y$ & national real GDP index & by year & IBGE, via \citet{bcb_sgs}, series 7326 \\
$q_M$ & income limit, quantile of permanent income & 0.38 & set in the code \\
& months on the register & 12 & set in the code \\
$\bar{c}_y$ & contract price per dwelling & by metropolitan area and year & \citet{mcid_mcmv2026} \\
$f_{s,y}$ & state Sinapi over the IPCA, 2010 = 1 & by state and year & \citet{sinapi} and the IPCA \citep{ibge_ipca} \\
$t_T$ & transaction tax & 0.004 & set in the code \\
$h$ & months over which a builder receives a payment & 12 & set in the code \\
\bottomrule
\end{longtable}}

\subsubsection{Demography}\label{sec:odd-demography}

Demography runs in stage~5, in four steps: ageing, deaths and births, migration, and unions.

\paragraph{Ageing, deaths and births.} In its month of birth each person ages by one year. It then dies with the yearly probability of its state, sex, age and year in the IBGE population projection, and a woman aged 15 to 49 gives birth with the yearly fertility of her state, age and year. Each age that the projection groups takes the rate of its five-year group, and ages above 90 take the rate of 90. A newborn joins its mother's household with no money, a random sex and month of birth, and the years of study it will finish with drawn from the education of its mother's weighting area. Each year of age raises a person's years of study towards that target as its age allows.

A person who dies leaves its employer, which can replace it (Section~\ref{sec:odd-labour}), and its partner becomes single. A household that keeps members keeps the person's cash. When the last member dies, the household's dwellings, cash and loans go to its relatives, the households its adult members came from. A relative drawn at random takes the dearest dwelling and the loans, the other dwellings go to relatives drawn at random, and the cash is divided equally among them. A household without relatives leaves its dwellings to households drawn at random and its cash to its municipality, and its loans are written off. The dwelling it lived in becomes vacant.

\paragraph{Migration.} Each municipality $m$ follows a population path,
\begin{equation}
N^{*}_{m,t} = N_{m,0}\, g_m^{\,\tau}, \qquad g_m = \left( \frac{P_{m,2022}}{P_{m,2010}} \right)^{1/12},
\end{equation}
where $N_{m,0}$ is its population at the start of the run, $\tau$ the years since the start and $P_{m,2010}$ and $P_{m,2022}$ its Census populations. A municipality below its path receives $\lceil (N^{*}_{m,t} - N_{m,t}) / 12 \rceil$ immigrants a month. Each immigrant copies the sex, age, education and month of birth of a resident of the urban concentration area drawn at random. A person aged 10 or over holds $\kappa$ months of the metropolitan area's initial income per person, times a lognormal draw over its mean (Section~\ref{sec:odd-init}). The immigrants form households as at initialisation, as many as the number of immigrants over the municipality's 2010 mean household size, at least one. The households then enter the rental market for the vacant dwellings that households own in the municipality. A household that rents a dwelling stays, and the others leave the run with their members. A municipality above its path loses the excess at once, persons drawn at random among its residents, who leave as if they had died.

\paragraph{Unions.} Couples separate and unions form at the 2010 rates by sex and five-year age group, converted to monthly probabilities as $1 - (1 - p)^{1/12}$. Each woman in a union separates with the probability of her age. If the couple lives apart, the union ends. If it lives together, the man leaves with half the household's savings and deposits and forms a household of his own, and the woman keeps the children, the dwelling and the loans. Then each adult not in a union looks for one with the probability of its sex and age. The women who look are shuffled, and each takes a man who looks, drawing his education level from the 2010 Census pairing of couples by education and, within the nearest level that has men, the one nearest in age. A couple from two households forms a household of its own when each partner lives with another adult aged 21 or over. When only one of them does, that partner moves in with the other. When neither does, the man's household moves in with the woman's, with its dwellings, cash and loans.

A new household, formed by a separation or a union, starts its permanent income at its members' current wages and benefits. If it holds savings, it negotiates for a vacant dwelling for sale at the market rate (Section~\ref{sec:odd-housing}). If it does not buy, it rents one. If it finds neither, the separation or union is undone and its members stay in the households they came from.

{\small
\begin{longtable}{p{1.6cm}p{7.8cm}p{1.6cm}p{3.0cm}}
\caption{Parameters of demography.}\label{tab:odd-demography}\\
\toprule
\textbf{Symbol} & \textbf{Meaning} & \textbf{Value} & \textbf{Source} \\
\midrule
\endfirsthead
\toprule
\textbf{Symbol} & \textbf{Meaning} & \textbf{Value} & \textbf{Source} \\
\midrule
\endhead
& mortality by state, sex, age and year, fertility by state, age and year & by cell & \citet{ibge_projecao2018}, 2000--2070 \\
$P_{m,2010}$, $P_{m,2022}$ & municipal population & by municipality & \citet{ibge_censo_2010} and \citet{ibge_censo_2022} \\
$\kappa$ & immigrants' cash, months of initial income per person & 4.5 & set in the code \\
& union formation and separation rates by sex and age group & by cell & \citet{ibge_censo_2010}, sample microdata, and \citet{ibge_registro_civil2010} \\
& pairing of couples by education level & by urban concentration area & \citet{ibge_censo_2010}, sample microdata \\
\bottomrule
\end{longtable}}

\subsubsection{Credit}\label{sec:odd-credit}

A single bank takes deposits and makes market mortgages. Two national funds, FGTS and SBPE, lend from outside the urban concentration area. In stage~1 the bank sets this month's real rates from the observed monthly series: the deposit rate $r_t$, the market mortgage rate $r^{M}_t$ and the SBPE and FGTS rates $r^{S}_t$ and $r^{F}_t$.

\paragraph{Loan size.} A household's instalment may not exceed a share $\delta_I$ of its permanent income $Y$ \citep{borsos2026}. The term is
\begin{equation}
n_L = \min\left( 12\, (A_{\max} - a_{\max}),\ 360 \right)
\end{equation}
months, where $a_{\max}$ is the age of its oldest member, and a household with $n_L \leq 0$ cannot borrow. At the rate $r$ of its credit line, the largest loan is
\begin{equation}
\bar{P}_{\text{SAC}} = \frac{\delta_I Y}{1/n_L + r}, \qquad
\bar{P}_{\text{Price}} = \delta_I Y\, \frac{1 - (1 + r)^{-n_L}}{r},
\end{equation}
under the SAC table, with constant amortisation, and under the Price table, with constant instalments. The housing market adds the SAC limit to a household's liquid funds to set its purchasing funds (Section~\ref{sec:odd-housing}).

\paragraph{Approval.} A household holds at most one loan. FGTS loans follow the Price table. For market and SBPE loans the bank takes SAC when the amount fits the SAC limit, the Price table when it fits only that limit, and otherwise SAC capped at its limit. The loan is the smaller of the amount asked and the limit. The bank refuses it when the first instalment exceeds $\delta_I Y$. A market loan also needs the bank's cash, less a reserve of $\varrho$ times its deposits, to cover the amount, and the market loans outstanding plus the amount to stay within $\mu_B$ times the bank's cash. An FGTS or SBPE loan needs the month's funds of its line in the municipality of the dwelling to cover the amount. Each month those funds are the line's share of the municipality's GDP times $Y_{m,t}$, the GDP measure of the MCMV money (Section~\ref{sec:odd-mcmv}), and they do not carry over. The money of a market loan leaves the bank's cash. The money of an FGTS or SBPE loan comes from outside the metropolitan area.

\paragraph{Repayment.} In stage~7 each loan ages by one month, and the household owes every instalment due so far and not yet paid. It pays from its savings at home, and when these fall short of the amount owed it first withdraws all its deposits. It pays at most what it holds. Market instalments go to the bank, and FGTS and SBPE instalments leave the metropolitan area. A loan is delinquent while an instalment due more than six months ago remains unpaid. The bank records delinquency and keeps collecting.

\paragraph{Deposits and equity.} In stage~12 households deposit as set out in Section~\ref{sec:odd-consumption}. Each client's deposits earn $r_t$, and the bank pays the firm tax $t_F$ on positive interest. A withdrawal returns all of a client's deposits. The bank's equity is its cash plus the remaining principal of its market loans, discounted at each loan's rate, less its deposits. After paying interest, the bank sends its equity above the target set at the start (Section~\ref{sec:odd-init}) out of the metropolitan area, and money from outside covers a shortfall.

{\small
\begin{longtable}{p{1.6cm}p{7.8cm}p{1.6cm}p{3.0cm}}
\caption{Parameters of credit.}\label{tab:odd-credit}\\
\toprule
\textbf{Symbol} & \textbf{Meaning} & \textbf{Value} & \textbf{Source} \\
\midrule
\endfirsthead
\toprule
\textbf{Symbol} & \textbf{Meaning} & \textbf{Value} & \textbf{Source} \\
\midrule
\endhead
$r_t$, $r^{M}_t$ & real deposit and market mortgage rates, monthly & by month & \citet{bcb_sgs}, deflated by the IPCA \citep{ibge_ipca} \\
$r^{S}_t$, $r^{F}_t$ & real SBPE and FGTS rates, monthly & by month & \citet{bcb_sgs}, deflated by the IPCA \citep{ibge_ipca} \\
$\delta_I$ & largest instalment over permanent income & 0.35 & set in the code \\
$A_{\max}$ & largest age of the oldest member at the end of the loan & 70 & set in the code \\
& longest term, months & 360 & set in the code \\
$\varrho$ & reserve on deposits & 0.2 & set in the code \\
$\mu_B$ & largest market loans outstanding over the bank's cash & 0.6 & set in the code \\
& FGTS and SBPE funds, shares of municipal GDP, by year & by municipality & \citet{abecip} and scenarios of the PlanHab team \\
& months of arrears before a loan is delinquent & 6 & set in the code \\
$t_F$ & tax on interest & 0.185 & \citet{ibge_cei}, 2010 \\
\bottomrule
\end{longtable}}

\subsubsection{Public finance}\label{sec:odd-public}

Public finance runs in stage~13. Each weighting area holds the taxes collected in it during the month: taxes on products, labour taxes with the tax on rent, the firm tax, the transaction tax, the property tax and the tax on bank interest.

\paragraph{Quality of life.} Each weighting area first updates its quality-of-life index from the value added per resident of its municipality in the month, $y_m$ \citetext{\citealp{alves_furtado2022}; \citealp{rochalima2026}}:
\begin{equation}
\mathcal{I}_{r,t+1} = \mathcal{I}_{r,t} + \gamma_Q \sqrt{\frac{\max(0,\ y_m)}{\bar{y}_Q}} \left( 1 - \frac{\mathcal{I}_{r,t}}{\mathcal{I}_{\max}} \right).
\end{equation}

\paragraph{Revenue.} Each municipality keeps the share $s_P$ of the taxes on products collected in its weighting areas, and all their transaction and property taxes \citep{alves_furtado2022}. It also receives from outside the metropolitan area its observed FPM per resident of the year, a twelfth per month, times its residents, and from the last observed year on the FPM of that year. The rest of the taxes on products, the labour, firm and bank taxes and the taxes on imports leave the metropolitan area. The month's revenue of the municipality is its budget $B_m$.

\paragraph{Public payroll.} A municipality's public staff are of three levels of government, in the observed shares $\lambda^{F}_m$, $\lambda^{S}_m$ and $\lambda^{M}_m$. Federal and state staff earn the observed multiples $\pi^{F}_m$ and $\pi^{S}_m$ of private pay per worker in the urban concentration area, $\bar{w}$, which is the month's value until month 24 and the mean of months 13 to 24 after. Municipal staff earn what private firms in the municipality pay per unit of wage weight, $u_m$. With $N^{G}_m$ public workers and $\xi_i$ their wage weights (Section~\ref{sec:odd-finance}), the payroll is
\begin{equation}
T_m = \lambda^{M}_m\, u_m \sum_{i} \xi_i + N^{G}_m\, \bar{w} \left( \lambda^{F}_m \pi^{F}_m + \lambda^{S}_m \pi^{S}_m \right).
\end{equation}
With the payroll the municipality buys goods, $g\, T_m$, and the inputs of public production, $n_G\, T_m$. Here $g$ is the ratio of purchased goods to the government's own output in government consumption, and $n_G$ the ratio of inputs to value added in the government column of the input--output table. Public investment is at least $\iota_G\, T_m$. Money from outside the metropolitan area pays
\begin{equation}
E_m = \max\left( 0,\ (1 + g + n_G + \iota_G)\, T_m - B_m \right),
\end{equation}
and public investment is $B_m + E_m - (1 + g + n_G)\, T_m$, so a budget above the payroll and its purchases is invested.

\paragraph{Government firms.} The municipality's government firms receive the payroll and the funds for purchases and inputs in proportion to their staff, and its investment in equal parts. A municipality without government firms passes its investment to the government firms of the urban concentration area. A government firm pays each worker the payroll per worker, divided by wage weights as in a private firm, and pays no firm tax. It buys inputs with its input fund. In the consumption stage of the next month it spends its purchase fund in the government shares of final demand and its investment fund in the shares of gross fixed capital formation. In each sector it buys the import share from the rest of Brazil, pays the own-account pool its part and spends the rest at the cheapest firm with stock in a sample of $n$ firms. In agriculture, mining and manufacturing, what that firm cannot serve is bought from the rest of Brazil. Money for which no firm has stock stays in the fund. Government firms offer job seekers $\lambda^{M}_m$ times the mean private wage of the municipality plus the federal and state pay.

{\small
\begin{longtable}{p{1.6cm}p{7.8cm}p{1.6cm}p{3.0cm}}
\caption{Parameters of public finance.}\label{tab:odd-public}\\
\toprule
\textbf{Symbol} & \textbf{Meaning} & \textbf{Value} & \textbf{Source} \\
\midrule
\endfirsthead
\toprule
\textbf{Symbol} & \textbf{Meaning} & \textbf{Value} & \textbf{Source} \\
\midrule
\endhead
$\gamma_Q$ & monthly growth of the quality-of-life index & 0.002 & set in the code \\
$\bar{y}_Q$ & reference value added per resident, monthly & 3.5 & set in the code \\
$\mathcal{I}_{\max}$ & ceiling of the quality-of-life index & 1 & set in the code \\
$s_P$ & municipal share of the taxes on products (ISS and ICMS share) & by urban concentration area & \citet{stn_finbra2010} \\
& FPM per resident by municipality and year & by year & \citet{stn_fpm}, deflated by the IPCA \citep{ibge_ipca} \\
$\lambda^{F}_m$, $\lambda^{S}_m$, $\lambda^{M}_m$ & shares of public jobs by level of government & by municipality & \citet{ipea_atlas_estado} \\
$\pi^{F}_m$, $\pi^{S}_m$ & federal and state pay over private pay & by municipality & \citet{ipea_atlas_estado} and \citet{ibge_cempre2010} \\
$g$, $n_G$ & government purchases and inputs per unit of public payroll & from the table & \citet{ibge_matriz_2018} \\
$\iota_G$ & public investment per unit of public payroll & 0.258 & \citet{ibge_cei}, 2010 \\
$n$ & firms in a government buyer's sample & 5 & set in the code \\
\bottomrule
\end{longtable}}

\section{Validation}\label{sec:si-validation}
\setcounter{table}{0}

Table~\ref{tab:validation} gives, for each level in Figure~3 of the main text, the observed band, the median and range across the 27 metropolitan areas of the simulated level, and the number of metropolitan areas below, within and above the band. A metropolitan area's simulated level is its 2017--2019 mean, averaged over ten seeds. The last column counts the metropolitan areas within the tolerance of calibration, $I \leq 3$ in Equation~8 of the main text. The note to the table gives the source of each band. Table~\ref{tab:census-households} compares the changes of 2010--2022 with the Census.

\begin{table}[ht]
\centering
\small
\caption{Levels in 2017--2019 against observed bands, 27 urban concentration areas, reference scenario. Simulated: median and range across metropolitan areas of the mean over ten seeds. $I$ is the implausibility of Equation~8 of the main text.}\label{tab:validation}
\begin{tabular}{p{4.2cm}p{1.9cm}p{2.6cm}cccc}
\hline
Level & Band & Simulated & Below & In band & Above & $I \leq 3$ \\
\hline
Vacancy rate & 0.08--0.13 & 0.082 (0.025--0.129) & 12 & 15 & 0 & 26 \\
Dwellings built per 1,000 residents a year & 2--4 & 1.79 (1.24--4.52) & 17 & 9 & 1 & 27 \\
House price over annual household income & 3.7--6.3 & 4.31 (2.40--6.59) & 8 & 18 & 1 & 27 \\
House price over the median monthly wage & 81--119 & 72 (47--119) & 19 & 8 & 0 & 25 \\
Housing stock over annual permanent income & 3.1--4.7 & 2.78 (1.92--3.65) & 22 & 5 & 0 & 26 \\
Household consumption over GDP & 0.55--0.65 & 0.50 (0.41--0.55) & 27 & 0 & 0 & 27 \\
Non-tradable over tradable inflation, \% a year & 0--2.35 & 0.61 ($-0.17$--3.22) & 2 & 24 & 1 & 27 \\
Unemployment rate & by metropolitan area & 0.079 (0.057--0.211) & 11 & 14 & 2 & 24 \\
\hline
\multicolumn{7}{p{14.5cm}}{\footnotesize Sources of the bands: vacancy, IBGE, Census 2010 and 2022. Dwellings built, CBIC (2019). Consumption over GDP, IBGE, national accounts. The three price and stock ratios, Census 2010 over the 25 capitals, with prices as mean rent over the FipeZAP 2010 rental yield. Non-tradable inflation, IPCA non-tradables over tradables 2011--2015 (BCB SGS 4448 and 4447). Unemployment, from the lowest of the Census 2010 rate and the PNAD Contínua annual rates 2012--2019 of the metropolitan area or capital to the highest of those PNAD Contínua rates. In calibration, the lower end also took the PNAD Contínua rates up to 2025. Household income per resident (calibration only), the Census 2010 income per resident grown by the state's PNAD Contínua real growth to 2017--2019, up to that level times the national under-reporting factor. GDP per resident and real GDP growth, IBGE municipal GDP.}
\end{tabular}
\end{table}

\begin{table}[ht]
\centering
\small
\caption{Changes from 2010 to 2022 against the Census, reference scenario. Model: annual means of 2010 and 2022, mean over ten seeds. Persons per household in the model are residents over families. Rank correlations are Spearman's. Over municipalities, the median, over the 15 metropolitan areas with five or more municipalities, of the correlation within each.}\label{tab:census-households}
\begin{tabular}{p{7.2cm}ccc}
\hline
 & Model & Census & Rank correlation \\
\hline
\multicolumn{4}{l}{\emph{27 metropolitan areas}} \\
Persons per household, 2010 & & & 0.98 \\
Persons per household, 2022 & & & 0.90 \\
Change in persons per household, median & $-4.8\%$ & $-16.2\%$ & 0.49 \\
Areas where persons per household fall & 21 & 27 & \\
Gap in the change against population growth, 2010--2022 & & & 0.82 \\
\multicolumn{4}{l}{\emph{222 municipalities}} \\
Change in residents, median & $+5.8\%$ & $+11.3\%$ & 0.86 \\
Change in households, median & $+10.3\%$ & $+31.0\%$ & $-0.35$ \\
Change in persons per household, median & $-4.2\%$ & $-16.1\%$ & $-0.04$ \\
\hline
\multicolumn{4}{p{12.5cm}}{\footnotesize Census: IBGE, Sidra table 156 (2010, occupied private households and their residents) and table 4712 (2022, occupied permanent private households and their residents), summed over the municipalities of each urban concentration area.}
\end{tabular}
\end{table}

\subsection{Sensitivity analysis}\label{sec:si-sensitivity}

We screened the 43 behavioural parameters that the tables of Section~\ref{sec:odd} mark as set in the code. Each parameter ranges from half to one and a half times its code value, with the exceptions in Table~\ref{tab:screen}. The screen follows the elementary-effects method of \citet{morris1991}, with ten trajectories of four levels. We ran it in Goiânia and Aracaju with two seeds, in the reference scenario from 2010 to 2019. We score each run on the levels of Table~\ref{tab:validation} and express a parameter's effect, the mean absolute change of a level from the low to the high end of the parameter's range, as a share of the observed band.

Nineteen parameters move at least one level by a fifth of its band and by twice the variation between seeds. Eleven act on housing and construction and eight on goods and labour (Table~\ref{tab:screen}). Across the 27 metropolitan areas at the code values, the middle 80\% of metropolitan areas spread over 0.6 to 1.1 band widths, depending on the level. Every parameter moves vacancy, dwellings built, the price and stock ratios and consumption over GDP by less than that spread. The number of firms a consumer compares before buying moves unemployment and non-tradable inflation by 1.2 and 1.0 band widths in Aracaju, and unemployment by 0.2 in Goiânia.

{\small
\begin{longtable}{p{1.3cm}p{6.6cm}p{1.3cm}p{2.3cm}p{3.2cm}}
\caption{Parameters screened, their ranges and, for the 19 that move a level, the level moved most. The effect is the mean absolute change of the level from the low to the high end of the range, in widths of the observed band, in the city where it is largest.}\label{tab:screen}\\
\hline
Symbol & Parameter & Value & Range & Level moved most \\
\hline
\endfirsthead
\hline
Symbol & Parameter & Value & Range & Level moved most \\
\hline
\endhead
\multicolumn{5}{l}{\emph{Households}} \\
$\kappa$ & target liquid wealth, months of permanent income & 4.5 & 2.25--6.75 & dwellings built, 0.28 \\
$\lambda$ & share of the wealth gap closed each month & 1/12 & 1/24--1/8 & \\
$c_{\text{car}}$ & monthly commuting cost by car & 0.25 & 0.125--0.375 & \\
$c_{\text{pub}}$ & monthly commuting cost by public transport & 0.05 & 0.025--0.075 & \\
$n$ & firms in a household's or government buyer's sample, a third of the dwellings in a household's sample & 5 & 2--8 & unemployment, 1.16 \\
$m$ & savings kept at home, months of wages & 2 & 1--3 & \\
\multicolumn{5}{l}{\emph{Firms, goods and labour}} \\
$\rho$ & stock target, share of demand & 0.2 & 0.1--0.3 & unemployment, 0.99 \\
$n_I$ & firms in an input buyer's sample & 10 & 5--15 & \\
$\varepsilon$ & price elasticity of exports & 1 & 0.5--2 & unemployment, 0.45 \\
$\mu$ & half the largest price step & 0.1 & 0.05--0.15 & dwellings built, 0.72 \\
$\nu$, $\delta_R$ & damping of price cuts and rent reduction below budget & 0.1 & 0.05--0.15 & non-tradable inflation, 0.33 \\
$c$ & cap on the premium over the national price & 0.0875 & 0.044--0.131 & unemployment, 0.49 \\
$\eta$ & price response to refused demand & 0.1 & 0.05--0.15 & unemployment, 0.77 \\
$k_F$ & capital buffer, months of cost & 3 & 1--5 & \\
$T_X$ & months insolvent or idle before a firm leaves & 6 & 3--9 & \\
$T_U$ & months without paying wages before a dismissal & 3 & 1--5 & vacancy, 0.28 \\
$\delta_D$ & share of vacancies in the second round & 0.2 & 0.1--0.3 & vacancy, 0.30 \\
$n_H$ & seekers sampled per vacancy & 20 & 10--30 & \\
$\beta_H$ & weight of commuting in the score & 0.2 & 0.1--0.3 & \\
\multicolumn{5}{l}{\emph{Housing market}} \\
$\gamma_T$ & decay of the price with months vacant on the list & 0.02 & 0.01--0.03 & \\
$\underline{\vartheta}$ & floor of the time-on-list and vacancy factors & 0.65 & 0.5--0.8 & \\
$\bar{\vartheta}$ & ceiling of the vacancy factor & 1.3 & 1.15--1.45 & \\
$\nu_H$ & weight of the neighbourhood's income & 0.2 & 0.1--0.3 & price over wage, 0.20 \\
$V^{*}$ & reference vacancy rate & 0.08 & 0.04--0.12 & vacancy, 0.65 \\
$\gamma_V$ & response of the price to vacancy & 5 & 0.8--7.1 & vacancy, 0.45 \\
$\delta_P$ & down payment needed to enter & 0.2 & 0.1--0.3 & \\
$\beta_F$ & weight of the bank's return over the rental yield & 60 & 30--90 & \\
$k_L$ & months of income to keep liquid after the down payment & 6 & 3--9 & \\
$s_M$ & largest monthly share of households entering & 0.005 & 0.0025--0.0075 & \\
$s_R$ & share of listed dwellings and of entering households that rent & 0.4 & 0.2--0.6 & unemployment, 0.22 \\
$c_R$ & largest rent over permanent income for a housed household & 0.3 & 0.15--0.45 & \\
$c_H$ & cap on the buyer's means over the price & 1.3 & 1.15--1.45 & \\
$c_L$ & smallest liquid funds over the price for a purchase below the ask & 0.7 & 0.5--0.9 & \\
\multicolumn{5}{l}{\emph{Construction, credit and quality of life}} \\
$k_C$ & builder's capital buffer, months of cost & 12 & 6--18 & vacancy, 0.49 \\
$h$ & months over which a builder receives a sale & 12 & 6--18 & dwellings built, 0.34 \\
$\lambda_P$ & mean new plots per weighting area and month & 1.5 & 0.75--2.25 & \\
$\underline{P}$ & smallest mean of new plots per urban concentration area and month & 10 & 5--15 & \\
$H_{\max}$ & largest stock of dwellings for sale a builder keeps adding to & 36 & 18--54 & dwellings built, 0.49 \\
$\bar{\pi}$ & mean of the builder's cost-factor draw & 0.75 & 0.625--0.875 & \\
$\lambda_L$ & cost of land, share of the dwelling's price & 0.15 & 0.075--0.225 & vacancy, 0.57 \\
$\mu_B$ & largest market loans outstanding over the bank's cash & 0.6 & 0.3--0.9 & \\
$\gamma_Q$ & monthly growth of the quality-of-life index & 0.002 & 0.001--0.003 & dwellings built, 0.26 \\
$\bar{y}_Q$ & reference value added per resident, monthly & 3.5 & 1.75--5.25 & \\
\hline
\end{longtable}}

We then ran the reference scenario and the intervention with each of the 19 parameters at the low and at the high end of its range, the others at their code values. These runs cover the two cities with five seeds, from 2010 to 2034. Table~\ref{tab:ends} gives the effects of the intervention over the 76 cases. The intervention adds dwellings and families in every case. The price of dwellings outside the programme falls after 2030 in 51 of the 76 cases, and in 15 of the 27 metropolitan areas at the code values. With five seeds the standard error of the GDP effect in Aracaju, 0.5 percentage points, is larger than the spread of that effect across the middle 80\% of the 27 metropolitan areas, 0.4 points.

\begin{table}[ht]
\centering
\small
\caption{Effects of the intervention with one parameter at the low or the high end of its range, 19 parameters, Goiânia and Aracaju, 76 cases. An effect is the intervention minus the reference scenario at the same parameter values and seeds, mean of five seeds. Dwellings, families, residents, real GDP and unemployment over 2026--2034, prices over 2031--2034. Code values: the same five seeds without a parameter moved. Last column: metropolitan areas with a negative effect at the code values, ten seeds.}\label{tab:ends}
\begin{tabular}{p{4.6cm}cccccc}
\hline
 & Code values, & \multicolumn{3}{c}{76 cases} & Cases & Areas \\
Effect & Aracaju / Goiânia & Minimum & Median & Maximum & negative & negative \\
\hline
Dwellings, \% & 0.46 / 0.42 & 0.24 & 0.38 & 0.56 & 0 & 0 of 27 \\
Families, \% & 0.41 / 0.30 & 0.20 & 0.35 & 0.54 & 0 & 0 of 27 \\
Residents, \% & 0.05 / 0.21 & $-0.07$ & 0.28 & 0.64 & 9 & 3 of 27 \\
Price of dwellings outside the programme, \% & $-0.41$ / $-0.44$ & $-2.90$ & $-0.35$ & 1.97 & 51 & 15 of 27 \\
Price of every dwelling, \% & $-0.79$ / $-0.69$ & $-2.94$ & $-0.52$ & 1.35 & 62 & 21 of 27 \\
Real GDP, \% & 0.44 / 0.18 & $-0.92$ & 0.13 & 1.06 & 20 & 7 of 27 \\
Unemployment, percentage points & $-0.16$ / 0.22 & $-0.64$ & 0.09 & 0.85 & 21 & 9 of 27 \\
\hline
\end{tabular}
\end{table}

Four further settings move a whole group of parameters together. The housing and construction parameters go to the ends that raise vacancy or to those that lower it, and the goods and labour parameters to the ends that raise unemployment or to those that lower it. The intervention adds between 0.33 and 0.47\% of dwellings and of families in seven of the eight cases. In Aracaju, with the goods and labour parameters at the ends that raise unemployment, unemployment reaches 64\% in the reference scenario and the intervention adds 0.003\% of dwellings and 0.07\% of families.

\section{Extensions to PolicySpace2}\label{sec:changelog}

PolicySpace3 starts from the open-source code of PolicySpace2 \citep{alves_furtado2022}, published on GitHub, and extends it for the question of the main text. From PolicySpace2 it keeps the persons and households, the weighting areas as its space, the bank, the housing and rental markets, the quality-of-life index and the taxes that municipalities collect.

\paragraph{Regional economy.} PolicySpace2 firms make one homogeneous good \citep{alves_furtado2022}. PolicySpace3 firms belong to the twelve sectors of the national input--output table, buy intermediate inputs in its proportions and trade with the rest of Brazil through local shares, imports and exports (Section~\ref{sec:odd-production}). Own-account workers form a pool in each sector. Firms pay the labour share of value added as wages, keep a capital buffer and pay out the rest, part of it to an investment fund of the metropolitan area (Section~\ref{sec:odd-finance}). Firms leave when they stay insolvent or idle (Section~\ref{sec:odd-entry}). Households spend their permanent income in the input--output shares of final demand, receive federal benefits and pensions, and move their liquid wealth towards a target in months of income (Section~\ref{sec:odd-consumption}).

\paragraph{Labour market.} Participation follows the 2010 Census by sex, age group and municipality, and job finding and separation follow the monthly flows of the PME. Employers rank job seekers by commuting cost and offered wage. Public employment follows the observed headcount of the three levels of government (Section~\ref{sec:odd-labour}).

\paragraph{Housing and construction.} The price of every dwelling responds to the vacancy rate of the urban concentration area. Households enter the market in order of a score of housing need, the return on their deposits and the liquidity left after the down payment (Section~\ref{sec:odd-housing}). Builders pay the observed cost of works of their state and the cost of land, and they plan fewer dwellings as vacancy rises (Section~\ref{sec:odd-construction}).

\paragraph{Housing programme.} PolicySpace2 funds purchases, rent vouchers and monetary aid from a share of municipal taxes \citep{alves_furtado2022}. PolicySpace3 adds MCMV Faixa 1 as the programme runs. Money comes from outside the metropolitan area as a share of GDP, low-income households without a dwelling join a register, and builders take contracts at the observed price per dwelling of FAR contracts (Section~\ref{sec:odd-mcmv}). At the code's defaults each municipality keeps its own programme account and buys its builders' completed dwellings for sale, cheapest first, as in PolicySpace2 \citep{alves_furtado2022}.

\paragraph{Credit.} PolicySpace2 has one mortgage line \citep{alves_furtado2022}. PolicySpace3 adds the FGTS and SBPE lines, with their observed real rates, their funds and their loan-to-value caps, and the SAC and Price amortisation tables (Section~\ref{sec:odd-credit}).

\paragraph{Demography.} Couples separate and unions form at the 2010 Census rates, and partners pair by education. Migration moves each municipality towards its 2010--2022 Census path (Section~\ref{sec:odd-demography}).

\paragraph{Public finance.} Municipalities receive their observed FPM transfers and keep their share of the taxes on products, and the tax rates come from the national accounts. Public payroll, purchases and investment follow the three levels of government and the government column of the input--output table, and money from outside the metropolitan area covers what the municipal budget does not (Section~\ref{sec:odd-public}).

\bibliographystyle{jasss}
\bibliography{references}